\documentclass{article}
\usepackage{iclr2027_conference,times}
\usepackage[T1]{fontenc}
\usepackage[utf8]{inputenc}
\usepackage{amsmath,amssymb,booktabs,graphicx,microtype,array}
\usepackage[table]{xcolor}
\definecolor{rank1}{HTML}{71A4ED}
\definecolor{rank2}{HTML}{ADCDF5}
\definecolor{rank3}{HTML}{DCE9FA}
\newlength{\resultmethodwidth}
\newlength{\resultmetricwidth}
\newlength{\resultlfcwidth}
\newlength{\resultwidewidth}
\newsavebox{\resultheaderbox}
\newcommand{\resultheader}[1]{\sbox{\resultheaderbox}{#1}%
  \ifdim\wd\resultheaderbox>\linewidth
    \resizebox{\linewidth}{!}{\usebox{\resultheaderbox}}%
  \else\usebox{\resultheaderbox}\fi}
\newcommand{\resulttablefont}{\fontsize{7}{8.5}\selectfont
  \setlength{\tabcolsep}{0.4pt}
  \setlength{\resultmethodwidth}{0.17\linewidth}
  \settowidth{\resultlfcwidth}{{\fontsize{6}{7}\selectfont LFCSpear\kern0.4pt$\scriptstyle\uparrow$}}
  \addtolength{\resultlfcwidth}{0.6pt}
  \setlength{\resultmetricwidth}{\dimexpr(\linewidth-\resultmethodwidth-\resultlfcwidth-26\tabcolsep-3.9pt)/12\relax}
  \setlength{\resultwidewidth}{\dimexpr\resultmetricwidth+1.3pt\relax}}
\usepackage{tikz}
\usetikzlibrary{arrows.meta,positioning,calc}
\usepackage{algorithm}
\usepackage{algpseudocode}
\usepackage{hyperref,url}
\newcommand{\method}{COHERE}

\newcommand{\clip}{\operatorname{clip}}

\title{COHERE: Coherent Response Transfer for Cross-Context Perturbation Prediction}
\iclrfinalcopy
\author{%
  Zhiwen Xu$^{1}$,\quad Xiaoming Yan$^{1}$,\quad Juan Chen$^{1}$,\quad Qi Wang$^{2}$,\\
  \bfseries Liyang Xu$^{1}$\thanks{Corresponding authors}\kern.4em,\quad Haoang Chi$^{1,2}$\footnotemark[1]\kern.4em,\quad Xiangyang Ji$^{2}$\\
  $^{1}$\,National University of Defense Technology, China\qquad $^{2}$\,Tsinghua University, China\\
  \hypersetup{hidelinks}\texttt{\{\href{mailto:xuzhiwen@nudt.edu.cn}{xuzhiwen},\href{mailto:xuliyang08@nudt.edu.cn}{xuliyang08}\}@nudt.edu.cn}, \href{mailto:haoangchi618@gmail.com}{\texttt{haoangchi618@gmail.com}}
}
\begin{document}
\maketitle
\fancyhead{}
\renewcommand{\headrulewidth}{0pt}
\begin{abstract}
Cross-context perturbation prediction extends single-cell screens to unmeasured perturbation--context pairs, where responses can shift in both mean expression and distributional shape. Even at identical gene-wise means, differences in expressing fractions and positive-expression distributions can yield distinct differential expression (DE) rankings.
We introduce \method{}, which jointly transfers response means and gene-wise marginal shape while enforcing mean--shape compatibility. To adapt the query perturbation's measured responses from source contexts, it uses controls and responses to other perturbations in the target context. Shared low-rank factors update mean shifts, expressing fractions, and positive-expression quantiles while preserving source variation outside the learned response subspace. \method{} then generates nonnegative expression profiles that collectively preserve each gene's feasible predicted mean.
Across six benchmarks spanning genetic, chemical, and cytokine perturbations, \method{} ranks among the top three in both mean-response correlation and AUPRC for DE recovery, leading on three datasets per metric.
At fixed predicted means, adapting source shape descriptors improves benchmark DE AUPRC on all six datasets, with a relative gain of 32.5\% on Nadig driven primarily by changes in expressing fractions.
These findings support jointly modeling mean shifts and distributional shape for DE recovery across cellular contexts.
The~code is available at \url{https://github.com/NozomiMizore/COHERE}.
\end{abstract}

\section{Introduction}
\begin{figure}[t]
    \centering
    \includegraphics[width=0.98\linewidth]{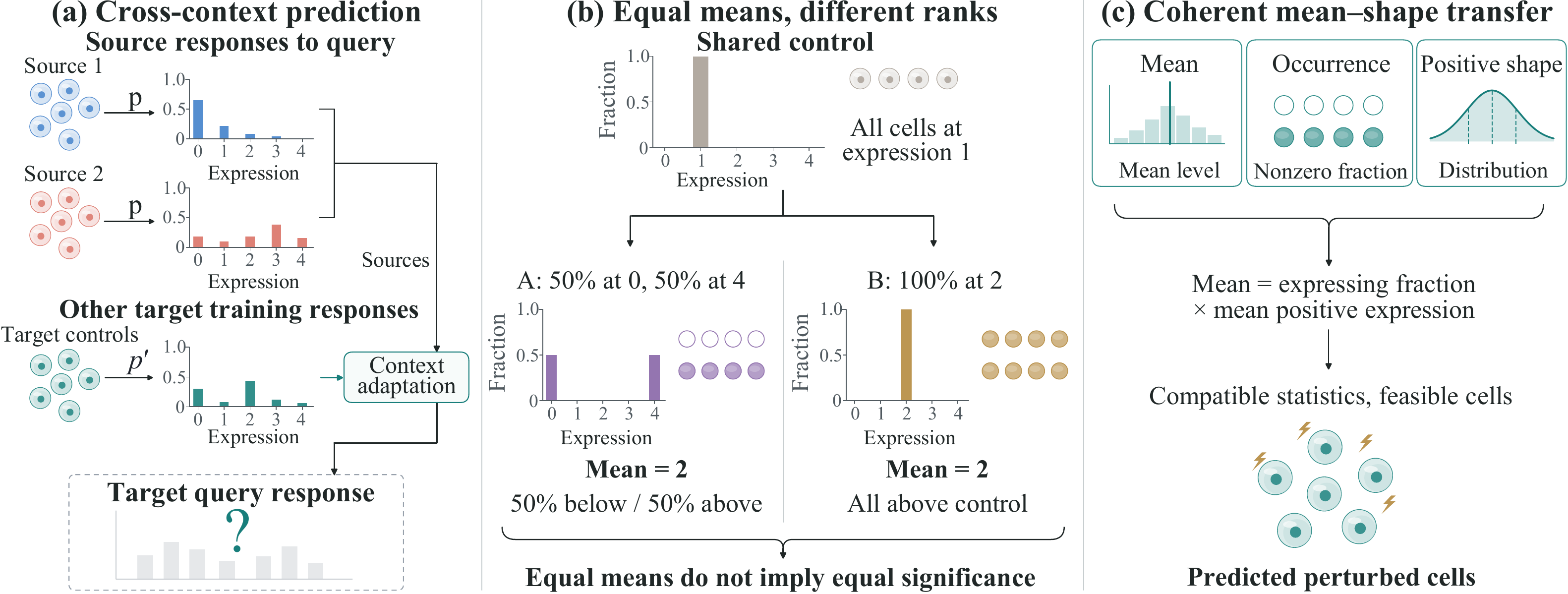}
    \caption{\textbf{Motivation for coherent cross-context response transfer.}
    (a) Source responses to query perturbation $p$ provide intervention-specific evidence. Target controls and responses to $p'\ne p$ guide adaptation, while the target response to $p$ is unobserved.
    (b) Responses A and B have mean 2 but different ranks against the shared control, so rank-test significance can differ.
    (c) The mean equals the expressing fraction times the mean positive expression. \method{} enforces mean--shape compatibility when generating finite cell populations.}
    \label{fig:motivation}
\end{figure}

Single-cell perturbation screens help identify gene functions, map regulatory interactions, and characterize drug responses \citep{dixit2016perturbseq,srivatsan2020sciplex,replogle2022genomescale}.
Responses vary across donors, cell types, and cell lines, yet screening every perturbation in every context is prohibitively expensive.
Moreover, conventional single-cell RNA sequencing is destructive, so control and perturbed populations are unpaired \citep{bunne2023cellot}.
We study cross-context prediction under partial target coverage (Figure~\ref{fig:motivation}a). Given responses to a query perturbation in source contexts, we aim to predict its effect in a target context. Target controls establish baseline expression, while measured responses to a limited panel of other perturbations reveal how responses vary across contexts.

Existing methods transfer shifts in latent space \citep{lotfollahi2019scgen} or generate cell populations conditioned on the perturbation and context \citep{adduri2026state,klein2025cellflow,yuan2026perturbdiff}.
Responses to the query perturbation measured elsewhere offer a starting point for transfer.
Direct transfer adds the source mean shift to the target control mean, adjusting for basal expression but leaving the shift unchanged.
To adapt the shift, we learn from a target panel that may contain far fewer perturbations than genes. We therefore seek a low-dimensional update that captures changes shared across perturbations while preserving perturbation-specific variation in source responses.

Even accurately predicted mean shifts do not fully determine the differential expression (DE) rankings used to study gene function \citep{morris2023discovery,nadig2025transcriptome}.
In Figure~\ref{fig:motivation}b, half the cells in population A have expression level 0 and half have level 4, whereas all cells in B have level~2. Both populations have mean 2, but their expressing fractions are 50\% and 100\%, respectively. Half the cells in A and all in B exceed the control level of 1. Despite identical log fold changes, the Wilcoxon rank-sum statistics differ, so the gene can rank differently by significance.
Population generators can change mean and shape together. To isolate the contribution of shape to DE recovery, we hold predicted means fixed in our analysis.
Since the mean equals the expressing fraction times the mean positive expression (Figure~\ref{fig:motivation}c), changing the fraction requires adjusting positive values.

We introduce \method{} to jointly adapt mean shifts and distributional shape across contexts.
From the target panel, it learns low-rank factors shared across mean shifts, expressing fractions (occurrence), and positive-expression quantiles.
Restricting updates to a subspace learned from training responses preserves the components of the source descriptors outside that subspace.
A bounded identity-based correction refines the mean shift.
To enforce mean--shape compatibility, \method{} chooses the number of expressing cells for each gene and scales their positive values to match the feasible predicted mean. A learned allocator assigns these values to sampled target controls.

On six benchmarks covering genetic, chemical, and cytokine perturbations, \method{} ranks in the top three for both mean-response correlation and DE AUPRC, leading on three benchmarks per metric.
Preserving source variation outside the learned subspace improves DE recovery and marginal fidelity on PBMC and Nadig relative to subspace-only reconstruction.
At fixed predicted means, adapting both shape descriptors improves benchmark DE AUPRC on all six datasets, with a relative gain of 32.5\% on Nadig. Changes in expressing fractions account for most of this gain.
On Nadig, adapting occurrence while retaining source quantiles yields 95.0\% of the joint gain.

\section{Related Work}
\paragraph{Cross-context perturbation prediction.}
In latent space, scGen transfers a shift \citep{lotfollahi2019scgen}, CPA and biolord separate perturbation effects from cellular covariates \citep{lotfollahi2023cpa,piran2024biolord}, and scPILOT uses query-conditioned optimal transport \citep{wang2026scpilot}.
When a target panel is available, methods also differ in how they use it. Rhaister combines panel responses to predict fold changes and significance \citep{svensson2026rhaister}, whereas \method{} uses the panel to learn how responses to the same perturbation transfer across contexts.

\paragraph{Population and occurrence-aware modeling.}
Population models transfer transport maps across patients \citep{bunne2023cellot}, align cell distributions during training \citep{adduri2026state,yu2026scdfm}, or generate cells by flow matching and diffusion \citep{klein2025cellflow,yuan2026perturbdiff}.
Generating sparse profiles requires deciding which cells express each gene and at what levels.
Doloris models zeros with a sparsity mask \citep{chi2026doloris}, whereas in \method{} the predicted mean jointly constrains the number of expressing cells and their expression levels.

\paragraph{Response and biological representations.}
Empirical methods characterize perturbation responses through gene-wise log fold changes \citep{sung2026scdebart} or decompose responses into a global mean, perturbation and cell-line main effects, and their interaction \citep{molina2026decomposition}.
Molecular features \citep{hetzel2022chemcpa}, gene relationships \citep{roohani2024gears,wenkel2026txpert}, and pretrained cell representations \citep{cui2024scgpt} provide complementary information.
\method{} uses perturbation identity features to refine the mean shift transferred from measured source responses.

\paragraph{Evaluation of perturbation predictions.}
\citet{ahlmanneltze2025baselines} find that simple baselines rival several deep models on the genetic perturbation tasks they study.
PerturBench evaluates fit and perturbation ranking \citep{wu2025perturbench}, while Cell-Eval also assesses DE recovery \citep{adduri2026state}.
Comparisons of complete predictors, however, leave open how much distributional shape contributes to DE recovery beyond mean prediction accuracy.

\section{Problem Setup}

We study \emph{cross-context prediction under partial target coverage}. We observe unpaired control and perturbed populations $X_c^0$ and $X_{cp}$ in log1p expression over $G$ genes.
Here $c$ indexes cellular contexts, and $p$ denotes a perturbation identity across doses and batches.
The set $\mathcal I_{\mathrm{tr}}$ contains the context--perturbation pairs available for fitting.

For target context $c$, define the training panel and the same-perturbation source populations
\begin{equation}
\mathcal P_c^{\mathrm{tr}}
  = \bigl\{p:(c,p)\in\mathcal I_{\mathrm{tr}}\bigr\},\qquad
\mathcal S_{c,p}
  = \bigl\{(X_s^0,X_{sp}):
      s\in\mathcal C_{\mathrm{src}}(c),\ (s,p)\in\mathcal I_{\mathrm{tr}}\bigr\},
\label{eq:panel-sources}
\end{equation}
where $\mathcal C_{\mathrm{src}}(c)$ contains eligible contexts $s\ne c$, such as the same cell type in other donors.
Target responses for $p\in\mathcal P_c^{\mathrm{tr}}$ and their source sets $\mathcal S_{c,p}$ supervise adaptation. Even large panels may include perturbations without eligible sources (Appendix~\ref{app:protocol}).

In query-disjoint splits, a query $(c,p_*)$ satisfies $p_*\notin\mathcal P_c^{\mathrm{tr}}$, and the target response is unavailable during fitting, model selection, and prediction.
Given $X_c^0$, $\mathcal S_{c,p_*}$, and optional frozen identity features $e_{p_*}$, the fitted model generates $\widehat X_{cp_*}\in\mathbb R_{\geq 0}^{N\times G}$, where $N$ is the requested cell count.

\section{Coherent Response Transfer}
\label{sec:method}

\begin{figure}[t!]
    \centering
    \includegraphics[width=\linewidth]{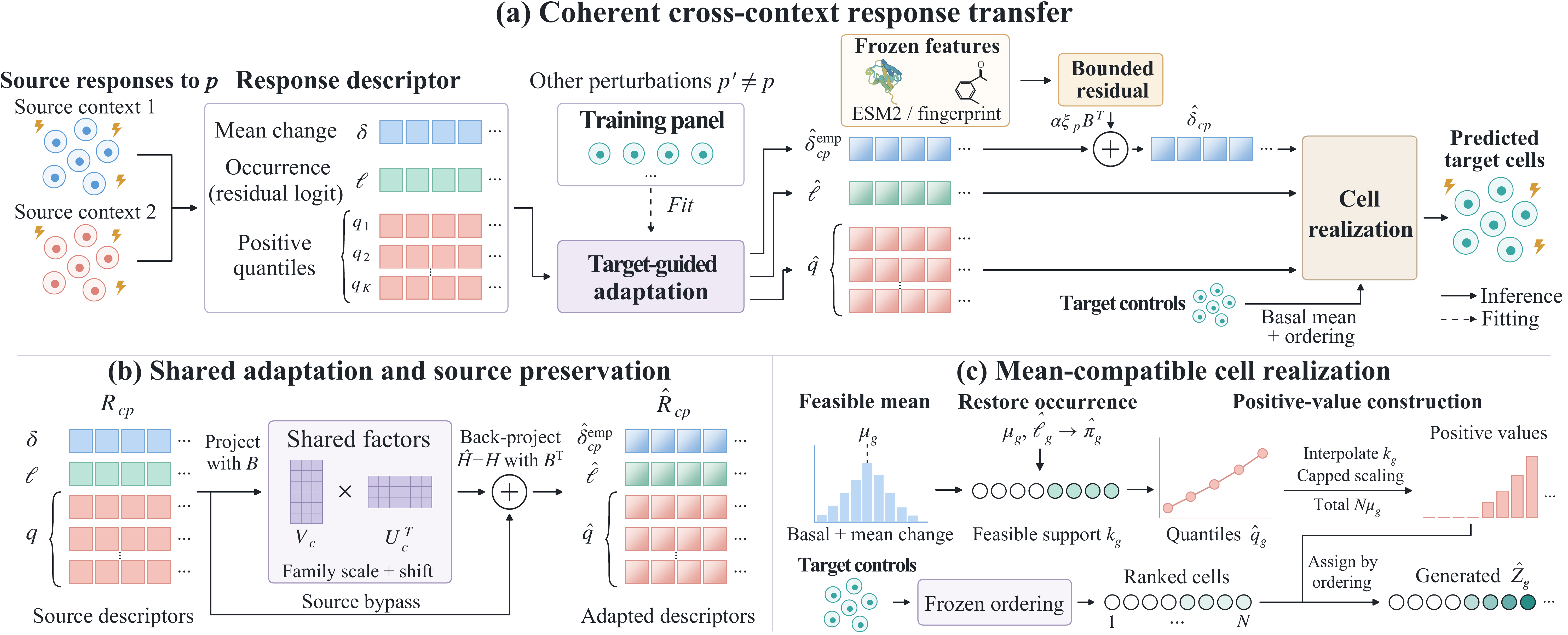}
    \caption{\textbf{Overview of \method{}.}
    (a) COHERE adapts source responses using the target panel, then corrects the mean using perturbation identity.
    (b) Shared factors adjust descriptors within a common subspace. Adding the adjustment to the original descriptors preserves source detail outside that subspace.
    (c) For each gene, COHERE sets the number of expressing cells, scales positive values to match the feasible population mean, and assigns them by ranking target controls.}
    \label{fig:architecture}
    
\end{figure}

\method{} adapts source response descriptors using the target panel and refines the predicted mean shift using perturbation identity (Figure~\ref{fig:architecture}a).
For each gene, it selects the number of expressing cells and scales their positive values so that the resulting $N$-cell profile matches the feasible predicted mean.
A learned allocator ranks the sampled target controls separately for each gene and assigns the ordered positive values to the highest-ranking cells.

\subsection{Structured Empirical Response}
\label{sec:response-representation}

We scale each cell's log1p expression vector $L$ as $z=L/\gamma$, where $\gamma>0$ is fixed. We write vectors as rows and apply scalar functions and division elementwise.
For an observed pair $(c,p)$, let $m_{cp},m_c^0\in\mathbb R^{1\times G}$ denote perturbed and control means.
We represent each response with three descriptor families: the mean shift $\delta_{cp}=m_{cp}-m_c^0$, the expressing fraction (occurrence) $\pi_{cp}\in[0,1]^{1\times G}$ encoded by a residual logit $\ell_{cp}$, and positive-expression quantiles $q_{cp,1},\ldots,q_{cp,K}$ at levels $0<\tau_1<\cdots<\tau_K<1$.
For genes with no positive observations, we set all $K$ quantiles to zero and include them in the loss.

For a gene with positive expression, $m_{cp,g}=\pi_{cp,g}\mathbb E[z_g\mid z_g>0]$.
We use a reference cap $C>0$ to relate occurrence to the mean.
When $z_g\leq C$, the expressing fraction must be at least $m_{cp,g}/C$. This motivates the residual coordinate
\begin{equation}
\rho_{cp}
    = \operatorname{clip}(m_{cp}/C,0,1-\epsilon),\qquad
\ell_{cp}
    = \operatorname{logit}\!\left[
       \operatorname{clip}\!\left(
       \frac{\pi_{cp}-\rho_{cp}}{1-\rho_{cp}},
       \eta,1-\eta\right)\right].
\label{eq:occurrence}
\end{equation}
With $\epsilon,\eta\in(0,1/2)$, clipping keeps the logit finite even when observations exceed $C$.

For each source in $\mathcal S_{c,p}$, we compute $\delta_{sp}$ relative to its own controls and derive $\ell_{sp}$ and $q_{sp,1},\ldots,q_{sp,K}$ from perturbed cells.
We use the coordinate-wise Huber estimate in Appendix~\ref{app:implementation} to aggregate these descriptors across sources into $R_{cp}\in\mathbb R^{(K+2)\times G}$. If $\mathcal S_{c,p}$ is empty, we set $R_{cp}=0$.

A common gene basis allows shared low-rank factors to adapt mean and shape descriptors jointly.
Truncated randomized SVD of centered training mean shifts gives $B\in\mathbb R^{G\times d}$ with $B^\top B=I_d$.
We project source descriptors ($H_{cp}=R_{cp}B$) and observed target-panel descriptors onto $B$, then standardize each family by its median and scaled median absolute deviation.
Both $B$ and the family normalizers are fitted exclusively on $\mathcal I_{\mathrm{tr}}$ and held fixed.

\subsection{Source-Preserving Context Adaptation}
\label{sec:context-adaptation}

Let $n_c$ denote the number of training perturbations in context $c$ with target responses and matched controls, including perturbations without source responses. For each descriptor row, we center the standardized source and target coordinates separately over these same $n_c$ perturbations.
Let $h\in\mathbb R^{1\times d}$ denote a standardized, centered source row.

For descriptor family $f\in\{\delta,\ell,q\}$ (mean shift, occurrence logit, or positive quantiles), we apply
\begin{equation}
T_{c,f}(h)
    = \kappa_{c,f}\bigl[h+(hV_c)U_c^\top\bigr]
      +a_{c,f}\mathbf 1,
\label{eq:operator}
\end{equation}
where $U_c,V_c\in\mathbb R^{d\times r_c}$ define the shared low-rank mixing term.
Each family has its own scale $\kappa_{c,f}>0$ and offset $a_{c,f}\in\mathbb R$. All $K$ quantile rows share one set of parameters.
Adding the target centers and reversing standardization gives $\widehat H_{cp}$.

We specify a minimum panel size $n_{\min}$ and a maximum rank $r_{\max}$. When $n_c\geq n_{\min}$, we set $r_c=\min(r_{\max},n_c-1,d)$.
Otherwise, we skip centering and adaptation ($\widehat H_{cp}=H_{cp}$) and apply only the identity residual of Section~\ref{sec:identity-residual}.

Figure~\ref{fig:architecture}b shows how we preserve source variation outside $B$ by back-projecting only the update:
\begin{equation}
\widehat R_{cp}
    = R_{cp}+(\widehat H_{cp}-H_{cp})B^\top.
\label{eq:tail}
\end{equation}
Consequently, $\widehat R_{cp}(I_G-BB^\top)=R_{cp}(I_G-BB^\top)$: the update preserves the component of each source descriptor orthogonal to $B$.
The rows of $\widehat R_{cp}$ give the empirical mean response $\widehat\delta_{cp}^{\mathrm{emp}}$, adapted occurrence logits $\widehat\ell_{cp}$, and adapted positive quantiles $\widehat q_{cp,1},\ldots,\widehat q_{cp,K}$.

We fit the map by minimizing the mean of three normalized losses on the target panel. For each family $f$, the fixed normalizer $\nu_f$ is the positive reference loss for unadapted source transfer (Appendix~\ref{app:implementation}).
\begin{equation}
\mathcal L_{\mathrm{emp}}
    = \frac{1}{3}\sum_{f\in\{\delta,\ell,q\}}
      \frac{\mathcal L_f}{\nu_f}.
\label{eq:empirical-loss}
\end{equation}
Here $\mathcal L_\delta$ averages SmoothL1 and cosine losses.
For occurrence, $\mathcal L_\ell$ applies binary cross-entropy to predicted and target probabilities restored from their respective feasible means and logits before identity correction (Equation~\ref{eq:support}).
For positive expression, $\mathcal L_q$ applies pinball loss at each $\tau_k$ to empirical and predicted quantiles after enforcing nonnegativity and monotonicity.

\subsection{Bounded Identity Residual}
\label{sec:identity-residual}

We use perturbation identity to predict the component of the empirical mean error shared across contexts within a dataset.
The frozen features $e_p\in\mathbb R^{1\times d_e}$ are ESM2 embeddings for proteins \citep{lin2023esm} or molecular fingerprints for chemicals.
An MLP with support and sign heads $h_{\mathrm{supp}}$ and $h_{\mathrm{sign}}$ predicts the basis coefficients
\begin{equation}
\begin{aligned}
\xi_p
    &= \boldsymbol\sigma_r
       \odot\operatorname{sigmoid}\!\bigl(h_{\mathrm{supp}}(e_p)\bigr)
       \odot\tanh\!\bigl(h_{\mathrm{sign}}(e_p)\bigr),\\
\widehat\delta_{cp}
    &= \widehat\delta_{cp}^{\mathrm{emp}}+\alpha\xi_pB^\top.
\end{aligned}
\label{eq:identity}
\end{equation}
Here $\boldsymbol\sigma_r\in\mathbb R_{>0}^{1\times d}$ is a training residual scale and $\alpha=\operatorname{sigmoid}(\beta)$ is one learned shrinkage scalar per dataset.
The gates bound each correction by $|\xi_{p,j}|\leq\sigma_{r,j}$.
The residual updates only the mean descriptor, which in turn constrains the realized expressing fraction and positive values.

We cross-fit the adapter and residual head by perturbation identity. First, we train the residual head without shrinkage ($\alpha=1$ in Equation~\ref{eq:identity}) on mean-shift errors for identities held out from adapter fitting.
Second, we estimate $\alpha$ from out-of-fold predictions of auxiliary residual heads (Appendix~\ref{app:implementation}). At inference, we combine the full adapter and residual head using the learned $\alpha$.

\subsection{Mean-Compatible Cell Realization}
\label{sec:cell-realization}

For a query $(c,p_*)$ and requested cell count $N$, let $\bar C=C(1-2\epsilon)$ be the generation cap and $\mu=\operatorname{clip}(m_c^0+\widehat\delta_{cp_*},0,\bar C)$ the feasible mean.
Write $\widehat\ell=\widehat\ell_{cp_*}$ and suppress query indices on the subsequent realization variables.
We recover each gene's predicted expressing fraction and choose the number of expressing cells (Figure~\ref{fig:architecture}c):
\begin{equation}
\begin{aligned}
\widehat\pi
    &= \mu/C+(1-\mu/C)\operatorname{sigmoid}(\widehat\ell),\\
k_g
    &= \begin{cases}
       0, & \mu_g=0,\\
       \min\!\left(N,
       \max\!\left\{\operatorname{round}(N\widehat\pi_g),
       \left\lceil N\mu_g/\bar C\right\rceil\right\}\right),
       & \mu_g>0.
       \end{cases}
\end{aligned}
\label{eq:support}
\end{equation}
The lower bound ensures $k_g\bar C\geq N\mu_g$, so the positive cells can carry the required expression total.
For $\mu_g=0$, all cells have zero expression. For $\mu_g>0$, Appendix~\ref{app:implementation} bounds the deviation of $k_g/N$ from $\widehat\pi_g$ due to rounding and the capacity constraint.

For $\mu_g>0$, we make the adapted positive quantiles nonnegative and monotone, then interpolate them to $k_g$ values.
We impose a positive lower bound so that $0<v_{g1}\leq\cdots\leq v_{gk_g}$.
Capped scaling chooses $\lambda_g\geq0$ such that
\begin{equation}
\widetilde z_{gi}=\min(\lambda_gv_{gi},\bar C),
\qquad
\sum_{i=1}^{k_g}\widetilde z_{gi}=N\mu_g.
\label{eq:positive-realization}
\end{equation}
The sum of capped values is continuous and nondecreasing in $\lambda_g$. It starts at zero and reaches $k_g\bar C\geq N\mu_g$ because every $v_{gi}$ is positive, so a solution exists.
The predicted mean and realized expressing fraction determine the mean expression among expressing cells, $N\mu_g/k_g$. Capped scaling preserves the order of positive values but may change their magnitudes or introduce ties at $\bar C$.

To assemble gene-wise marginals into cells, we train an encoder and allocator using sorted-expression loss and a smooth proxy for the expressing fraction (Appendix~\ref{app:allocator-details}).
At inference, we sample $N$ context-matched control anchors from $X_c^0$ and score them separately per gene with the learned allocator, combining log-transformed basal expression with a learned basis-space adjustment.
The $k_g$ highest-scoring anchors receive the ordered values $\widetilde z_{gi}$ in ascending score order, and remaining entries are zero.
By construction, the resulting matrix $\widehat Z\in[0,\bar C]^{N\times G}$ satisfies
\[
\frac{1}{N}\sum_{i=1}^{N}\widehat Z_{ig}=\mu_g,
\qquad
\widehat X_{cp_*}=\gamma\widehat Z.
\]
The final equality restores log1p units for evaluation, and Algorithm~\ref{alg:cohere-prediction} summarizes prediction.

\section{Experiments}
\subsection{Evaluation Protocol}

\paragraph{Benchmarks.}
Our primary benchmarks are PBMC cytokine responses and Replogle--Nadig CRISPRi \citep{replogle2022genomescale,nadig2025transcriptome}. We use the same STATE-style splits as PerturbDiff \citep{yuan2026perturbdiff}. On PBMC, source responses come from the same cell type in other donors.
For the four external benchmarks, we use the PerturBench splits \citep{wu2025perturbench} for SciPlex3 (highest dose), Frangieh21, OP3, and McFaline.
We fit models separately for each dataset and retain queries without source responses, including eight Nadig perturbations (Table~\ref{tab:nadig-source-coverage}).
In OP3, six of the 144 test queries each share a cell-type--compound pair with one training cell.

\paragraph{Baselines and selection.}
Direct transfer (Direct) uses \method{}'s cell construction with unadapted source descriptors.
We compare \method{} with Direct, the applicable grouped-mean baselines, CPA \citep{lotfollahi2023cpa}, CellFlow \citep{klein2025cellflow}, scGen \citep{lotfollahi2019scgen}, scPILOT \citep{wang2026scpilot}, STATE \citep{adduri2026state}, and PerturbDiff \citep{yuan2026perturbdiff} on matched populations and genes.
For genetic screens, we also include TxPert \citep{wenkel2026txpert}.
We evaluate Rhaister \citep{svensson2026rhaister} separately on shared perturbations.
We train STATE from scratch on all six datasets. We use the two released PerturbDiff variants (scratch and fine-tuned) on PBMC and Nadig and train PerturbDiff from scratch on the four external benchmarks.

We use seed 42 for the main comparisons and assess variability across three seeds on PBMC and Nadig (Appendix~\ref{app:training-seeds}). We select checkpoints for newly trained models on target validation data.
For \method{}, we average metric ranks within each of four families and select the checkpoint with the lowest mean rank across families (Appendix~\ref{app:implementation}).

\paragraph{Metrics.}
We report 13 Cell-Eval metrics \citep{adduri2026state}. PDCorr is the Pearson correlation of predicted and observed mean shifts from controls. MSE and MAE measure errors in post-perturbation means. PDS uses L1, L2, or cosine distance to assess how well predictions distinguish perturbations.

Wilcoxon rank-sum tests compare observed and predicted populations separately with matched controls. In each population, we identify DE genes using a threshold of $q<0.05$, where $q$ is the Benjamini--Hochberg (BH) adjusted $p$-value. We rank genes by the predicted significance score $\min(10,-\log_{10}q)$ and use AUROC and AUPRC (average precision) to assess recovery of the observed DE genes.
DEOver and DEPrec measure DE-list overlap and precision. DirAgr and LFCSpear assess agreement in the signs and ranks of log fold changes (LFCs), respectively. ES measures the Spearman correlation between predicted and observed DE gene counts across perturbations with at least one observed DE gene.

PBMC DE tests pool cells by cytokine across donors and cell types. We compute ES across perturbations and average the other 12 metrics over cytokines on PBMC and perturbed genes on Nadig. External benchmarks weight contexts equally (Appendix~\ref{app:protocol}). We estimate paired 95\% intervals from 2,000 bootstrap resamples of perturbation identities with models held fixed (Appendix~\ref{app:paired-controls}).

\begin{table}[t]
\caption{\textbf{Primary benchmark test results.}
Direct adds source mean shifts to target control means and reuses source shape descriptors. Mean / perturbation averages training responses by identity.
Blue shades mark the top three distinct values per metric and dataset at displayed precision, with the best in bold. Arrows give preferred directions. Dashes denote undefined values.
PDS$_1$ and PDS$_2$ use L1 and L2 distances.
$^*$For the eight Nadig queries without source responses, Mean / perturbation samples cells from the target control population with replacement.}
\label{tab:primary}
\centering\resulttablefont
\begin{tabular}{@{}>{\raggedright\arraybackslash}p{\resultmethodwidth}>{\centering\arraybackslash}p{\resultwidewidth}>{\centering\arraybackslash}p{\resultwidewidth}>{\centering\arraybackslash}p{\resultmetricwidth}>{\centering\arraybackslash}p{\resultmetricwidth}>{\centering\arraybackslash}p{\resultlfcwidth}>{\centering\arraybackslash}p{\resultmetricwidth}>{\centering\arraybackslash}p{\resultmetricwidth}>{\centering\arraybackslash}p{\resultwidewidth}>{\centering\arraybackslash}p{\resultmetricwidth}>{\centering\arraybackslash}p{\resultmetricwidth}>{\centering\arraybackslash}p{\resultmetricwidth}>{\centering\arraybackslash}p{\resultmetricwidth}>{\centering\arraybackslash}p{\resultmetricwidth}@{}}
\toprule
Method & {\fontsize{6}{7}\selectfont\resultheader{DEOver\kern0.4pt$\scriptstyle\uparrow$}} & {\fontsize{6}{7}\selectfont\resultheader{DEPrec\kern0.4pt$\scriptstyle\uparrow$}} & {\fontsize{6}{7}\selectfont\resultheader{ES\kern0.4pt$\scriptstyle\uparrow$}} & {\fontsize{6}{7}\selectfont\resultheader{DirAgr\kern0.4pt$\scriptstyle\uparrow$}} & {\fontsize{6}{7}\selectfont\resultheader{LFCSpear\kern0.4pt$\scriptstyle\uparrow$}} & {\fontsize{6}{7}\selectfont\resultheader{AUPRC\kern0.4pt$\scriptstyle\uparrow$}} & {\fontsize{6}{7}\selectfont\resultheader{AUROC\kern0.4pt$\scriptstyle\uparrow$}} & {\fontsize{6}{7}\selectfont\resultheader{PDCorr\kern0.4pt$\scriptstyle\uparrow$}} & {\fontsize{6}{7}\selectfont\resultheader{MSE\kern0.4pt$\scriptstyle\downarrow$}} & {\fontsize{6}{7}\selectfont\resultheader{MAE\kern0.4pt$\scriptstyle\downarrow$}} & {\fontsize{6}{7}\selectfont\resultheader{PDS$_1$\kern0.4pt$\scriptstyle\uparrow$}} & {\fontsize{6}{7}\selectfont\resultheader{PDS$_2$\kern0.4pt$\scriptstyle\uparrow$}} & {\fontsize{6}{7}\selectfont\resultheader{PDS$_{\cos}$\kern0.4pt$\scriptstyle\uparrow$}} \\
\midrule
\multicolumn{14}{c}{\textbf{PBMC}} \\
\midrule
Mean / perturbation & \cellcolor{rank3}0.561 & 0.542 & 0.019 & 0.741 & 0.478 & 0.542 & 0.505 & 0.642 & 8.5e-4 & 0.013 & 0.730 & 0.777 & 0.787 \\
Mean / cell type & 0.503 & 0.539 & -0.095 & 0.635 & 0.245 & 0.539 & 0.499 & 0.398 & 6.5e-4 & 0.009 & 0.627 & 0.595 & 0.608 \\
Mean / batch & 0.560 & 0.539 & -0.226 & 0.738 & 0.507 & 0.539 & 0.500 & 0.508 & 5.7e-4 & 0.007 & 0.621 & 0.593 & 0.630 \\
Mean / overall & 0.555 & 0.539 & -- & 0.658 & 0.250 & 0.539 & 0.499 & 0.408 & 1.0e-3 & 0.013 & 0.508 & 0.508 & 0.508 \\
CPA & 0.384 & 0.539 & 0.213 & 0.617 & 0.141 & 0.539 & 0.499 & 0.422 & 5.7e-4 & 0.010 & 0.632 & 0.606 & 0.661 \\
CellFlow & 0.441 & 0.540 & -0.023 & 0.596 & 0.270 & 0.540 & 0.501 & 0.588 & 3.9e-4 & 0.009 & 0.729 & 0.776 & 0.847 \\
scGen & 0.400 & 0.539 & -0.316 & 0.629 & 0.297 & 0.539 & 0.500 & 0.675 & 2.2e-4 & 0.007 & 0.881 & 0.896 & 0.967 \\
scPILOT & 0.355 & 0.539 & 0.008 & 0.450 & 0.135 & 0.539 & 0.499 & 0.299 & 1.7e-3 & 0.031 & 0.706 & 0.765 & 0.750 \\
PerturbDiff scratch & 0.560 & 0.579 & 0.274 & 0.752 & 0.520 & 0.612 & 0.615 & 0.817 & 1.9e-4 & \cellcolor{rank3}0.006 & \cellcolor{rank2}0.973 & \cellcolor{rank2}0.974 & \cellcolor{rank2}0.986 \\
PerturbDiff fine-tuned & 0.527 & \cellcolor{rank3}0.585 & \cellcolor{rank3}0.429 & 0.701 & 0.431 & \cellcolor{rank2}0.644 & \cellcolor{rank2}0.659 & 0.705 & 3.2e-4 & 0.008 & 0.941 & 0.959 & \cellcolor{rank3}0.971 \\
STATE & 0.511 & 0.564 & 0.015 & \cellcolor{rank3}0.774 & \cellcolor{rank3}0.536 & 0.594 & 0.600 & \cellcolor{rank3}0.826 & \cellcolor{rank3}1.5e-4 & \cellcolor{rank2}0.005 & 0.960 & \cellcolor{rank3}0.968 & 0.969 \\
Direct transfer & \cellcolor{rank1}\textbf{0.638} & \cellcolor{rank1}\textbf{0.619} & \cellcolor{rank2}0.847 & \cellcolor{rank2}0.856 & \cellcolor{rank1}\textbf{0.740} & \cellcolor{rank1}\textbf{0.724} & \cellcolor{rank1}\textbf{0.718} & \cellcolor{rank2}0.852 & \cellcolor{rank2}1.2e-4 & \cellcolor{rank1}\textbf{0.004} & \cellcolor{rank3}0.964 & 0.955 & \cellcolor{rank1}\textbf{0.991} \\
\textbf{\method{}} & \cellcolor{rank2}0.597 & \cellcolor{rank2}0.591 & \cellcolor{rank1}\textbf{0.854} & \cellcolor{rank1}\textbf{0.857} & \cellcolor{rank2}0.716 & \cellcolor{rank3}0.643 & \cellcolor{rank3}0.646 & \cellcolor{rank1}\textbf{0.896} & \cellcolor{rank1}\textbf{9.2e-5} & \cellcolor{rank1}\textbf{0.004} & \cellcolor{rank1}\textbf{0.985} & \cellcolor{rank1}\textbf{0.977} & \cellcolor{rank1}\textbf{0.991} \\
\midrule
\multicolumn{14}{c}{\textbf{Nadig}} \\
\midrule
Mean / perturbation$^*$ & 0.161 & 0.103 & 0.352 & 0.558 & 0.063 & 0.118 & 0.486 & 0.048 & 9.8e-2 & 0.204 & 0.579 & 0.597 & 0.606 \\
Mean / cell type & 0.179 & 0.097 & 0.334 & 0.758 & \cellcolor{rank3}0.617 & 0.103 & 0.381 & \cellcolor{rank3}0.412 & 8.5e-3 & 0.057 & 0.502 & 0.505 & 0.502 \\
Mean / batch & 0.113 & 0.103 & 0.340 & 0.436 & -0.134 & 0.113 & 0.447 & 0.002 & 7.1e-2 & 0.175 & 0.505 & 0.505 & 0.506 \\
Mean / overall & 0.114 & 0.103 & 0.334 & 0.438 & -0.136 & 0.114 & 0.450 & -0.001 & 7.2e-2 & 0.177 & 0.502 & 0.503 & 0.501 \\
CPA & 0.087 & 0.088 & 0.335 & 0.644 & 0.221 & 0.099 & 0.356 & 0.216 & 1.0e-2 & 0.063 & 0.505 & 0.508 & 0.509 \\
CellFlow & 0.166 & 0.094 & 0.669 & 0.775 & 0.548 & 0.102 & 0.339 & 0.387 & \cellcolor{rank2}6.5e-3 & \cellcolor{rank2}0.052 & 0.667 & 0.676 & 0.611 \\
scGen & 0.155 & 0.098 & 0.697 & \cellcolor{rank3}0.803 & 0.539 & 0.105 & 0.383 & 0.396 & 7.2e-3 & \cellcolor{rank3}0.055 & 0.680 & 0.698 & 0.672 \\
scPILOT & 0.090 & 0.096 & 0.510 & 0.670 & 0.400 & 0.107 & 0.439 & 0.222 & 1.5e-2 & 0.087 & 0.627 & 0.630 & 0.678 \\
TxPert & 0.102 & 0.089 & 0.600 & 0.715 & 0.332 & 0.108 & 0.432 & 0.268 & 9.9e-3 & 0.066 & 0.577 & 0.592 & 0.649 \\
PerturbDiff scratch & 0.180 & 0.166 & 0.565 & 0.759 & 0.451 & 0.247 & 0.647 & 0.347 & 1.5e-2 & 0.081 & 0.691 & 0.696 & 0.578 \\
PerturbDiff fine-tuned & \cellcolor{rank2}0.211 & \cellcolor{rank2}0.188 & \cellcolor{rank3}0.758 & 0.782 & 0.534 & \cellcolor{rank3}0.295 & \cellcolor{rank3}0.685 & 0.375 & 1.5e-2 & 0.079 & \cellcolor{rank3}0.754 & \cellcolor{rank3}0.762 & 0.635 \\
STATE & 0.183 & \cellcolor{rank3}0.177 & \cellcolor{rank1}\textbf{0.788} & \cellcolor{rank2}0.872 & \cellcolor{rank2}0.702 & \cellcolor{rank2}0.321 & 0.683 & \cellcolor{rank2}0.460 & \cellcolor{rank1}\textbf{5.3e-3} & \cellcolor{rank1}\textbf{0.050} & \cellcolor{rank2}0.801 & \cellcolor{rank2}0.820 & \cellcolor{rank1}\textbf{0.833} \\
Direct transfer & \cellcolor{rank3}0.184 & 0.146 & 0.711 & 0.802 & 0.564 & 0.210 & \cellcolor{rank2}0.687 & 0.337 & 9.4e-3 & 0.063 & 0.686 & 0.697 & \cellcolor{rank2}0.775 \\
\textbf{\method{}} & \cellcolor{rank1}\textbf{0.249} & \cellcolor{rank1}\textbf{0.207} & \cellcolor{rank2}0.782 & \cellcolor{rank1}\textbf{0.886} & \cellcolor{rank1}\textbf{0.711} & \cellcolor{rank1}\textbf{0.332} & \cellcolor{rank1}\textbf{0.768} & \cellcolor{rank1}\textbf{0.478} & \cellcolor{rank3}6.6e-3 & 0.056 & \cellcolor{rank1}\textbf{0.840} & \cellcolor{rank1}\textbf{0.862} & \cellcolor{rank3}0.746 \\
\bottomrule
\end{tabular}

\end{table}

\subsection{Prediction Across Six Benchmarks}

\begin{table}[!t]
\centering\small
\caption{\textbf{Context adaptation and identity correction.} Direct transfers the source descriptors unchanged. The empirical backbone uses the adapter from Section~\ref{sec:context-adaptation} without identity correction. Bold and underlining indicate the best and second-best values, respectively.}
\label{tab:direct-core}
\setlength{\tabcolsep}{2pt}
\begin{tabular*}{\linewidth}{@{\extracolsep{\fill}}lcccccc@{}}
\toprule
& \multicolumn{3}{c}{\textbf{PBMC}} & \multicolumn{3}{c}{\textbf{Nadig}} \\
\cmidrule(lr){2-4}\cmidrule(l){5-7}
Method & PDCorr$\uparrow$ & MSE$\downarrow$ & AUPRC$\uparrow$ & PDCorr$\uparrow$ & MSE$\downarrow$ & AUPRC$\uparrow$ \\
\midrule
Direct transfer & 0.85218 & 1.221\,\texttimes\,10\textsuperscript{\textminus 4} & \textbf{0.72353} & 0.33724 & 9.388\,\texttimes\,10\textsuperscript{\textminus 3} & 0.21017 \\
Empirical backbone & \underline{0.89570} & \underline{9.232\,\texttimes\,10\textsuperscript{\textminus 5}} & 0.64340 & \underline{0.47468} & \underline{6.614\,\texttimes\,10\textsuperscript{\textminus 3}} & \underline{0.32927} \\
\method{} & \textbf{0.89572} & \textbf{9.221\,\texttimes\,10\textsuperscript{\textminus 5}} & \underline{0.64345} & \textbf{0.47792} & \textbf{6.612\,\texttimes\,10\textsuperscript{\textminus 3}} & \textbf{0.33193} \\
\bottomrule
\end{tabular*}
\end{table}

\method{} ranks among the top three methods in both PDCorr and DE AUPRC across all six benchmarks (Tables~\ref{tab:primary}, \ref{tab:external-transfer}, and~\ref{tab:external-sciplex3}--\ref{tab:external-mcfaline}).
It leads in PDCorr on PBMC, Nadig, and McFaline and in DE AUPRC on Nadig, Frangieh21, and OP3. On Nadig, it also achieves the highest AUROC ($0.768$).

\paragraph{Direct transfer and context adaptation.}
With the full training panels, the empirical backbone improves PDCorr and reduces MSE relative to Direct on PBMC and Nadig (Table~\ref{tab:direct-core}). Across 72 PBMC donor--cell-type contexts, MSE reductions correlate with source--target differences in training responses (Pearson $r=0.713$) and control means ($r=0.511$, Appendix~\ref{app:panel-size}).
Panel adaptation raises AUPRC from $0.2102$ to $0.3293$ on Nadig but lowers it from $0.7235$ to $0.6434$ on pooled PBMC. Identity correction further raises AUPRC to $0.3319$ on Nadig and has little effect on PBMC.

We retrain the backbone on nested panels (Table~\ref{tab:panel-size}) and test panel-free \method{} (Appendix~\ref{app:no-target-panel}).
On Nadig, the backbone's AUPRC gain over Direct rises from $0.0827$ to $0.1191$ as panel size grows from 100 to 900. For all three PBMC panels, it trails Direct by $0.0791$--$0.0840$ in pooled AUPRC.

On pooled PBMC, \method{} trails Direct in AUPRC, and DE precision falls from $0.619$ to $0.591$ (Table~\ref{tab:primary}). Mean significance scores rise by $1.26$ for observed non-DE genes and $0.23$ for DE genes.
Within each donor--cell-type pair, we recompute DE labels using matched controls and rank genes by unadjusted $p$-values computed in log space (stable log-$p$ scoring). In this local evaluation, \method{} achieves higher mean AUPRC than Direct ($0.2668$ vs.\ $0.2360$, Appendix~\ref{app:negative-transfer-detail}).

\paragraph{Learned predictors.}
\method{} achieves higher PDCorr and lower MSE than both PerturbDiff variants on PBMC and Nadig (Table~\ref{tab:primary}). In DE AUPRC, \method{} outperforms both variants on Nadig. On PBMC, it surpasses the scratch model but trails the fine-tuned model by $0.001$.

Across all three seeds, \method{} achieves higher PDCorr and AUPRC than STATE on both datasets, with mean AUPRC gains of $0.0458$ on PBMC and $0.0138$ on Nadig (Appendix~\ref{app:training-seeds}).
On Nadig at seed 42, STATE has lower MSE and MAE, whereas \method{}'s AUPRC is higher by $0.01087$ (paired 95\% interval $[-0.00172,0.02431]$, Table~\ref{tab:baseline-score-sensitivity}).

On shared perturbations, \method{} outperforms Rhaister in PDCorr, MSE, and MAE on both primary benchmarks, while Rhaister leads in local AUPRC under capped scoring (Table~\ref{tab:rhaister-comparison} and Appendix~\ref{app:rhaister-comparison}).

\begin{figure}[t]
\centering
\includegraphics[width=\linewidth]{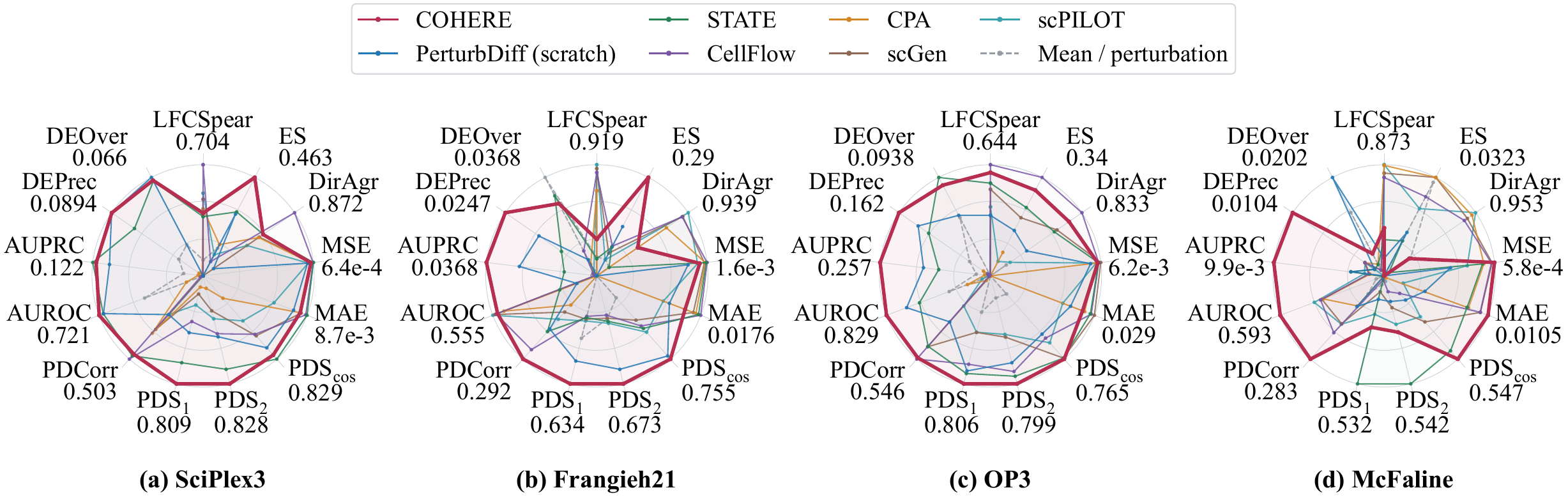}
\caption{\textbf{Eight methods on four external benchmarks.} Within each dataset, we min--max normalize each metric across the eight methods and label each axis with the best raw value. We reverse the MSE and MAE axes so that larger radii indicate better performance.}
\label{fig:external}
\end{figure}

\begin{table}[t]
\centering\small
\caption{\textbf{Direct transfer and full COHERE on four external benchmarks.}
Contexts receive equal weight. Bold marks the better value in each pair.}
\label{tab:external-transfer}
\begin{tabular*}{\linewidth}{@{\extracolsep{\fill}}lcccccc@{}}
\toprule
& \multicolumn{2}{c}{PDCorr$\uparrow$} & \multicolumn{2}{c}{MSE$\downarrow$} & \multicolumn{2}{c}{AUPRC$\uparrow$}\\
\cmidrule(lr){2-3}\cmidrule(lr){4-5}\cmidrule(lr){6-7}
Dataset & Direct & COHERE & Direct & COHERE & Direct & COHERE\\
\midrule
SciPlex3 & 0.1999 & \textbf{0.4807} & 1.294\,\texttimes\,10\textsuperscript{\textminus 3} & \textbf{9.551\,\texttimes\,10\textsuperscript{\textminus 4}} & 0.1085 & \textbf{0.1198}\\
Frangieh21 & \textbf{0.2974} & 0.2923 & \textbf{1.974\,\texttimes\,10\textsuperscript{\textminus 3}} & 2.696\,\texttimes\,10\textsuperscript{\textminus 3} & 0.0291 & \textbf{0.0368}\\
OP3 & 0.5125 & \textbf{0.5406} & \textbf{6.395\,\texttimes\,10\textsuperscript{\textminus 3}} & 1.042\,\texttimes\,10\textsuperscript{\textminus 2} & 0.2265 & \textbf{0.2568}\\
McFaline & 0.2584 & \textbf{0.2827} & 6.064\,\texttimes\,10\textsuperscript{\textminus 4} & \textbf{5.769\,\texttimes\,10\textsuperscript{\textminus 4}} & \textbf{0.0102} & 0.0099\\
\bottomrule
\end{tabular*}
\end{table}

\paragraph{External benchmarks.}
Among the eight methods in Figure~\ref{fig:external}, \method{} ranks first or second on every PDS metric across all four datasets. It leads in DE AUPRC on Frangieh21, OP3, and McFaline and trails only STATE on SciPlex3 ($0.1198$ vs.\ $0.1223$). Tables~\ref{tab:external-sciplex3}--\ref{tab:external-mcfaline} give full results.

On SciPlex3, \method{} improves all three metrics over Direct (Table~\ref{tab:external-transfer}), more than doubling PDCorr from $0.1999$ to $0.4807$. On Frangieh21 and OP3, the AUPRC gains come at the cost of higher MSE. The AUPRC advantage over Direct and PerturbDiff trained from scratch persists when we restrict the OP3 comparison to the 138 disjoint queries (Appendix~\ref{app:op3-overlap}). On McFaline, \method{} achieves higher PDCorr and lower MSE than Direct but slightly lower AUPRC.

\begin{table}[t]
\centering\small
\caption{\textbf{Preserving source information outside the learned subspace.} The retrained subspace-only model reconstructs all descriptors from the response basis. COHERE adds the learned update to the original descriptors. Bold marks the better value in each pair.}
\label{tab:source-preservation-main}
\renewcommand{\arraystretch}{1.10}
\setlength{\tabcolsep}{3pt}
\begin{tabular*}{\linewidth}{@{\extracolsep{\fill}}lcccccc@{}}
\toprule
Method & PDCorr$\uparrow$ & MSE$\downarrow$ & MAE$\downarrow$ & DEOver$\uparrow$ & DEPrec$\uparrow$ & AUPRC$\uparrow$ \\
\midrule
\multicolumn{7}{c}{\textbf{PBMC}} \\
\midrule
Subspace-only & 0.8596 & 1.168\,\texttimes\,10\textsuperscript{\textminus 4} & 0.0046 & 0.4905 & 0.5374 & 0.5333 \\
\method{} & \textbf{0.8957} & \textbf{9.221\,\texttimes\,10\textsuperscript{\textminus 5}} & \textbf{0.0038} & \textbf{0.5973} & \textbf{0.5909} & \textbf{0.6434} \\
\midrule
\multicolumn{7}{c}{\textbf{Nadig}} \\
\midrule
Subspace-only & \textbf{0.4892} & \textbf{5.473\,\texttimes\,10\textsuperscript{\textminus 3}} & \textbf{0.0496} & 0.2008 & 0.1555 & 0.2063 \\
\method{} & 0.4779 & 6.612\,\texttimes\,10\textsuperscript{\textminus 3} & 0.0560 & \textbf{0.2485} & \textbf{0.2073} & \textbf{0.3319} \\
\bottomrule
\end{tabular*}
\end{table}

\subsection{Source Preservation and Model Complexity}

To test the value of source variation outside the subspace, we use $\widehat R_{cp}=\widehat H_{cp}B^\top$ in place of Equation~\ref{eq:tail} and retrain all affected stages under the same budgets and selection rules (Appendix~\ref{app:source-preservation}).

Relative to subspace-only reconstruction, preserving source variation improves DE-list overlap and precision on both datasets (Table~\ref{tab:source-preservation-main}). AUPRC rises by $0.11018$ on PBMC and $0.12558$ on Nadig, with paired 95\% intervals of $[0.10319,0.11731]$ and $[0.11491,0.13606]$, respectively (Table~\ref{tab:source-preservation-pbmc}).
All three mean-response metrics improve on PBMC but worsen on Nadig despite the DE gains.

\paragraph{Choice of basis.}
At $d=128$, a joint mean--shape basis captures a larger fraction of source--target differences in occurrence logits and positive quantiles than the mean-derived basis, but slightly less for mean shifts (Appendix~\ref{app:full-basis}). In the two-adapter comparison on Nadig (Table~\ref{tab:full-basis-all}), the joint basis improves AUPRC from $0.3322$ to $0.4480$ but increases MSE from $6.599 \times 10^{-3}$ to $7.025 \times 10^{-3}$.

\paragraph{Model complexity.}
On Nadig, sharing $(U_c,V_c)$ across families reduces the adapter's parameter count by 67\%, from 24,582 to 8,198 (Table~\ref{tab:parameter-counts}). AUPRC is similar for shared and independent factors ($0.3319$ vs.\ $0.3344$) with 4,000 and 2,000 updates per auxiliary fit, respectively (Appendix~\ref{app:complete-controls}).

The compact variant adapts mean shifts and occurrence while retaining source quantiles and omitting identity correction. Its mean AUPRC across three seeds is similar to that of full \method{} on PBMC ($0.6444$ vs.\ $0.6439$). On Nadig, full \method{} achieves higher AUPRC at every seed, raising the average from $0.3283$ to $0.3359$ and reducing average MSE by 4.3\% (Appendix~\ref{app:compact-seeds}).

\subsection{Marginal Shape and DE Ranking at Fixed Means}
\label{sec:sensitivity}

\begin{table}[t]
\centering\small
\caption{\textbf{AUPRC at fixed COHERE means.} Shape inputs are occurrence logits and positive quantiles. Gains use unrounded scores relative to source shape. Bold marks the higher AUPRC.}
\label{tab:shape-effects-main}
\renewcommand{\arraystretch}{1.10}
\setlength{\tabcolsep}{2pt}
\begin{tabular*}{\linewidth}{@{\extracolsep{\fill}}lcccccc@{}}
\toprule
Shape comparison & PBMC & Nadig & SciPlex3 & Frangieh21 & OP3 & McFaline \\
\midrule
Source shape & 0.6402 & 0.2506 & 0.1123 & 0.0324 & 0.2327 & 0.0094 \\
Adapted shape & \textbf{0.6434} & \textbf{0.3319} & \textbf{0.1198} & \textbf{0.0368} & \textbf{0.2568} & \textbf{0.0099} \\
\midrule
Absolute gain & +0.0032 & +0.0814 & +0.0075 & +0.0044 & +0.0241 & +0.0005 \\
Relative gain & +0.5\% & +32.5\% & +6.6\% & +13.5\% & +10.4\% & +4.8\% \\
\bottomrule
\end{tabular*}
\end{table}

\paragraph{Occurrence and positive expression.}
Comparing complete predictors can conflate mean and shape effects on DE ranking. To isolate shape effects, we vary occurrence logits and positive quantiles independently between source and adapted values, holding feasible means, controls, cell counts, ordering scores, and cell construction fixed.
Table~\ref{tab:shape-effects-main} and Figure~\ref{fig:core-mechanisms}a show that joint adaptation improves benchmark AUPRC on all six datasets. The largest gain occurs on Nadig, from $0.2506$ to $0.3319$ ($+32.5\%$).
Adapting occurrence improves AUPRC on all six datasets with either set of quantiles. On Nadig, the gain with source quantiles fixed is $0.07727$, or 95.0\% of the joint gain (Appendix~\ref{app:factorial}).

On pooled PBMC, replacing Direct's predicted means with \method{}'s while retaining the source logits and quantiles lowers AUPRC from $0.7235$ to $0.6402$. Shape adaptation partially offsets this decrease, raising AUPRC to $0.6434$.
At observed target means, shape adaptation raises AUPRC from $0.7573$ to $0.7652$ on PBMC and from $0.3200$ to $0.4888$ on Nadig (Table~\ref{tab:observedmeans}).

\paragraph{Sensitivity to significance ranking.}
The score cap of 10 ties genes with $q\leq10^{-10}$ at the top of the ranking. On PBMC at seed 42, shape adaptation at fixed predicted means changes AUPRC by $+0.00322$ with capped BH-adjusted scores and $-0.00065$ without the cap (Table~\ref{tab:stable-pbmc-ap}).
With stable log-$p$ scoring, the three-seed mean change is $-0.00008$ on PBMC and $+0.09830$ on Nadig (Table~\ref{tab:shape-across-seeds}). The PBMC gain depends on the cap, but the Nadig gain persists across all three rankings in Table~\ref{tab:factorial-score-sensitivity}.

\paragraph{Marginal fidelity.}
We assess marginal fidelity using the gene-wise Wasserstein-1 distance ($W_1$) between predicted and observed expression distributions, including zeros, and the mean absolute error in expressing fractions (occurrence MAE).
Relative to subspace-only reconstruction, preserving source variation lowers both errors on PBMC and Nadig (Table~\ref{tab:marginal-baselines-main}). Compared with STATE, \method{} achieves lower $W_1$ on PBMC but higher $W_1$ on Nadig.

At fixed predicted means, adapting both shape descriptors reduces $W_1$ relative to source shape by 3.8\% on PBMC and 34.3\% on Nadig.
With adapted occurrence fixed, quantile adaptation lowers $W_1$ from $0.0296$ to $0.0294$ on PBMC and from $0.1078$ to $0.1054$ on Nadig (Table~\ref{tab:marginal-full}). AUPRC, however, falls by $0.00028$ on PBMC and rises by $0.00409$ on Nadig (Table~\ref{tab:component-ablation-full-six}).

\paragraph{Estimating occurrence from controls.}
At fixed \method{} means and positive-quantile inputs, we replace learned occurrence with an isotonic mean--occurrence curve fitted to each context's controls. The curve lowers both $W_1$ and occurrence MAE on all six datasets and improves AUPRC on all but PBMC and OP3. Learned occurrence yields higher DE-list overlap on four datasets (Appendix~\ref{app:control-curve}).

\begin{table}[t]
\centering\small
\caption{\textbf{Marginal fidelity on primary benchmarks.} $W_1$ uses log1p units. Identities receive equal weight. Bold marks the lowest error and underlining the second lowest (Appendix~\ref{app:marginal-baselines}).}
\label{tab:marginal-baselines-main}
\setlength{\tabcolsep}{4pt}
\begin{tabular*}{\linewidth}{@{\extracolsep{\fill}}lcccc@{}}
\toprule
 & \multicolumn{2}{c}{\textbf{PBMC}} & \multicolumn{2}{c}{\textbf{Nadig}} \\
\cmidrule(lr){2-3}\cmidrule(l){4-5}
Method & $W_1\downarrow$ & Occ. MAE$\downarrow$ & $W_1\downarrow$ & Occ. MAE$\downarrow$ \\
\midrule
\method{} & \textbf{0.0294} & \underline{0.0392} & \underline{0.1054} & \underline{0.1005} \\
STATE & \underline{0.0310} & 0.0467 & \textbf{0.0739} & 0.1049 \\
PerturbDiff scratch & 0.0332 & \textbf{0.0319} & 0.1287 & 0.1041 \\
PerturbDiff fine-tuned & 0.0352 & 0.0448 & 0.1135 & \textbf{0.0967} \\
Subspace-only (retrained) & 0.0588 & 0.2559 & 0.1286 & 0.1478 \\
\bottomrule
\end{tabular*}

\end{table}

\subsection{Reconstruction at Fixed Baseline Means}
We use unadapted source shape and \method{}'s cell realization to reconstruct populations at the gene-wise means predicted by STATE and PerturbDiff trained from scratch (Table~\ref{tab:baseline-reconstruction}).
On PBMC, reconstruction raises AUPRC from $0.5941$ to $0.7229$ for STATE and from $0.6111$ to $0.7414$ for PerturbDiff. Both reconstructions surpass \method{} in AUPRC on PBMC ($0.6434$) but trail it on the other five benchmarks (Tables~\ref{tab:direct-core} and~\ref{tab:external-reconstruction}). Relative to the original predictions, reconstruction raises AUPRC for both models on OP3 but lowers it on Nadig and SciPlex3.

For panel-free evaluation, we train and validate STATE on disjoint source groups. At fixed STATE means, reconstruction with source shape descriptors again raises PBMC AUPRC ($0.6069$ to $0.7029$). On Nadig, reconstruction lowers AUPRC in the main benchmark but raises it in the panel-free setting ($0.1581$ to $0.1812$ on 314 source-supported identities with defined scores, Table~\ref{tab:stateplugin}).
Thus, DE recovery can vary with marginal expression distributions even at fixed gene-wise means.

\section{Discussion and Conclusion}
A low-dimensional subspace can capture shared changes across contexts even when information important for DE recovery lies outside it. \method{} learns a low-rank update from a partial target panel and applies it to the original source descriptors. On PBMC and Nadig, the empirical backbone improves mean prediction over Direct. Retaining source variation outside the subspace improves both DE recovery and marginal fidelity relative to subspace-only reconstruction.

At fixed predicted means, shape adaptation improves benchmark DE AUPRC on all six datasets. On PBMC and Nadig, the gain persists even when we use the observed target means, as shown in Table~\ref{tab:observedmeans}.
In both settings, changes in expressing fractions account for most of the gain, consistent with their role in determining how many perturbed cells outrank zero-valued controls.
Adapting positive quantiles further lowers $W_1$ on both primary benchmarks. The two interventions in Appendices~\ref{app:equal-positive} and~\ref{app:control-curve} illustrate how marginal fidelity and DE ranking can diverge.
On Nadig, equalizing positive values within each gene increases $W_1$ yet improves DE AUPRC. On OP3, estimating occurrence from the control curve lowers $W_1$ but reduces DE AUPRC.
Whereas $W_1$ compares predicted and observed expression distributions, the Wilcoxon test compares perturbed cells with controls using ranks.

On Nadig, the trade-off between mean accuracy and DE recovery motivates learning response bases that balance both objectives (Appendix~\ref{app:full-basis}). The permutation experiment in Appendix~\ref{app:gene-correlations} illustrates how cross-gene correlations can change even when gene-wise marginals remain fixed. Explicitly modeling these dependencies during cell allocation could improve joint expression structure.
Our findings support jointly adapting mean shifts and distributional shape across contexts while preserving perturbation-specific information from measured responses.

\label{main:end}
\clearpage
\subsection*{AI Use Statement}
Generative AI tools were used for language editing and polishing. The authors reviewed all AI-assisted revisions and take responsibility for the final content of the manuscript.

\subsection*{Ethics Statement}
We analyze public single-cell datasets without new human or animal experiments. Predictions require experimental validation before biological or clinical use. Derived data remain subject to the original access and licensing terms.

\subsection*{Reproducibility Statement}
The source code is publicly available at \url{https://github.com/NozomiMizore/COHERE}.
Appendix~\ref{app:protocol} describes the datasets and evaluation protocols, and Appendix~\ref{app:implementation} provides implementation details and training configurations.

\subsubsection*{Acknowledgments}
This work was supported by the National Natural Science Foundation of China (Grant No.~62606544) and the Hunan Provincial Natural Science Foundation of China (Grant No.~2026JJ60213).

\begingroup
\small
\bibliography{references}
\bibliographystyle{iclr2027_conference}
\endgroup
\clearpage
\appendix
\makeatletter
\@ifundefined{cohereapptable}{%
  \newenvironment{cohereapptable}{%
    \par\addvspace{0.6\baselineskip}\noindent
    \begin{minipage}{\linewidth}%
    \def\@captype{table}%
    \centering\small
    \setlength{\tabcolsep}{3pt}%
    \renewcommand{\arraystretch}{1.06}%
  }{%
    \end{minipage}\par\addvspace{0.6\baselineskip}%
  }%
}{}
\@ifundefined{cohereappfigure}{%
  \newenvironment{cohereappfigure}{%
    \par\addvspace{0.6\baselineskip}\noindent
    \begin{minipage}{\linewidth}\def\@captype{figure}\centering
  }{%
    \end{minipage}\par\addvspace{0.6\baselineskip}%
  }%
}{}
\makeatother

\raggedbottom

\clearpage
\section{Protocol and Metrics}

\label{app:protocol}

\subsection{Data Statistics}
\label{app:data-statistics}

Tables~\ref{tab:data-statistics} and~\ref{tab:context-splits} summarize the data retained after applying the splits. Modeling and evaluation use the same highly variable genes (HVGs).

\begin{cohereapptable}
\caption{\textbf{Cell counts across source and target contexts.} Totals include controls. Perturbation counts use the original non-control labels. Training, validation, and test counts exclude controls.}
\label{tab:data-statistics}
\fontsize{7.7}{9}\selectfont
\setlength{\tabcolsep}{1.3pt}
\begin{tabular*}{\linewidth}{@{\extracolsep{\fill}}llrrrrrrrr@{}}
\toprule
Dataset & Type & Perturbations & Contexts & HVGs & Total cells & Controls & \multicolumn{3}{c}{Perturbed cells} \\
\cmidrule(lr){8-10}
 & & & & & & & Training & Validation & Test \\
\midrule
PBMC & Cytokine & 90 & 216 & 2,000 & 9,697,974 & 629,701 & 6,657,336 & 150,484 & 2,260,453 \\
Nadig & Genetic & 2,023 & 4 & 2,000 & 643,413 & 39,165 & 572,545 & 4,825 & 26,878 \\
SciPlex3 & Chemical & 188 & 3 & 4,000 & 178,213 & 11,935 & 114,255 & 24,060 & 27,963 \\
Frangieh21 & Genetic & 248 & 3 & 4,000 & 218,331 & 18,334 & 162,311 & 18,530 & 19,156 \\
OP3 & Chemical & 143 & 4 & 2,000 & 296,147 & 28,452 & 207,943 & 22,820 & 36,932 \\
McFaline & Genetic & 528 & 15 & 4,000 & 878,229 & 207,235 & 557,850 & 57,209 & 55,935 \\
\bottomrule
\end{tabular*}
\end{cohereapptable}

PBMC covers 12 donors and 18 cell types. Nadig, SciPlex3, Frangieh21, and OP3 span four cell lines, three cell lines, three treatment environments, and four cell types, respectively.
SciPlex3 has 131 training perturbations per cell line. We excluded 1,940 OP3 cells without a split assignment.
Of the 15 McFaline combinations (three cell lines and five drug environments), we target T98G--lapatinib, A172--nintedanib, and U87MG--untreated.

\begin{cohereapptable}
\caption{\textbf{Target contexts and response partitions.} Training counts refer to target panels for PBMC, Nadig, and Frangieh21 and to context--perturbation pairs across all contexts for the other datasets. Validation and test counts cover the listed targets. Controls are excluded.}
\label{tab:context-splits}
\fontsize{7.8}{9.2}\selectfont
\setlength{\tabcolsep}{2pt}
\renewcommand{\arraystretch}{1.08}
\resizebox{\linewidth}{!}{%
\begin{tabular}{@{}l>{\raggedright\arraybackslash}p{0.18\linewidth}lrrrl@{}}
\toprule
Dataset & Target contexts & Source contexts & Train & Val. & Test & Counting unit \\
\midrule
PBMC & Donors 1, 4, 9, 12 & Other donors, same cell type & 24 & 4 & 62 & Identities per target donor \\
\addlinespace[2pt]
Nadig & HepG2 & K562, Jurkat, RPE1 & 900 & 60 & 380 & Target identities \\
\addlinespace[2pt]
SciPlex3 & A549, K562, MCF7 & Other cell lines & 393 & 85 & 86 & Context--perturbation pairs \\
\addlinespace[2pt]
Frangieh21 & Co-culture & Untreated, IFN-$\gamma$ & 74 & 87 & 87 & Target identities \\
\addlinespace[2pt]
OP3 & B cells, myeloid cells & Other cell types & 331 & 89 & 144 & Context--perturbation pairs \\
\addlinespace[2pt]
McFaline & Three combinations & Other cell-line--environment combinations & 6,631 & 542 & 543 & Context--perturbation pairs \\
\bottomrule
\end{tabular}}
\end{cohereapptable}

\subsection{Evaluation Protocol}

\paragraph{Data provenance and comparison scope.}
For PBMC and Nadig, we use PerturbDiff-matched STATE-style splits \citep{adduri2026state,yuan2026perturbdiff}.
For the Parse Biosciences PBMC cytokine dataset \citep{parsepbmc}, we use log1p expression for 2,000 HVGs selected from the 40,352 genes in the processed matrix.
The Nadig benchmark combines CRISPRi screens in K562 and RPE1 \citep{replogle2022genomescale} with those in Jurkat and HepG2 \citep{nadig2025transcriptome}. We use HepG2 as the target cell line.
From \href{https://huggingface.co/datasets/altoslabs/perturbench/tree/main}{PerturBench} \citep{wu2025perturbench}, we use the highest-dose Srivatsan20 transfer split (seed 42) for SciPlex3 \citep{srivatsan2020sciplex}, the \href{https://huggingface.co/datasets/altoslabs/perturbench/blob/main/frangieh21_split.csv}{Frangieh21} and \href{https://huggingface.co/datasets/altoslabs/perturbench/blob/main/op3_split.csv}{OP3} splits \citep{frangieh2021screen,szalata2024op3}, and the \href{https://huggingface.co/datasets/altoslabs/perturbench/blob/main/mcfaline23_gxe_splits.tar.gz}{full-covariate McFaline23 GxE split} \citep{mcfaline2024kinase}.
The OP3 split includes 143 compounds and 144 test cell-type--compound pairs.

\paragraph{Split roles and source visibility.}
Training responses define the panel and eligible sources. Target validation responses guide checkpoint selection. In query-disjoint splits each perturbation belongs to one partition per target context across doses and batches. It may occur in other training contexts.
In OP3, six of 89 validation queries and six of 144 test queries also occur in training, accounting for 46 and six training cells, respectively.

\paragraph{Context, source, and identity definitions.}
Perturbation identity $p$ spans all doses and batches. On McFaline, we fit 27 adapters across 15 biological contexts.

Each of the three McFaline cell lines has one untreated stratum and two dose strata for each of four drugs. We pool doses within each cell-line--treatment context for evaluation.
SciPlex3 and OP3 use 2,048-bit Morgan fingerprints of radius two. Frangieh21 and McFaline use frozen mean-pooled ESM2 features. We use gene aliases to obtain all 528 McFaline embeddings, retaining the original labels for splitting and evaluation. Zero vectors replace 14 missing Frangieh21 embeddings.

\paragraph{Controls and populations.}
Evaluation uses 235,478 controls across 4,452 test groups on PBMC and 4,976 HepG2 controls on Nadig. Of the 380 Nadig test perturbations, 372 have responses in other cell lines.
On OP3, DMSO defines the basal control, while the positive-control compounds dabrafenib and belinostat are retained as drug perturbations. For McFaline, we use non-targeting controls from the same cell line and treatment environment.
For each test query, we set $N$ to the number of observed perturbed cells in the corresponding evaluation group. COHERE samples control anchors with replacement within each context. Evaluation uses all matched controls.

\paragraph{Metric definitions.}
All 13 metrics are computed with Cell-Eval 0.8.1.
PDCorr is the Pearson correlation between predicted and real control-relative pseudobulk responses.
MSE and MAE measure errors of absolute pseudobulk means.
PDS evaluates discrimination of the correct perturbation against the fixed comparison pool using L1, L2, or cosine distance.
DE significance is computed separately for real and predicted perturbations against their matched evaluation control background using cell-level Wilcoxon rank-sum tests, followed by Benjamini--Hochberg correction across genes at FDR $<0.05$.
We rank significant genes in each list by decreasing absolute LFC. DEOver sets $k$ to the observed significant-gene count and DEPrec sets $k$ to the predicted count. Each metric divides the intersection size of the first $k$ entries of each list by $k$, using the entire list if shorter. Both scores are zero if either list is empty.
DirAgr measures sign agreement on observed DE genes with available predictions, regardless of predicted significance.
LFCSpear measures log-fold-change rank agreement on real DE genes.
AUROC and AUPRC use the real label $y_g=\mathbf{1}\{\mathrm{FDR}^{\rm real}_g<0.05\}$ and the predicted score $s_g=-\log_{10}[\clip(\mathrm{FDR}^{\rm pred}_g,10^{-10},1)]$, with missing predictions assigned an FDR of one.
AUPRC is average precision. Neither metric is defined for a single class.

ES measures the Spearman correlation between predicted and observed DE gene counts over perturbations with at least one observed DE gene. We retain zero predicted counts.
By convention, ES equals one if all observed counts are zero. Otherwise it is undefined for a single identity or a constant count vector.
Dashes denote undefined metrics unless otherwise specified.
On Nadig, AUPRC and AUROC are defined for 320 of 380 identities (Table~\ref{tab:nadig-source-coverage}).

\paragraph{Prediction conditions and metric aggregation.}
PBMC DE tests pool cells by cytokine across donors and cell types against all evaluation controls (Appendix~\ref{app:local-de}). We average 12 metrics over PBMC cytokines or Nadig genes and compute ES across identities.
External benchmarks weight contexts equally. Appendix~\ref{app:paired-controls} describes resampling.

\paragraph{Mean and distributional contributions to DE.}
For each gene, $Z$ and $Z^0$ denote independent draws from perturbed and control cells.
The normalized Mann--Whitney statistic estimates $\Pr(Z>Z^0)+\tfrac12\Pr(Z=Z^0)$, which is not determined by $\mathbb{E}[Z]$.
Thus, even at fixed cell counts and control distributions, populations with equal means can yield different DE significance.
For positive group means, the log fold change is $\mathrm{LFC}_g=\log_2[\operatorname{expm1}(\bar L_g)/\operatorname{expm1}(\bar L_g^0)]$, where $L=\gamma z$ denotes log1p expression and $\gamma=10$.
If only one mean is zero, the log fold change is $-\infty$ for a zero perturbed mean and $+\infty$ for a zero control mean. We assign zero when both means vanish.
With controls fixed, preserving $\bar L_g$ preserves the LFCs of genes with defined values and hence their signs and ranks. Significance can still change.

\paragraph{Baseline predictions and missing sources.}
The mean baselines average training responses by perturbation, cell type, batch, or across all observations.
On Nadig, Mean / perturbation uses the training mean for 372 identities and samples target controls with replacement for the eight without source observations.
The PDS candidate pool includes all 380 identities.
For source-free Nadig queries, scGen and scPILOT also use control-copy predictions; CPA uses zero-dose null interventions.
Frangieh21 lacks technical batch annotations, so we omit the Mean / batch baseline.

\section{Model and Training Details}
\label{app:implementation}

\subsection{Prediction and Fitting}
Algorithm~\ref{alg:cohere-prediction} summarizes how COHERE predicts a target population. Table~\ref{tab:cohere-configuration} gives the main model and training settings. Experiments used two NVIDIA RTX 5090 GPUs.

\begin{cohereapptable}
\caption{\textbf{COHERE model and training settings.} Primary benchmarks are PBMC and Nadig.}
\label{tab:cohere-configuration}
\begin{tabular*}{\linewidth}{@{\extracolsep{\fill}}lp{0.68\linewidth}@{}}
\toprule
Component & Setting \\
\midrule
Response basis & Dimension $d=128$, expression scale $\gamma=10$ \\
Context adaptation & Rank cap $r_{\max}=32$, minimum panel size $n_{\min}=3$, $K=5$ quantiles \\
Cell realization & Reference cap $C=1.5$, generation cap $C(1-2\epsilon)$ with $\epsilon=10^{-6}$, logit clipping threshold $\eta=10^{-4}$ \\
Cell ordering & 6,000 pretraining updates on cohorts of 64, 128, or 256 cells (64 on external datasets) \\
Empirical adapter & 8,000 updates with AdamW at learning rate $3\times10^{-4}$ \\
Identity correction & 8,000 updates on the primary benchmarks and 2,000 elsewhere. Support and sign losses each have weight 0.025. \\
Global shrinkage & 4,000 updates with Adam, initial $\alpha=0.1$ \\
\bottomrule
\end{tabular*}
\end{cohereapptable}

\begin{algorithm}[!htbp]
\caption{COHERE prediction for a target context and perturbation}
\label{alg:cohere-prediction}
\small
\begin{algorithmic}[1]
\Require Query $(c,p_*)$, source populations $\mathcal S_{c,p_*}$, target controls $X_c^0$, identity features $e_{p_*}$, and cell count $N$
\Require Fitted basis $B$, family normalizers and panel centers, empirical adapters, identity head and shrinkage $\alpha$, frozen encoder and allocator
\Ensure Predicted population $\widehat X_{cp_*}$ in processed log1p units
\State Compute target-control mean $m_c^0$ and source descriptors $(\delta,\ell,q_1,\ldots,q_K)$ in $z=L/\gamma$
\State Huber-aggregate source descriptors into $R_{cp_*}$; set $R_{cp_*}=0$ if the source set is empty
\State $H_{cp_*}\gets R_{cp_*}B$
\If{$n_c\geq n_{\min}$}
    \State Standardize $H_{cp_*}$ and subtract the source-panel centers
    \State Apply the empirical adapter for each family in Equation~\ref{eq:operator}
    \State Add target-panel centers and reverse standardization to obtain $\widehat H_{cp_*}$
\Else
    \State $\widehat H_{cp_*}\gets H_{cp_*}$
\EndIf
\State Reconstruct $\widehat R_{cp_*}$ with the source-preserving update in Equation~\ref{eq:tail}
\State Extract $\widehat\delta^{\mathrm{emp}}_{cp_*}$, $\widehat\ell$, and $\widehat q$ from $\widehat R_{cp_*}$
\State Apply the identity correction to obtain $\widehat\delta_{cp_*}$ (Equation~\ref{eq:identity})
\State $\bar C\gets C(1-2\epsilon)$; $\mu\gets\operatorname{clip}(m_c^0+\widehat\delta_{cp_*},0,\bar C)$
\State Restore $\widehat\pi$ from $(\mu,\widehat\ell)$ and compute $k_g$ for each gene (Equation~\ref{eq:support})
\State Sample $N$ context-matched control anchors and compute frozen gene-wise ordering scores
\State Initialize $\widehat Z\gets 0_{N\times G}$
\For{each gene $g$ with $\mu_g>0$}
    \State Clip $\widehat q_{:,g}$ at zero and take its cumulative maximum in quantile order
    \State Interpolate $k_g$ values; apply a positive floor, or use ones for an all-zero shape
    \State Obtain ordered capped values $\widetilde z_g$ with total $N\mu_g$ (Equation~\ref{eq:positive-realization})
    \State Assign $\widetilde z_g$ to column $g$ of $\widehat Z$ at the top $k_g$ anchors, in ascending score order
\EndFor
\State \Return $\widehat X_{cp_*}=\gamma\widehat Z$
\end{algorithmic}
\end{algorithm}

\paragraph{Panel sampling.}
$n_c$ counts training perturbations with both target responses and controls, excluding any identities held out for auxiliary fitting. It ranges from 21 to 24 on PBMC and equals 900 on Nadig for the full fits. We sample panels uniformly, then draw up to 64 perturbations per panel without replacement. Perturbations without sources contribute zero source descriptors.

\paragraph{Source aggregation and normalization.}
For each descriptor coordinate, let $b$ be the median across sources and $s$ the median absolute deviation (MAD) across the same sources scaled by $1.4826$.

We compute the one-step Huber estimate by clipping deviations from $b$ to $[-1.5s,1.5s]$ and adding their mean to $b$. If $s=0$, we use the arithmetic mean.
We average source and target rows separately within each training identity. Within each family, we pool these averages across identities, channels, and basis coordinates to compute a common median and scaled MAD.
In each target context, we center each panel on the mean of its normalized training rows.
For each descriptor family, we compute the loss of unadapted source transfer against the target observations in the training panel. The reference loss $\nu_f$ in Equation~\ref{eq:empirical-loss} is the larger of this loss and $10^{-8}$.

\paragraph{Empirical shape targets and losses.}
For $M$ minibatch populations, $q^{\mathrm{tar}}_{bkg}$ is the empirical positive-expression quantile for population $b$ and gene $g$ at $\tau_k$. Without positive observations, all $K$ target knots are zero.
Predicted knots are projected by clipping at zero and taking cumulative maxima,
\[
 \bar q_{bkg}=\max_{j\leq k}\max(\widehat q_{bjg},0),
 \qquad
 \mathcal L_q=\frac{1}{MKG}\sum_{b=1}^{M}\sum_{k=1}^{K}\sum_{g=1}^{G}
 \rho_{\tau_k}\!\left(q^{\mathrm{tar}}_{bkg}-\bar q_{bkg}\right),
\]
where $\rho_\tau(u)=\max\{\tau u,(\tau-1)u\}$.
Zero knots contribute to both aggregation and loss.

\paragraph{Residual-head targets.}
Let $r_{cp}$ be the identity-held-out empirical mean residual projected into the fixed response basis, and let $\bar r_p$ average these residuals over the training contexts available for identity $p$.
The coordinate scale used both for the correction bound and the support label is
\[
 \sigma_{r,j}=\max\!\left\{
 1.4826\,\operatorname{median}_{p}\left|
 \bar r_{p,j}-\operatorname{median}_{p'}\bar r_{p',j}
 \right|,10^{-4}\right\}.
\]
For each context--perturbation pair, the labels are $y_{cp,j}^{\mathrm{supp}}=\mathbf1\{|r_{cp,j}|\geq\sigma_{r,j}\}$ and $y_{cp,j}^{\mathrm{sign}}=\mathbf1\{r_{cp,j}>0\}$.
Before shrinkage, the head predicts $\widehat\delta_{cp}^{\mathrm{emp}}+\xi_pB^\top$. We add weighted support and sign cross-entropies (Table~\ref{tab:cohere-configuration}) to the mean of the SmoothL1 and cosine losses. Only coordinates labeled as supported contribute to the sign loss.

\paragraph{Identity-residual fitting and shrinkage.}
A two-layer MLP with hidden widths 64 and 32 maps normalized identity features to separate support and sign heads.

We partition training identities into ten folds for auxiliary empirical fits and five for auxiliary residual heads. The folds are fixed across seeds.
All empirical folds share the response basis. Each fit recomputes its family normalizers and panel centers on the retained identities.
The full and auxiliary residual heads use these held-out empirical predictions and shared residual scales. Predictions from the auxiliary heads then supervise shrinkage.
The selected full empirical adapter and identity head supply predictions at inference.

With the residual head frozen, we fit $\alpha$ by sampling an identity and then one of its training contexts. After restoring feasible means, we combine normalized SmoothL1 and cosine errors.

\paragraph{Selection.}
For COHERE, the predefined candidate checkpoints are ranked using target-validation metrics in their favorable direction.
Ranks are averaged within four metric families: numerical (PDCorr, MSE, MAE), PDS (three distances), DE (DEOver, DEPrec, AUROC, AUPRC), and direction (DirAgr).
We select the checkpoint with the lowest mean rank across the four equally weighted families, breaking ties in favor of the earlier checkpoint.
We report LFCSpear and ES but exclude both from selection.
Baselines retain their own configurations and candidate budgets, as detailed in Appendix~\ref{app:baseline-configurations}.
For the shared empirical adapter and global shrinkage on SciPlex3 and Frangieh21, validation averages over identities, whereas test evaluation weights contexts equally.

\subsection{Cell Realization and Ordering}

\paragraph{Positive values and finite support.}
The reference cap $C=1.5$ corresponds to 15 in log1p units. The cap limits generated expression, while observed values may exceed it.
We sample control anchors with replacement, matching the context and, where available, the technical batch. The five positive quantiles correspond to levels $(i+0.5)/32$ for $i\in\{7,15,23,28,31\}$. We interpolate linearly at the midpoint ranks of the $k_g$ expressing cells, extending the end values beyond the outer knots.
We solve Equation~\ref{eq:positive-realization} by bisection. On PBMC and Nadig, the maximum absolute deviation from the prescribed gene-wise means is at most $2\times10^{-6}$ in model units.

For $\mu_g>0$, the restored probability satisfies
$\widehat\pi_g\geq\mu_g/C$, giving
$\mu_g/\bar C-\widehat\pi_g\leq2\epsilon$.
Nearest-integer rounding and the capacity ceiling in
Equation~\ref{eq:support} therefore yield
\[
-\frac{1}{2N}
\leq \frac{k_g}{N}-\widehat\pi_g
\leq \frac{1}{N}+2\epsilon.
\]
For $\mu_g=0$, nonnegativity and mean conservation require an all-zero gene.

\paragraph{Cell encoder and allocator.}
\label{app:allocator-details}
For a control anchor $x_i^0\in\mathbb R^G$ in model units, the encoder token input is
$[\log(x_i^0+10^{-4})B,\ \mathbf1\{x_i^0>0\}B]\in\mathbb R^{2d}$.
A shared MLP embeds each anchor. We transform the mean embedding of the cohort and concatenate it with each individual embedding. A projection of this combination gives the anchor-specific adjustment $h_i\in\mathbb R^{1\times d}$. The ordering score for gene $g$ is

\[
 a_{ig}=\log(x_{ig}^0+10^{-4})+(h_iB^\top)_g.
\]
Permuting anchors preserves the cohort mean and permutes their scores accordingly.

\paragraph{Encoder and allocator pretraining.}
During pretraining, the shared encoder is evaluated on both a training response cohort $Y$ and its independently sampled control anchors $X^0$.
A support-gated capped-softmax decoder produces predictions $P^{\rm post}$ from $Y$ and $P^{\rm prior}$ from $X^0$.
For a training cohort of $n$ cells, let $\mu_g\in[0,\bar C]$ and $o_g$ denote its mean and occurrence. For $\mu_g>0$, the support size is $k_g=\max(\mathrm{round}(n\,o_g),\lceil n\mu_g/(C(1-\epsilon))\rceil)$.
For each gene with $\mu_g>0$, the decoder applies softmax on the $k_g$ highest-scoring anchors with probability cap $C(1-\epsilon)/(n\mu_g)$. Multiplication by $n\mu_g$ recovers expression values. All other entries are zero. During training, a smooth sigmoid gate around the $k_g$-th largest score supplies a straight-through gradient for support selection.

For cohorts of $n$ cells, define
\[
 L_{\rm sort}(P,Y)=\frac1{nG}\sum_{g,i}|P_{(i)g}-Y_{(i)g}|,
 \quad t_g(Y)=\frac1n\sum_i\frac{Y_{ig}}{Y_{ig}+0.05},
\]
where sorting is separate within each gene.
With $\bar t=\clip(t,10^{-4},1-10^{-4})$,
\[
 L_{\rm occ}(P,Y)=-\frac1G\sum_g[\bar t_g(Y)\log\bar t_g(P)
 +(1-\bar t_g(Y))\log(1-\bar t_g(P))].
\]
The objective is $\sum_{b\in\{\rm post,prior\}}[0.5L_{\rm sort}(P^b,Y)+0.25L_{\rm occ}(P^b,Y)]$.
At inference, we use the frozen ordering scores to assign the values constructed from positive quantiles.

\subsection{Baseline Models and Evaluation Settings}
\label{app:baseline-configurations}
Table~\ref{tab:baseline-configuration-inventory} summarizes the primary comparisons. STATE uses the benchmark HVGs. We exclude 90 perturbed PBMC cells without matched controls from STATE training but retain all test populations. We extract the 2,000 benchmark HVGs from fine-tuned PerturbDiff's 12,626 output genes.

\begin{cohereapptable}
\caption{\textbf{Baseline models on PBMC and Nadig.} Candidates are checkpoints evaluated on validation data. We evaluate both released PerturbDiff models directly.}
\label{tab:baseline-configuration-inventory}
\footnotesize
\begin{tabular*}{\linewidth}{@{\extracolsep{\fill}}l>{\raggedright\arraybackslash}p{.43\linewidth}cc@{}}
\toprule
Model & Key features & Training budget & Candidates \\
\midrule
Grouped means & Training averages by group & -- & -- \\
CPA & Gaussian model with a learned dose response & 20 epochs & 4 \\
CellFlow & Flow matching with ESM2 features and 100 principal components & 25,000 updates & 4 \\
scGen & Latent shift, 100 latent dimensions & 20,000 batches & 4 \\
scPILOT & Latent optimal transport, dimension 100 & 20,000 batches & 4 \\
TxPert & Nadig gene graph with 20 neighbors per gene & 20,000 updates & 4 \\
STATE & Bidirectional transformer with one-hot perturbations and batch embeddings & 100,000 updates & 6 \\
PerturbDiff & Trained from scratch or fine-tuned & Released weights & -- \\
\bottomrule
\end{tabular*}
\end{cohereapptable}

\paragraph{Validation criteria.}
Trained baselines follow the four-family ranking and tie-breaking rules in Appendix~\ref{app:implementation}. On the primary benchmarks, CPA, CellFlow, scGen, scPILOT, and TxPert include LFCSpear and ES alongside DirAgr in the direction family. All external baseline runs and STATE on all benchmarks use the 11-metric rule with DirAgr alone.

\paragraph{External benchmarks.}
We fit baselines separately by dataset. STATE retains its six validation candidates. We consider four checkpoints each for CPA, scGen, scPILOT, PerturbDiff and, on genetic screens, TxPert. CellFlow uses the same training budget as on the primary benchmarks.

\subsection{Model Size}
\label{app:cost}
Table~\ref{tab:parameter-counts} reports trainable parameter counts for shared, independent, and compact low-rank adapters.

\begin{cohereapptable}
\caption{\textbf{Trainable parameters by component.} Shared, independent, and compact are alternative adapters. Compact omits the identity head and shrinkage scalar. Counts exclude the single global shrinkage scalar, frozen representations, and the common allocator.}
\label{tab:parameter-counts}
\small\begin{tabular}{lrrrr}\toprule
Dataset & Shared & Independent & Compact & Identity head \\
\midrule
PBMC & 423,088 & 1,268,400 & 422,944 & 179,552 \\
Nadig & 8,198 & 24,582 & 8,196 & 348,512 \\
SciPlex3 & 24,594 & 73,746 & 24,588 & 145,760 \\
Frangieh21 & 24,594 & 73,746 & 24,588 & 348,512 \\
OP3 & 27,416 & 82,200 & 27,408 & 145,760 \\
McFaline & 221,346 & 663,714 & 221,292 & 348,512 \\
\bottomrule\end{tabular}
\end{cohereapptable}%

\section{Benchmark Comparisons and Uncertainty}
\label{app:full}

\subsection{External Benchmark Results}
\label{app:external-benchmarks}
Tables~\ref{tab:external-sciplex3}--\ref{tab:external-mcfaline} report 13 metrics with equal context weights (Appendix~\ref{app:protocol}).
The six-benchmark rankings include Direct from Table~\ref{tab:external-transfer} alongside the methods below and use Table~\ref{tab:primary} for PBMC and Nadig.
Within each table, blue shades mark the top three distinct values per column at displayed precision. Bold marks the best value. Ties share a rank and missing values are excluded. Lower MSE and MAE and higher values of the other metrics are better.

\begin{cohereapptable}
\caption{\textbf{SciPlex3 at the highest dose.} Metrics average over three target cell lines.}
\label{tab:external-sciplex3}
\begingroup
\fontsize{8}{9.2}\selectfont
\setlength{\tabcolsep}{1.9pt}
\renewcommand{\arraystretch}{0.97}
\resizebox{\linewidth}{!}{%
\begin{tabular}{@{}l*{13}{c}@{}}
\toprule
Method & {\fontsize{7}{8}\selectfont DEOver$\scriptstyle\uparrow$} & {\fontsize{7}{8}\selectfont DEPrec$\scriptstyle\uparrow$} & {\fontsize{7}{8}\selectfont ES$\scriptstyle\uparrow$} & {\fontsize{7}{8}\selectfont DirAgr$\scriptstyle\uparrow$} & {\fontsize{7}{8}\selectfont LFCSpear$\scriptstyle\uparrow$} & {\fontsize{7}{8}\selectfont AUPRC$\scriptstyle\uparrow$} & {\fontsize{7}{8}\selectfont AUROC$\scriptstyle\uparrow$} & {\fontsize{7}{8}\selectfont PDCorr$\scriptstyle\uparrow$} & {\fontsize{7}{8}\selectfont MSE$\scriptstyle\downarrow$} & {\fontsize{7}{8}\selectfont MAE$\scriptstyle\downarrow$} & {\fontsize{7}{8}\selectfont PDS$_1$$\scriptstyle\uparrow$} & {\fontsize{7}{8}\selectfont PDS$_2$$\scriptstyle\uparrow$} & {\fontsize{7}{8}\selectfont PDS$_{\cos}$$\scriptstyle\uparrow$} \\
\midrule
Mean / perturbation & 0.0321 & 0.0530 & -0.1344 & 0.6202 & 0.3627 & 0.0558 & 0.5728 & 0.1293 & 1.43e-2 & 4.39e-2 & 0.5800 & 0.5702 & 0.5504 \\
Mean / cell type & 0.0185 & 0.0395 & -0.4009 & \cellcolor{rank3}0.7916 & \cellcolor{rank3}0.6519 & 0.0414 & 0.3720 & 0.3419 & 1.06e-3 & 9.95e-3 & 0.5174 & 0.5174 & 0.5174 \\
Mean / batch & 0.0191 & 0.0414 & -0.0809 & \cellcolor{rank2}0.8401 & \cellcolor{rank1}\textbf{0.7155} & 0.0431 & 0.4100 & 0.4710 & 9.50e-4 & \cellcolor{rank3}9.24e-3 & 0.6174 & 0.6072 & 0.6511 \\
Mean / overall & 0.0169 & 0.0402 & -0.3768 & 0.6445 & 0.4658 & 0.0421 & 0.4032 & 0.1227 & 6.63e-3 & 3.07e-2 & 0.5174 & 0.5174 & 0.5174 \\
CPA & 0.0174 & 0.0420 & -0.1044 & 0.7731 & 0.5459 & 0.0451 & 0.4360 & 0.3867 & 1.01e-3 & 1.10e-2 & 0.6038 & 0.5998 & 0.6254 \\
CellFlow & 0.0167 & 0.0399 & -0.2475 & \cellcolor{rank1}\textbf{0.8722} & \cellcolor{rank2}0.7043 & 0.0416 & 0.3897 & \cellcolor{rank1}\textbf{0.5029} & \cellcolor{rank2}6.85e-4 & \cellcolor{rank2}9.09e-3 & 0.6769 & 0.7083 & 0.7460 \\
PerturbDiff scratch & \cellcolor{rank1}\textbf{0.0660} & \cellcolor{rank1}\textbf{0.0894} & \cellcolor{rank3}0.1531 & 0.6489 & 0.3053 & \cellcolor{rank3}0.1101 & \cellcolor{rank3}0.7074 & 0.3032 & 1.37e-3 & 1.32e-2 & \cellcolor{rank3}0.7006 & \cellcolor{rank3}0.7157 & \cellcolor{rank3}0.7912 \\
scGen & 0.0166 & 0.0402 & -0.3677 & 0.7751 & 0.5801 & 0.0423 & 0.3839 & 0.3695 & \cellcolor{rank3}8.80e-4 & 1.07e-2 & 0.6185 & 0.6535 & 0.7510 \\
scPILOT & 0.0171 & 0.0399 & -0.1892 & 0.7414 & 0.6020 & 0.0417 & 0.3814 & 0.3031 & 1.29e-3 & 1.99e-2 & 0.6419 & 0.6727 & 0.7009 \\
STATE & \cellcolor{rank3}0.0641 & \cellcolor{rank3}0.0771 & \cellcolor{rank2}0.1718 & 0.7859 & 0.5181 & \cellcolor{rank1}\textbf{0.1223} & \cellcolor{rank2}0.7080 & \cellcolor{rank2}0.4882 & \cellcolor{rank1}\textbf{6.41e-4} & \cellcolor{rank1}\textbf{8.67e-3} & \cellcolor{rank2}0.7644 & \cellcolor{rank2}0.7933 & \cellcolor{rank1}\textbf{0.8289} \\
\textbf{COHERE} & \cellcolor{rank2}0.0645 & \cellcolor{rank2}0.0893 & \cellcolor{rank1}\textbf{0.4626} & 0.7854 & 0.5306 & \cellcolor{rank2}0.1198 & \cellcolor{rank1}\textbf{0.7215} & \cellcolor{rank3}0.4807 & 9.55e-4 & 1.10e-2 & \cellcolor{rank1}\textbf{0.8092} & \cellcolor{rank1}\textbf{0.8279} & \cellcolor{rank2}0.8154 \\
\bottomrule
\end{tabular}%
}
\endgroup
\end{cohereapptable}

\begin{cohereapptable}
\caption{\textbf{Frangieh21 in co-culture.} No technical batches are defined.}
\label{tab:external-frangieh21}
\begingroup
\fontsize{8}{9.2}\selectfont
\setlength{\tabcolsep}{1.9pt}
\renewcommand{\arraystretch}{0.97}
\resizebox{\linewidth}{!}{%
\begin{tabular}{@{}l*{13}{c}@{}}
\toprule
Method & {\fontsize{7}{8}\selectfont DEOver$\scriptstyle\uparrow$} & {\fontsize{7}{8}\selectfont DEPrec$\scriptstyle\uparrow$} & {\fontsize{7}{8}\selectfont ES$\scriptstyle\uparrow$} & {\fontsize{7}{8}\selectfont DirAgr$\scriptstyle\uparrow$} & {\fontsize{7}{8}\selectfont LFCSpear$\scriptstyle\uparrow$} & {\fontsize{7}{8}\selectfont AUPRC$\scriptstyle\uparrow$} & {\fontsize{7}{8}\selectfont AUROC$\scriptstyle\uparrow$} & {\fontsize{7}{8}\selectfont PDCorr$\scriptstyle\uparrow$} & {\fontsize{7}{8}\selectfont MSE$\scriptstyle\downarrow$} & {\fontsize{7}{8}\selectfont MAE$\scriptstyle\downarrow$} & {\fontsize{7}{8}\selectfont PDS$_1$$\scriptstyle\uparrow$} & {\fontsize{7}{8}\selectfont PDS$_2$$\scriptstyle\uparrow$} & {\fontsize{7}{8}\selectfont PDS$_{\cos}$$\scriptstyle\uparrow$} \\
\midrule
Mean / perturbation & \cellcolor{rank1}\textbf{0.0368} & 0.0115 & -0.1325 & 0.3231 & 0.1754 & 0.0124 & 0.3363 & 0.0374 & 1.78e-2 & 5.59e-2 & \cellcolor{rank3}0.5800 & 0.5813 & 0.5787 \\
Mean / cell type & 0.0271 & 0.0121 & -0.0832 & 0.8152 & 0.8060 & 0.0120 & 0.5443 & -0.0040 & 1.31e-2 & 4.77e-2 & 0.5077 & 0.5054 & 0.4970 \\
Mean / overall & 0.0271 & 0.0121 & -0.0832 & 0.8152 & 0.8060 & 0.0120 & 0.5443 & -0.0040 & 1.31e-2 & 4.77e-2 & 0.5077 & 0.5054 & 0.4970 \\
CPA & 0.0259 & 0.0118 & -0.2189 & 0.7694 & 0.7096 & 0.0113 & 0.5319 & 0.1268 & \cellcolor{rank3}1.87e-3 & \cellcolor{rank3}1.94e-2 & 0.5061 & 0.5212 & 0.5158 \\
CellFlow & 0.0276 & 0.0120 & -0.0651 & \cellcolor{rank3}0.8920 & \cellcolor{rank3}0.8555 & 0.0117 & \cellcolor{rank3}0.5483 & \cellcolor{rank2}0.2634 & \cellcolor{rank1}\textbf{1.61e-3} & \cellcolor{rank1}\textbf{1.76e-2} & 0.5540 & 0.5763 & 0.6598 \\
PerturbDiff scratch & 0.0265 & \cellcolor{rank2}0.0198 & \cellcolor{rank2}0.0359 & 0.2281 & 0.0235 & \cellcolor{rank2}0.0292 & 0.3782 & 0.2000 & 4.41e-3 & 2.92e-2 & \cellcolor{rank2}0.6068 & \cellcolor{rank2}0.6524 & \cellcolor{rank2}0.7459 \\
scGen & 0.0245 & 0.0120 & -0.1012 & \cellcolor{rank2}0.8968 & \cellcolor{rank2}0.8874 & 0.0117 & \cellcolor{rank2}0.5509 & 0.1483 & 2.01e-3 & 2.04e-2 & 0.5574 & 0.5807 & 0.6430 \\
scPILOT & 0.0252 & 0.0119 & -0.1359 & \cellcolor{rank1}\textbf{0.9392} & \cellcolor{rank1}\textbf{0.9187} & 0.0116 & \cellcolor{rank1}\textbf{0.5552} & 0.1705 & 3.01e-3 & 3.14e-2 & 0.5595 & \cellcolor{rank3}0.5878 & \cellcolor{rank3}0.6776 \\
TxPert & 0.0153 & 0.0117 & \cellcolor{rank3}-0.0274 & 0.5186 & 0.2619 & 0.0118 & 0.4610 & 0.1252 & 2.78e-3 & 2.35e-2 & 0.5151 & 0.5315 & 0.5644 \\
STATE & \cellcolor{rank2}0.0345 & \cellcolor{rank3}0.0166 & -0.0704 & 0.3232 & 0.1618 & \cellcolor{rank3}0.0188 & 0.4143 & \cellcolor{rank3}0.2081 & \cellcolor{rank2}1.75e-3 & \cellcolor{rank2}1.84e-2 & 0.5556 & 0.5851 & 0.6669 \\
\textbf{COHERE} & \cellcolor{rank3}0.0335 & \cellcolor{rank1}\textbf{0.0247} & \cellcolor{rank1}\textbf{0.2901} & 0.5467 & 0.3191 & \cellcolor{rank1}\textbf{0.0368} & 0.5452 & \cellcolor{rank1}\textbf{0.2923} & 2.70e-3 & 2.34e-2 & \cellcolor{rank1}\textbf{0.6338} & \cellcolor{rank1}\textbf{0.6727} & \cellcolor{rank1}\textbf{0.7549} \\
\bottomrule
\end{tabular}%
}
\endgroup
\end{cohereapptable}

\begin{cohereapptable}
\caption{\textbf{OP3 on all 144 test queries.}}
\label{tab:external-op3}
\begingroup
\fontsize{8}{9.2}\selectfont
\setlength{\tabcolsep}{1.9pt}
\renewcommand{\arraystretch}{0.97}
\resizebox{\linewidth}{!}{%
\begin{tabular}{@{}l*{13}{c}@{}}
\toprule
Method & {\fontsize{7}{8}\selectfont DEOver$\scriptstyle\uparrow$} & {\fontsize{7}{8}\selectfont DEPrec$\scriptstyle\uparrow$} & {\fontsize{7}{8}\selectfont ES$\scriptstyle\uparrow$} & {\fontsize{7}{8}\selectfont DirAgr$\scriptstyle\uparrow$} & {\fontsize{7}{8}\selectfont LFCSpear$\scriptstyle\uparrow$} & {\fontsize{7}{8}\selectfont AUPRC$\scriptstyle\uparrow$} & {\fontsize{7}{8}\selectfont AUROC$\scriptstyle\uparrow$} & {\fontsize{7}{8}\selectfont PDCorr$\scriptstyle\uparrow$} & {\fontsize{7}{8}\selectfont MSE$\scriptstyle\downarrow$} & {\fontsize{7}{8}\selectfont MAE$\scriptstyle\downarrow$} & {\fontsize{7}{8}\selectfont PDS$_1$$\scriptstyle\uparrow$} & {\fontsize{7}{8}\selectfont PDS$_2$$\scriptstyle\uparrow$} & {\fontsize{7}{8}\selectfont PDS$_{\cos}$$\scriptstyle\uparrow$} \\
\midrule
Mean / perturbation & 0.0590 & 0.0878 & -0.2837 & 0.7095 & 0.1552 & 0.0807 & 0.4994 & 0.1962 & 1.61e-1 & 1.44e-1 & 0.6069 & 0.5658 & 0.5631 \\
Mean / cell type & 0.0119 & 0.0694 & -0.3152 & 0.7151 & 0.4222 & 0.0586 & 0.3331 & 0.2646 & \cellcolor{rank2}8.18e-3 & \cellcolor{rank2}2.91e-2 & 0.5070 & 0.5070 & 0.5070 \\
Mean / batch & 0.0119 & 0.0752 & -0.2118 & 0.6747 & 0.0811 & 0.0683 & 0.4009 & 0.1509 & 1.37e-1 & 1.34e-1 & 0.5133 & 0.5092 & 0.5088 \\
Mean / overall & 0.0095 & 0.0735 & -0.3224 & 0.6735 & 0.0777 & 0.0667 & 0.3850 & 0.1489 & 1.38e-1 & 1.35e-1 & 0.5070 & 0.5070 & 0.5070 \\
CPA & 0.0091 & 0.0733 & -0.1343 & 0.6837 & 0.1552 & 0.0655 & 0.4031 & 0.2157 & 1.26e-2 & 3.97e-2 & 0.5054 & 0.5057 & 0.5069 \\
scGen & 0.0088 & 0.0659 & 0.0848 & \cellcolor{rank3}0.7926 & 0.5357 & 0.0548 & 0.2821 & \cellcolor{rank3}0.4943 & \cellcolor{rank1}\textbf{6.19e-3} & \cellcolor{rank1}\textbf{2.90e-2} & 0.6629 & 0.6723 & \cellcolor{rank3}0.7619 \\
scPILOT & 0.0096 & 0.0694 & -0.1917 & 0.7157 & 0.4581 & 0.0588 & 0.3262 & 0.3227 & 1.27e-2 & 6.39e-2 & 0.6623 & 0.6647 & 0.7147 \\
CellFlow & 0.0094 & 0.0688 & \cellcolor{rank1}\textbf{0.3404} & \cellcolor{rank1}\textbf{0.8333} & \cellcolor{rank1}\textbf{0.6437} & 0.0576 & 0.2891 & \cellcolor{rank1}\textbf{0.5458} & \cellcolor{rank3}9.04e-3 & \cellcolor{rank3}3.23e-2 & 0.7516 & \cellcolor{rank3}0.7656 & 0.7001 \\
PerturbDiff scratch & \cellcolor{rank3}0.0611 & \cellcolor{rank2}0.1419 & 0.0042 & 0.7429 & 0.4211 & \cellcolor{rank2}0.1774 & \cellcolor{rank2}0.7230 & 0.3895 & 2.05e-2 & 5.52e-2 & \cellcolor{rank3}0.7703 & 0.7418 & 0.6877 \\
STATE & \cellcolor{rank1}\textbf{0.0938} & \cellcolor{rank3}0.1308 & \cellcolor{rank3}0.1494 & 0.7881 & \cellcolor{rank3}0.5626 & \cellcolor{rank3}0.1495 & \cellcolor{rank3}0.6556 & 0.4920 & 9.39e-3 & 3.34e-2 & \cellcolor{rank2}0.7775 & \cellcolor{rank2}0.7785 & \cellcolor{rank2}0.7623 \\
\textbf{COHERE} & \cellcolor{rank2}0.0871 & \cellcolor{rank1}\textbf{0.1620} & \cellcolor{rank2}0.2592 & \cellcolor{rank2}0.8122 & \cellcolor{rank2}0.6092 & \cellcolor{rank1}\textbf{0.2568} & \cellcolor{rank1}\textbf{0.8288} & \cellcolor{rank2}0.5406 & 1.04e-2 & 4.20e-2 & \cellcolor{rank1}\textbf{0.8061} & \cellcolor{rank1}\textbf{0.7990} & \cellcolor{rank1}\textbf{0.7652} \\
\bottomrule
\end{tabular}%
}
\endgroup
\end{cohereapptable}

\begin{cohereapptable}
\caption{\textbf{McFaline across three equally weighted targets.}}
\label{tab:external-mcfaline}
\begingroup
\fontsize{8}{9.2}\selectfont
\setlength{\tabcolsep}{1.9pt}
\renewcommand{\arraystretch}{0.97}
\resizebox{\linewidth}{!}{%
\begin{tabular}{@{}l*{13}{c}@{}}
\toprule
Method & {\fontsize{7}{8}\selectfont DEOver$\scriptstyle\uparrow$} & {\fontsize{7}{8}\selectfont DEPrec$\scriptstyle\uparrow$} & {\fontsize{7}{8}\selectfont ES$\scriptstyle\uparrow$} & {\fontsize{7}{8}\selectfont DirAgr$\scriptstyle\uparrow$} & {\fontsize{7}{8}\selectfont LFCSpear$\scriptstyle\uparrow$} & {\fontsize{7}{8}\selectfont AUPRC$\scriptstyle\uparrow$} & {\fontsize{7}{8}\selectfont AUROC$\scriptstyle\uparrow$} & {\fontsize{7}{8}\selectfont PDCorr$\scriptstyle\uparrow$} & {\fontsize{7}{8}\selectfont MSE$\scriptstyle\downarrow$} & {\fontsize{7}{8}\selectfont MAE$\scriptstyle\downarrow$} & {\fontsize{7}{8}\selectfont PDS$_1$$\scriptstyle\uparrow$} & {\fontsize{7}{8}\selectfont PDS$_2$$\scriptstyle\uparrow$} & {\fontsize{7}{8}\selectfont PDS$_{\cos}$$\scriptstyle\uparrow$} \\
\midrule
Mean / perturbation & \cellcolor{rank2}0.0151 & 0.0050 & 0.0272 & 0.4000 & 0.1097 & 0.0058 & 0.4521 & 0.0525 & 8.24e-3 & 3.35e-2 & 0.5088 & 0.5098 & 0.5091 \\
Mean / cell type & 0.0062 & \cellcolor{rank3}0.0062 & \cellcolor{rank3}0.0298 & 0.7733 & 0.7848 & 0.0064 & \cellcolor{rank3}0.5376 & 0.0359 & 1.39e-3 & 1.43e-2 & 0.5031 & 0.5033 & 0.5025 \\
Mean / batch & 0.0066 & 0.0061 & \cellcolor{rank2}0.0317 & 0.7962 & 0.7439 & 0.0063 & 0.5295 & 0.0461 & 7.64e-3 & 3.23e-2 & 0.5032 & 0.5032 & 0.5028 \\
Mean / overall & 0.0066 & 0.0061 & 0.0258 & 0.7966 & 0.7437 & 0.0063 & 0.5295 & 0.0460 & 7.65e-3 & 3.24e-2 & 0.5030 & 0.5029 & 0.5027 \\
CPA & 0.0074 & 0.0061 & \cellcolor{rank1}\textbf{0.0323} & \cellcolor{rank2}0.9224 & \cellcolor{rank2}0.8688 & 0.0063 & 0.5296 & 0.0950 & 1.31e-3 & 1.48e-2 & 0.5067 & 0.5081 & 0.5099 \\
scGen & 0.0065 & 0.0061 & \cellcolor{rank1}\textbf{0.0323} & \cellcolor{rank3}0.8827 & \cellcolor{rank3}0.8155 & 0.0064 & 0.5316 & 0.1581 & \cellcolor{rank2}7.40e-4 & \cellcolor{rank2}1.21e-2 & 0.5104 & 0.5181 & \cellcolor{rank3}0.5299 \\
scPILOT & 0.0057 & 0.0061 & 0.0003 & \cellcolor{rank1}\textbf{0.9532} & \cellcolor{rank1}\textbf{0.8735} & 0.0065 & \cellcolor{rank2}0.5429 & \cellcolor{rank3}0.1596 & 2.47e-3 & 2.93e-2 & \cellcolor{rank3}0.5157 & \cellcolor{rank3}0.5233 & 0.5276 \\
TxPert & 0.0075 & \cellcolor{rank2}0.0071 & 0.0276 & 0.3406 & 0.3524 & \cellcolor{rank3}0.0066 & 0.4935 & 0.1025 & 1.09e-3 & 1.43e-2 & 0.5119 & 0.5138 & 0.5256 \\
CellFlow & 0.0066 & 0.0061 & 0.0125 & 0.8572 & 0.7856 & 0.0064 & 0.5337 & \cellcolor{rank2}0.1897 & \cellcolor{rank3}7.92e-4 & \cellcolor{rank3}1.22e-2 & 0.5076 & 0.5130 & 0.5170 \\
PerturbDiff scratch & \cellcolor{rank1}\textbf{0.0202} & 0.0055 & -0.0242 & 0.1732 & 0.2307 & \cellcolor{rank2}0.0070 & 0.4405 & 0.0974 & 3.63e-3 & 2.45e-2 & 0.5122 & 0.5161 & 0.5200 \\
STATE & 0.0074 & 0.0055 & -0.0328 & 0.2132 & 0.3582 & \cellcolor{rank2}0.0070 & 0.4427 & -0.0112 & 1.41e-3 & 1.51e-2 & \cellcolor{rank1}\textbf{0.5320} & \cellcolor{rank1}\textbf{0.5420} & \cellcolor{rank2}0.5429 \\
\textbf{COHERE} & \cellcolor{rank3}0.0090 & \cellcolor{rank1}\textbf{0.0104} & -0.0688 & 0.3873 & 0.4380 & \cellcolor{rank1}\textbf{0.0099} & \cellcolor{rank1}\textbf{0.5929} & \cellcolor{rank1}\textbf{0.2827} & \cellcolor{rank1}\textbf{5.77e-4} & \cellcolor{rank1}\textbf{1.05e-2} & \cellcolor{rank2}0.5188 & \cellcolor{rank2}0.5257 & \cellcolor{rank1}\textbf{0.5467} \\
\bottomrule
\end{tabular}%
}
\endgroup
\end{cohereapptable}

\subsection{Nadig Source Coverage}

We stratify the 380 Nadig test perturbations by the availability of a response in another cell line (Table~\ref{tab:nadig-source-coverage}). Within each stratum we resample identities with defined metrics.

\begin{cohereapptable}
\caption{\textbf{Nadig results by source coverage.} Bold and underlining mark the two best scores per group. Appendix~\ref{app:identity-pairs} describes the identity shuffle.}
\label{tab:nadig-source-coverage}
\fontsize{8.5}{9.6}\selectfont
\renewcommand{\arraystretch}{1.0}
\setlength{\aboverulesep}{1.4pt}\setlength{\belowrulesep}{1.4pt}
\begin{tabular}{lccc}
\toprule
Method & PDCorr$\uparrow$ & AUPRC$\uparrow$ & ES$\uparrow$ \\
\midrule
\multicolumn{4}{c}{\textbf{Source-covered (372 identities, 314 with defined AUPRC)}} \\
\midrule
Empirical backbone & 0.4774 & 0.3339 & \textbf{0.7869} \\
COHERE & \textbf{0.4801} & \textbf{0.3366} & \underline{0.7868} \\
Identity shuffle & \underline{0.4794} & \underline{0.3354} & 0.7855 \\
\midrule
\multicolumn{4}{c}{\textbf{Source-free (8 identities, 6 with defined AUPRC)}} \\
\midrule
Empirical backbone & \underline{0.3476} & 0.0846 & \underline{0.2125} \\
COHERE & \textbf{0.3766} & \underline{0.0848} & 0.0857 \\
Identity shuffle & 0.3408 & \textbf{0.0849} & \textbf{0.2571} \\
\bottomrule
\end{tabular}
\end{cohereapptable}

AUPRC changes with identity correction (paired 95\% intervals) are $+0.0027$ $[+0.0021,+0.0033]$ with sources and $+0.00015$ $[-0.00017,+0.00049]$ for the six scorable queries without sources.

\subsection{OP3 Queries Without Training Overlap}
\label{app:op3-overlap}

We evaluate the same fitted models on the 70 B-cell and 68 myeloid queries with no training overlap. We recompute ES within each cell type and average scores across the two cell types.

\begin{cohereapptable}
\caption{\textbf{OP3 results on 138 disjoint queries.} Bold and underlining mark the best and second-best values within each group. Appendices~\ref{app:empirical-variants} and~\ref{app:complete-controls} describe the variants.}
\label{tab:op3-overlap-methods}
\small\setlength{\tabcolsep}{2pt}
\begin{tabular*}{\linewidth}{@{\extracolsep{\fill}}lccccc@{}}
\toprule
Method & PDCorr$\uparrow$ & MSE$\downarrow$ & AUPRC$\uparrow$ & DirAgr$\uparrow$ & ES$\uparrow$ \\
\midrule
\multicolumn{6}{c}{\textbf{Benchmark predictors}} \\
\midrule
COHERE & \underline{0.5421} & 1.01e-2 & \textbf{0.2577} & \underline{0.8132} & \underline{0.2653} \\
Direct & 0.5096 & \textbf{6.45e-3} & \underline{0.2269} & 0.7743 & $-\text{0.0200}$ \\
CellFlow & \textbf{0.5537} & \underline{7.32e-3} & 0.0576 & \textbf{0.8353} & \textbf{0.3994} \\
STATE & 0.4957 & 8.52e-3 & 0.1490 & 0.7879 & 0.1658 \\
PerturbDiff scratch & 0.3934 & 1.73e-2 & 0.1772 & 0.7435 & 0.0023 \\
\midrule
\multicolumn{6}{c}{\textbf{Additional COHERE variants}} \\
\midrule
Independent full & \textbf{0.5532} & \textbf{9.92e-3} & 0.2390 & \underline{0.8136} & 0.2019 \\
Center + affine & 0.3881 & 1.23e-2 & \underline{0.2586} & 0.7544 & 0.1423 \\
Unshrunk ($\alpha=1$) & \underline{0.5480} & 1.04e-2 & \textbf{0.2591} & \textbf{0.8139} & \textbf{0.2580} \\
Source shape & 0.5421 & \underline{1.01e-2} & 0.2331 & 0.8132 & \underline{0.2101} \\
\bottomrule
\end{tabular*}
\end{cohereapptable}

COHERE retains its AUPRC lead over Direct and PerturbDiff trained from scratch (Table~\ref{tab:op3-overlap-methods}). CellFlow leads in PDCorr and Direct has the lowest MSE among the benchmark predictors. Both the center-plus-affine and unshrunk variants slightly exceed COHERE in AUPRC.

\subsection{Matched Comparison With Rhaister}
\label{app:rhaister-comparison}
We fit the few-shot Rhaister model \citep{svensson2026rhaister} to the training observations on PBMC and Nadig, using its alternating least squares, ridge regression, and calibration steps.

We weight mean responses by target cell count within identity and give identities equal weight.
We compute LFC Spearman correlations within contexts using observed DE genes with finite LFCs in the data and all four predictors (COHERE, Rhaister, STATE, and PerturbDiff scratch). Each group must have at least 20 response cells and 20 controls.
We average defined correlations first within each identity and then across the identities shared by both methods.

\begin{cohereapptable}
\caption{\textbf{Mean responses and local LFC rankings on shared identities.} PBMC includes 62 cytokines for both comparisons. Nadig includes 372 genes for the mean metrics and 275 for local LFC Spearman. LFC rankings use genes with finite values for all four predictors.}
\label{tab:rhaister-comparison}
\renewcommand{\arraystretch}{1.0}
\setlength{\aboverulesep}{1.6pt}\setlength{\belowrulesep}{1.6pt}
\begin{tabular}{lcccc}
\toprule
Method & PDCorr$\uparrow$ & MSE$\downarrow$ & MAE$\downarrow$ & LFC Spearman$\uparrow$ \\
\midrule
\multicolumn{5}{c}{\textbf{PBMC}} \\
\midrule
COHERE & \textbf{0.8957} & \textbf{9.221\,\texttimes\,10\textsuperscript{\textminus 5}} & \textbf{0.0038} & \textbf{0.5499} \\
Rhaister & 0.8462 & 1.532\,\texttimes\,10\textsuperscript{\textminus 4} & 0.0058 & 0.5470 \\
\midrule
\multicolumn{5}{c}{\textbf{Nadig}} \\
\midrule
COHERE & \textbf{0.4801} & \textbf{6.531\,\texttimes\,10\textsuperscript{\textminus 3}} & \textbf{0.0558} & \textbf{0.6971} \\
Rhaister & 0.4347 & 7.072\,\texttimes\,10\textsuperscript{\textminus 3} & 0.0583 & 0.5078 \\
\bottomrule
\end{tabular}
\end{cohereapptable}

COHERE achieves higher PDCorr and lower mean errors than Rhaister on both datasets (Table~\ref{tab:rhaister-comparison}). Their LFC correlations are similar on PBMC but differ on Nadig (COHERE $0.6971$, Rhaister $0.5078$).

\newpage
\paragraph{Local DE ranking.}
For this comparison we recompute DE labels using local controls and apply the benchmark score ceiling. On PBMC we form groups by donor and cell type. We average defined AUPRCs within perturbations and then across shared identities.
Rhaister has higher local AUPRC than COHERE on PBMC ($0.3831$ vs.\ $0.2422$, 62 cytokines) and Nadig ($0.4340$ vs.\ $0.3366$, 314 perturbations).
For the PBMC comparison with Direct, we use stable log-$p$ scores (Appendix~\ref{app:local-de}).

\subsection{Paired Uncertainty Estimates}
\label{app:paired-controls}

We draw 2,000 paired bootstrap samples of perturbation identities (cytokines on PBMC and genes on Nadig). On external datasets we preserve each identity's weight across contexts and average the context scores equally. We recompute ES in each draw and hold the fitted models, evaluation populations, and PDS candidate pools fixed. The 95\% intervals describe variation across identities without adjustment for multiple comparisons.

\begin{cohereappfigure}
\centering
\includegraphics[width=\linewidth]{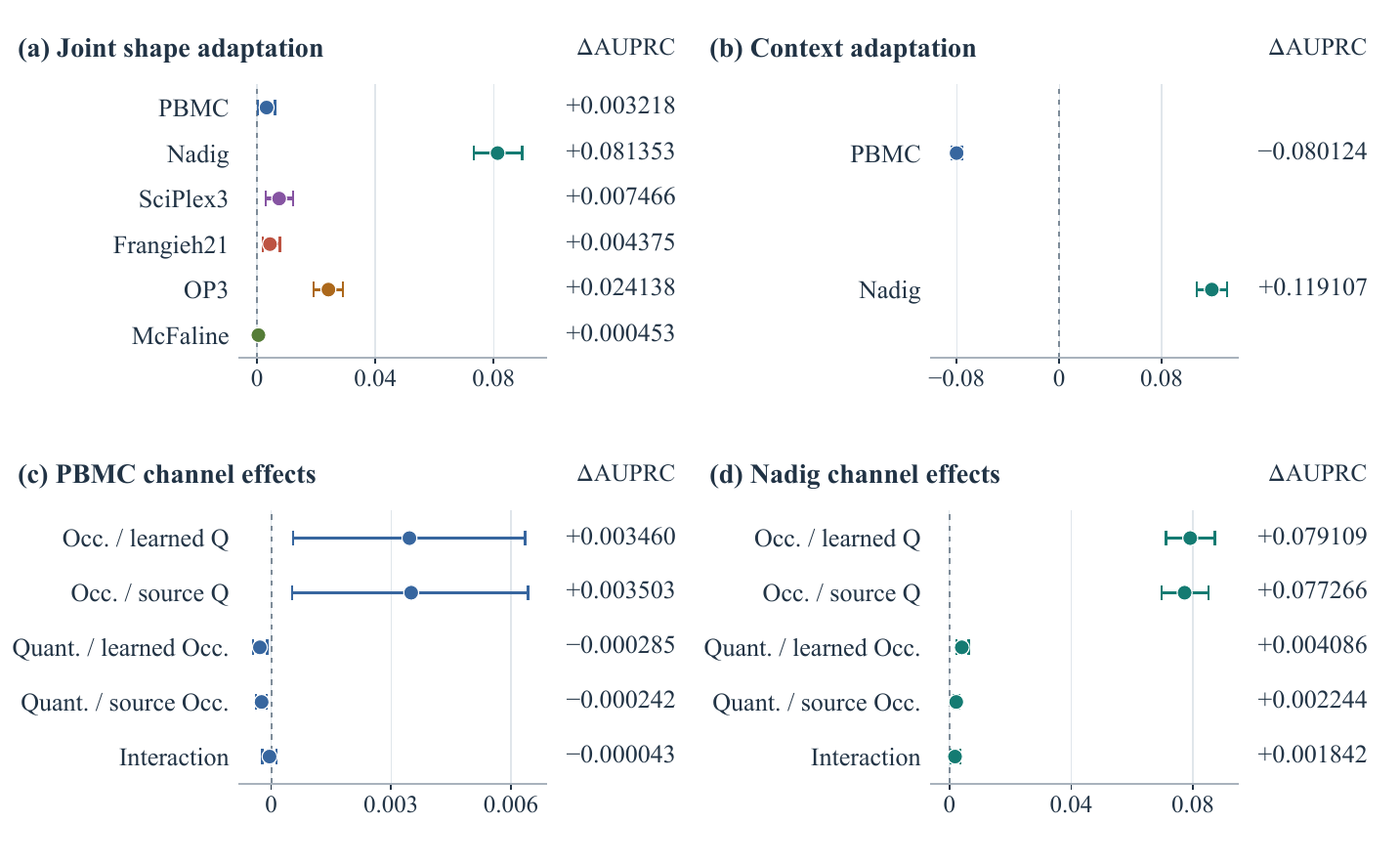}
\caption{\textbf{Paired AUPRC differences with 95\% intervals.} (a) Joint shape adaptation at fixed predicted means. (b) Empirical backbone minus Direct. (c,d) Effects of adapting occurrence (Occ.) and quantiles (Q) and their interaction. The descriptor after the slash is fixed. Dashed lines mark zero.}
\label{fig:core-mechanisms}
\end{cohereappfigure}

At fixed means, joint shape adaptation improves benchmark AUPRC on all six datasets (Figure~\ref{fig:core-mechanisms}a). McFaline has the smallest gain, $0.000453$ (95\% interval $[0.000359,0.000551]$).

Relative to Direct, adapting all descriptors before identity correction lowers AUPRC on pooled PBMC and raises it on Nadig (Figure~\ref{fig:core-mechanisms}b). At fixed means, adapting occurrence improves AUPRC on both datasets. Adapting quantiles reduces it on PBMC and improves it on Nadig (panels c,d). Appendix~\ref{app:factorial} defines the channel interaction.

\section{Response Representation and Adaptation}
\label{app:ablations}

\subsection{Source-Preserving Reconstruction}
\label{app:source-preservation}
The subspace-only model uses the same coordinates $H_{cp}=R_{cp}B$ as COHERE but reconstructs $\widehat R_{cp}=\widehat H_{cp}B^\top$. This removes $R_{cp}(I_G-BB^\top)$ during both fitting and inference. We retrain the adapter, identity correction, and shrinkage under the same budgets and selection rules, keeping the response basis, normalization, control anchors, and allocator fixed.

\paragraph{Effects of source preservation.}
Table~\ref{tab:source-preservation-pbmc} gives paired differences for the metrics in Table~\ref{tab:source-preservation-main}.
Retaining source detail improves AUPRC and reduces marginal errors on both datasets (Table~\ref{tab:marginal-baseline-intervals}). Mean accuracy improves on PBMC and declines on Nadig. The MSE ratio (COHERE to subspace-only) is $0.78959$ $[0.73716,0.83403]$ on PBMC and $1.20801$ $[1.17975,1.23693]$ on Nadig.

\begin{cohereapptable}
\caption{\textbf{Effect of preserving source information.} Differences are COHERE minus the retrained subspace-only model. Lower MSE and MAE and higher values of the other metrics favor COHERE.}
\label{tab:source-preservation-pbmc}
\footnotesize\setlength{\tabcolsep}{2pt}
\begin{tabular*}{\linewidth}{@{\extracolsep{\fill}}lcccc@{}}
\toprule
& \multicolumn{2}{c}{\textbf{PBMC}} & \multicolumn{2}{c}{\textbf{Nadig}} \\
\cmidrule(lr){2-3}\cmidrule(l){4-5}
Metric & $\Delta$ & 95\% interval & $\Delta$ & 95\% interval \\
\midrule
PDCorr & $\text{0.03614}$ & $[\text{0.02741},\,\text{0.04742}]$ & $-\text{0.01131}$ & $[-\text{0.01776},\,-\text{0.00483}]$ \\
MSE & $-\text{2.457e-5}$ & $[-\text{3.252e-5},\,-\text{1.843e-5}]$ & $\text{1.139e-3}$ & $[\text{9.985e-4},\,\text{1.293e-3}]$ \\
MAE & $-\text{8.246e-4}$ & $[-\text{1.008e-3},\,-\text{6.813e-4}]$ & $\text{6.386e-3}$ & $[\text{5.868e-3},\,\text{6.903e-3}]$ \\
DEOver & $\text{0.10670}$ & $[\text{0.09786},\,\text{0.11471}]$ & $\text{0.04776}$ & $[\text{0.03164},\,\text{0.06553}]$ \\
DEPrec & $\text{0.05347}$ & $[\text{0.04987},\,\text{0.05691}]$ & $\text{0.05178}$ & $[\text{0.04566},\,\text{0.05827}]$ \\
AUPRC & $\text{0.11018}$ & $[\text{0.10319},\,\text{0.11731}]$ & $\text{0.12558}$ & $[\text{0.11491},\,\text{0.13606}]$ \\
\bottomrule
\end{tabular*}
\end{cohereapptable}

\subsection{Alternative Response Bases}
\paragraph{Basis construction.}
We derive both 128-dimensional bases from the same training responses. The mean-derived basis uses centered mean shifts.
For the shape-aware basis we normalize centered mean, occurrence-logit, and positive-quantile blocks by their respective root-mean-square scales.
We weight the $K$ quantile blocks jointly by $1/\sqrt K$ and use the leading right singular vectors of the stacked matrix as the basis.

We measure how well each basis represents the differences between observed target descriptors and their source estimates.
Across test queries with sources, we divide the sum of squared projection norms by the sum of squared norms of these differences. For positive quantiles we restrict both the differences and the basis to genes with positive support in both populations and use a least-squares projection.
The shape-aware basis increases this fraction for occurrence from $0.139$ to $0.255$ on PBMC and from $0.589$ to $0.831$ on Nadig. For positive quantiles the corresponding increases are from $0.224$ to $0.549$ and from $0.636$ to $0.839$. Coverage of mean shifts decreases slightly.

\begin{figure}[!htbp]
\centering
\includegraphics[width=\linewidth]{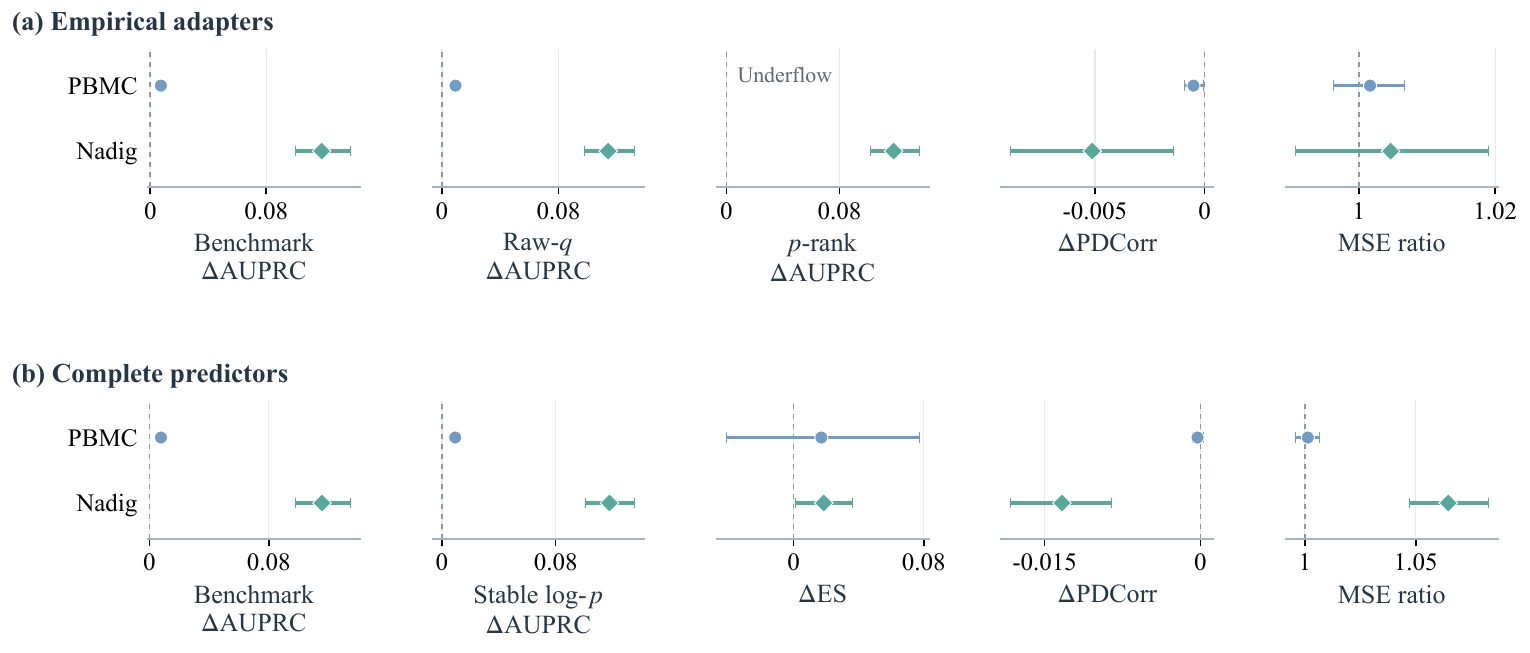}
\caption{\textbf{Response bases for (a) empirical adapters and (b) two-adapter predictors with identity correction.} Bars show paired 95\% intervals. MSE is a ratio (shape-aware over mean-derived). Other estimates are differences (shape-aware minus mean-derived). Dashed lines mark the null. Benchmark uses capped BH scores. Numerical underflow prevents reliable PBMC ranking by unadjusted $p$-values in (a). Panel (b) uses stable log-$p$ scores.}
\label{fig:basis-comparisons}
\end{figure}

\paragraph{Empirical adapters.}
We retrain the adapter with each basis under the same budget, fixing cell ordering and realization and omitting identity correction. The shape-aware basis improves AUPRC and slightly reduces PDCorr on both datasets (Figure~\ref{fig:basis-comparisons}a). Both MSE-ratio intervals include one.

\paragraph{Complete-predictor basis comparison.}
\label{app:full-basis}
We fit separate adapters for each basis. One learns mean shifts alone. The other learns all three descriptor families, but we replace its predicted mean shift with the mean-only prediction before identity correction.
We refit both models with identical identity folds. We select checkpoints independently at each stage using the budgets and criteria in Appendix~\ref{app:implementation}. Both variants use the same frozen allocator and its original ordering representation.
Without source observations, both variants pass the zero descriptor directly to cell realization, bypassing adaptation and identity correction. Table~\ref{tab:full-basis-all} also reports results for the original shared-adapter COHERE model.

Figure~\ref{fig:basis-comparisons}b shows that the shape-aware basis improves AUPRC on both datasets under benchmark scoring and stable log-$p$ scoring (Appendix~\ref{app:score-basis-diagnostics}). On PBMC, the paired interval for the PDCorr difference includes zero and the interval for the MSE ratio includes one. On Nadig, the gain in DE ranking comes with lower PDCorr and higher MSE.

\begin{cohereapptable}
\caption{\textbf{Complete predictors under benchmark scoring.} For each basis, we refit one adapter for mean shifts alone and another for all three descriptor families. Bold marks the best displayed value per dataset and metric, including ties.}
\label{tab:full-basis-all}
\begingroup
\fontsize{8.4}{9.7}\selectfont
\setlength{\tabcolsep}{2pt}
\renewcommand{\arraystretch}{1.0}
\setlength{\aboverulesep}{1.5pt}\setlength{\belowrulesep}{1.5pt}
\begin{tabular*}{\linewidth}{@{}l@{\hspace{9pt}}l@{\hspace{8pt}\extracolsep{\fill}}*{7}{c}@{}}
\toprule
Dataset & Method & DEOver$\uparrow$ & DEPrec$\uparrow$ & ES$\uparrow$ & DirAgr$\uparrow$ & LFCSpear$\uparrow$ & AUPRC$\uparrow$ & AUROC$\uparrow$ \\
\midrule
PBMC & Mean basis & \textbf{0.59785} & 0.59073 & 0.85260 & \textbf{0.85779} & \textbf{0.71704} & 0.64305 & 0.64519 \\
 & Shape-aware basis & 0.58634 & \textbf{0.59561} & \textbf{0.86961} & 0.84085 & 0.67215 & \textbf{0.65075} & \textbf{0.65338} \\
 & COHERE & 0.59725 & 0.59087 & 0.85364 & 0.85700 & 0.71584 & 0.64345 & 0.64563 \\
\midrule
Nadig & Mean basis & 0.25555 & 0.21251 & 0.78721 & 0.88229 & 0.70391 & 0.33225 & 0.77039 \\
 & Shape-aware basis & \textbf{0.28797} & \textbf{0.25972} & \textbf{0.80575} & 0.87562 & 0.69966 & \textbf{0.44803} & \textbf{0.78938} \\
 & COHERE & 0.24852 & 0.20733 & 0.78167 & \textbf{0.88607} & \textbf{0.71128} & 0.33193 & 0.76812 \\
\end{tabular*}\par
\begin{tabular*}{\linewidth}{@{}l@{\hspace{9pt}}l@{\hspace{8pt}\extracolsep{\fill}}*{6}{c}@{}}
\midrule
Dataset & Method & PDCorr$\uparrow$ & MSE$\downarrow$ & MAE$\downarrow$ & PDS$_1$$\uparrow$ & PDS$_2$$\uparrow$ & PDS$_{\cos}$$\uparrow$ \\
\midrule
PBMC & Mean basis & 0.89552 & \textbf{9.184e-5} & \textbf{0.00382} & \textbf{0.98543} & \textbf{0.97763} & 0.98959 \\
 & Shape-aware basis & 0.89525 & 9.197e-5 & 0.00389 & \textbf{0.98543} & \textbf{0.97763} & 0.99011 \\
 & COHERE & \textbf{0.89572} & 9.221e-5 & \textbf{0.00382} & \textbf{0.98543} & 0.97711 & \textbf{0.99063} \\
\midrule
Nadig & Mean basis & 0.47043 & \textbf{6.599e-3} & \textbf{0.05595} & \textbf{0.84232} & \textbf{0.86392} & 0.74679 \\
 & Shape-aware basis & 0.45711 & 7.025e-3 & 0.05731 & 0.83445 & 0.85639 & \textbf{0.75409} \\
 & COHERE & \textbf{0.47792} & 6.612e-3 & 0.05598 & 0.84019 & 0.86208 & 0.74600 \\
\bottomrule
\end{tabular*}\par
\endgroup
\end{cohereapptable}

On PBMC, the mean-derived basis leads in validation AUPRC ($0.7421$ vs.\ $0.7391$), but the shape-aware basis leads on the test set. On Nadig, the shape-aware basis raises validation AUPRC from $0.2861$ to $0.3712$ and lowers PDCorr from $0.4693$ to $0.4639$, matching the test-set trade-off.

\subsection{Empirical Adaptation Variants}
\label{app:empirical-variants}
We vary which descriptors the empirical adapter updates and how it shares factors across families.
Mean-only adaptation reuses source shape descriptors. Center-plus-affine adaptation omits low-rank mixing.
Independent empirical adaptation uses separate factor pairs for mean, occurrence, and positive quantiles, with the five quantiles sharing their family's factors.

Mean accuracy is similar across PBMC variants (Table~\ref{tab:empirical-variants}). On Nadig, shared and independent mean--shape adapters outperform mean-only and center-plus-affine adaptation in AUPRC.

\begin{cohereapptable}
\caption{\textbf{Empirical adaptation variants on PBMC and Nadig.} All variants omit identity correction and share the same cell construction. Bold marks the best scores per dataset, including displayed ties.}
\label{tab:empirical-variants}
\begingroup
\fontsize{8}{9.2}\selectfont
\setlength{\tabcolsep}{1.4pt}
\renewcommand{\arraystretch}{1.00}
\resizebox{\linewidth}{!}{%
\begin{tabular}{@{}l*{13}{c}@{}}
\toprule
Variant & {\fontsize{7}{8}\selectfont DEOver$\scriptstyle\uparrow$} & {\fontsize{7}{8}\selectfont DEPrec$\scriptstyle\uparrow$} & {\fontsize{7}{8}\selectfont ES$\scriptstyle\uparrow$} & {\fontsize{7}{8}\selectfont DirAgr$\scriptstyle\uparrow$} & {\fontsize{7}{8}\selectfont LFCSpear$\scriptstyle\uparrow$} & {\fontsize{7}{8}\selectfont AUPRC$\scriptstyle\uparrow$} & {\fontsize{7}{8}\selectfont AUROC$\scriptstyle\uparrow$} & {\fontsize{7}{8}\selectfont PDCorr$\scriptstyle\uparrow$} & {\fontsize{7}{8}\selectfont MSE$\scriptstyle\downarrow$} & {\fontsize{7}{8}\selectfont MAE$\scriptstyle\downarrow$} & {\fontsize{7}{8}\selectfont PDS$_1$$\scriptstyle\uparrow$} & {\fontsize{7}{8}\selectfont PDS$_2$$\scriptstyle\uparrow$} & {\fontsize{7}{8}\selectfont PDS$_{\cos}$$\scriptstyle\uparrow$} \\
\midrule
\multicolumn{14}{c}{\textbf{PBMC}} \\
\midrule
Empirical backbone & 0.5974 & 0.5908 & 0.8542 & 0.8571 & 0.7158 & 0.6434 & 0.6456 & \textbf{0.8957} & \textbf{9.23e-5} & 3.82e-3 & \textbf{0.9854} & \textbf{0.9768} & \textbf{0.9906} \\
Mean only (source shape) & 0.5956 & 0.5900 & \textbf{0.8741} & 0.8571 & 0.7158 & 0.6402 & 0.6416 & \textbf{0.8957} & \textbf{9.23e-5} & 3.82e-3 & \textbf{0.9854} & \textbf{0.9768} & \textbf{0.9906} \\
Center + affine & \textbf{0.5985} & \textbf{0.5912} & 0.8404 & \textbf{0.8602} & \textbf{0.7203} & \textbf{0.6435} & \textbf{0.6458} & 0.8951 & 9.29e-5 & \textbf{3.81e-3} & \textbf{0.9854} & 0.9766 & \textbf{0.9906} \\
Independent empirical & 0.5972 & 0.5908 & 0.8648 & 0.8571 & 0.7158 & 0.6434 & 0.6454 & \textbf{0.8957} & \textbf{9.23e-5} & 3.82e-3 & \textbf{0.9854} & \textbf{0.9768} & \textbf{0.9906} \\
\midrule
\multicolumn{14}{c}{\textbf{Nadig}} \\
\midrule
Empirical backbone & 0.2452 & 0.2063 & 0.7817 & \textbf{0.8844} & 0.7087 & 0.3293 & 0.7663 & 0.4747 & 6.61e-3 & 5.60e-2 & 0.8395 & 0.8619 & 0.7507 \\
Mean only (source shape) & 0.2273 & 0.1714 & 0.7199 & 0.8806 & 0.7070 & 0.2496 & 0.7362 & 0.4715 & 6.97e-3 & 5.72e-2 & \textbf{0.8416} & \textbf{0.8635} & \textbf{0.7587} \\
Center + affine & 0.1750 & 0.1476 & 0.6564 & 0.8334 & 0.6452 & 0.2532 & 0.7074 & 0.4067 & 8.03e-3 & 5.95e-2 & 0.6273 & 0.6367 & 0.6005 \\
Independent empirical & \textbf{0.2479} & \textbf{0.2110} & \textbf{0.7879} & 0.8837 & \textbf{0.7132} & \textbf{0.3323} & \textbf{0.7692} & \textbf{0.4760} & \textbf{6.59e-3} & \textbf{5.59e-2} & 0.8403 & 0.8622 & 0.7462 \\
\bottomrule
\end{tabular}%
}
\endgroup
\end{cohereapptable}

\paragraph{Context adaptation.}
Relative to Direct, the empirical backbone improves mean accuracy and both L1 and L2 perturbation discrimination on PBMC and Nadig. Cosine discrimination declines slightly on PBMC and by $0.0241$ on Nadig. AUPRC decreases on PBMC and increases on Nadig (Figure~\ref{fig:core-mechanisms}b).

\subsection{Identity Correction and Feature Correspondence}
\label{app:identity-pairs}
With the empirical backbone fixed, identity correction improves AUPRC by $4.5\times10^{-5}$ on PBMC and $2.7\times10^{-3}$ on Nadig (Table~\ref{tab:direct-core}).
To test the role of feature correspondence, we permute identity features across splits within each dataset, preserving missing and zero entries. We then refit the identity head and shrinkage scalar on the frozen backbone.

With the main PBMC backbone, PDCorr and AUPRC remain $0.8957$ and $0.6434$ to four decimal places after permutation. MSE changes from $9.22\times10^{-5}$ to $9.23\times10^{-5}$. With the main Nadig backbone, PDCorr falls from $0.4779$ to $0.4765$ and AUPRC from $0.3319$ to $0.3307$. Table~\ref{tab:nadig-source-coverage} separates Nadig results by source coverage.
On each external dataset, both assignments use the same frozen backbone selected for this ablation, distinct from the main checkpoint. Changes are below $5\times10^{-4}$ in AUPRC and $2\times10^{-3}$ in PDCorr in absolute value, with no consistent direction.

\subsection{Shared Factors and Additional Controls}
\label{app:complete-controls}
We compare shared factors with independent factor pairs of the same rank for the three descriptor families. The five quantile rows share one pair in the independent model. We refit the adapter and identity correction for each design. Auxiliary empirical fits use the same budget except on Nadig, where the shared model uses 4,000 updates per fit and the independent model uses 2,000.

Table~\ref{tab:complete-control-summary} compares the complete predictors. Independent factors raise PDCorr by $0.010738$ and reduce MSE by 2.36\% on OP3 but lower AUPRC by $0.018296$. Absolute AUPRC differences stay below $0.003$ on the other five datasets.
\begin{cohereapptable}
\caption{\textbf{Independent versus shared factors in complete predictors.} Differences are independent minus shared. MSE changes are relative to the shared model. Negative changes indicate lower error.}
\label{tab:complete-control-summary}
\small\begin{tabular}{lccc}\toprule
Dataset & $\Delta$PDCorr $(10^{-3})$ & MSE change (\%) & $\Delta$AUPRC $(10^{-3})$ \\
\midrule
PBMC & $-0.009$ & $+0.10$ & $-0.092$ \\
Nadig & $+1.275$ & $-0.30$ & $+2.481$ \\
SciPlex3 & $-4.871$ & $+12.45$ & $-1.681$ \\
Frangieh21 & $-0.770$ & $+3.05$ & $+0.573$ \\
OP3 & $+10.738$ & $-2.36$ & $-18.296$ \\
McFaline & $-0.126$ & $+0.02$ & $-0.001$ \\
\bottomrule\end{tabular}
\end{cohereapptable}%

\newpage
Table~\ref{tab:complete-sciplex3} compares the variants on external datasets. Empirical models omit identity correction, and the center-plus-affine model also omits low-rank mixing.

At inference, Unshrunk sets $\alpha=1$ and Source shape restores source occurrence logits and quantiles at COHERE's predicted means. Removing shrinkage slightly raises both AUPRC and MSE on OP3.

\begin{cohereapptable}
\caption{\textbf{External adaptation and inference controls.} Bold and underlining mark the two best distinct values per column.}
\label{tab:complete-sciplex3}
\footnotesize\setlength{\tabcolsep}{2pt}
\begin{tabular*}{\linewidth}{@{\extracolsep{\fill}}lcccccc@{}}
\toprule
& \multicolumn{3}{c}{\textbf{SciPlex3}} & \multicolumn{3}{c}{\textbf{Frangieh21}} \\
\cmidrule(lr){2-4}\cmidrule(l){5-7}
Variant & PDCorr$\uparrow$ & MSE$\downarrow$ & AUPRC$\uparrow$ & PDCorr$\uparrow$ & MSE$\downarrow$ & AUPRC$\uparrow$ \\
\midrule
Empirical backbone & \textbf{0.4830} & \textbf{9.38e-4} & 0.1193 & 0.2886 & 2.67e-3 & 0.0369 \\
Independent empirical & 0.4786 & 1.05e-3 & 0.1175 & 0.2907 & 2.77e-3 & \underline{0.0372} \\
COHERE & \underline{0.4807} & \underline{9.55e-4} & \underline{0.1198} & 0.2923 & 2.70e-3 & 0.0368 \\
Independent full & 0.4759 & 1.07e-3 & 0.1181 & 0.2915 & 2.78e-3 & \textbf{0.0374} \\
Center + affine & 0.3255 & 1.02e-3 & 0.0950 & 0.2845 & \underline{2.20e-3} & 0.0351 \\
Direct transfer & 0.1999 & 1.29e-3 & 0.1085 & \underline{0.2974} & \textbf{1.97e-3} & 0.0291 \\
Unshrunk ($\alpha=1$) & 0.4540 & 1.09e-3 & \textbf{0.1216} & \textbf{0.3029} & 2.83e-3 & 0.0370 \\
Source shape & \underline{0.4807} & \underline{9.55e-4} & 0.1123 & 0.2923 & 2.70e-3 & 0.0324 \\
\midrule
& \multicolumn{3}{c}{\textbf{OP3}} & \multicolumn{3}{c}{\textbf{McFaline}} \\
\cmidrule(lr){2-4}\cmidrule(l){5-7}
Variant & PDCorr$\uparrow$ & MSE$\downarrow$ & AUPRC$\uparrow$ & PDCorr$\uparrow$ & MSE$\downarrow$ & AUPRC$\uparrow$ \\
\midrule
Empirical backbone & 0.5310 & 1.01e-2 & 0.2548 & 0.2766 & \textbf{5.77e-4} & 0.0099 \\
Independent empirical & 0.5427 & \underline{9.80e-3} & 0.2365 & 0.2766 & \textbf{5.77e-4} & 0.0099 \\
COHERE & 0.5406 & 1.04e-2 & 0.2568 & \underline{0.2827} & \textbf{5.77e-4} & 0.0099 \\
Independent full & \textbf{0.5513} & 1.02e-2 & 0.2385 & 0.2825 & \textbf{5.77e-4} & 0.0099 \\
Center + affine & 0.3936 & 1.22e-2 & \textbf{0.2585} & 0.2760 & \textbf{5.77e-4} & \underline{0.0100} \\
Direct transfer & 0.5125 & \textbf{6.40e-3} & 0.2265 & 0.2584 & \underline{6.06e-4} & \textbf{0.0102} \\
Unshrunk ($\alpha=1$) & \underline{0.5459} & 1.07e-2 & \underline{0.2581} & \textbf{0.2853} & \textbf{5.77e-4} & 0.0099 \\
Source shape & 0.5406 & 1.04e-2 & 0.2327 & \underline{0.2827} & \textbf{5.77e-4} & 0.0094 \\
\bottomrule
\end{tabular*}
\end{cohereapptable}

\section{Shape Interventions and Marginal Fidelity}

\subsection{Joint and Channel-Wise Shape Effects}
\label{app:factorial}

For metric $M$, let $M_{ab}$ denote the score obtained with occurrence logits $a$ and positive quantiles $b$, where 0 denotes source descriptors and 1 denotes adapted descriptors. The joint effect is $M_{11}-M_{00}$ and the interaction is $M_{11}-M_{10}-M_{01}+M_{00}$. We hold the model, feasible means, controls, cell counts, ordering, and realization procedure fixed. For external AUPRC and DE precision, each comparison includes only context--perturbation pairs with defined scores under all four interventions.

Adapting occurrence improves AUPRC under both quantile choices on every benchmark (Table~\ref{tab:component-ablation-full-six}). Quantile effects depend on the dataset and the occurrence channel. For example, on OP3 the gain from occurrence adaptation is $0.02339$ with source quantiles and $0.02224$ with learned quantiles, giving a negative interaction. On McFaline both quantile effects on AUPRC are negative, with magnitudes below $2\times10^{-6}$.

\begin{cohereapptable}
\caption{\textbf{AUPRC at fixed predicted means.} Indices give occurrence then quantiles (0 source, 1 adapted). Bold and underlining mark the two highest distinct values per row.}
\label{tab:reproduction-inputs}
\small\setlength{\tabcolsep}{2pt}
\begin{tabular*}{\linewidth}{@{\extracolsep{\fill}}lcccc@{}}
\toprule
Dataset & $A_{00}$ & $A_{10}$ & $A_{01}$ & $A_{11}$ \\
\midrule
PBMC & 0.6402 & \textbf{0.6437} & 0.6400 & \underline{0.6434} \\
Nadig & 0.2506 & \underline{0.3278} & 0.2528 & \textbf{0.3319} \\
SciPlex3 & 0.1123 & \underline{0.1197} & 0.1124 & \textbf{0.1198} \\
Frangieh21 & 0.0324 & \underline{0.0365} & 0.0325 & \textbf{0.0368} \\
OP3 & 0.2327 & \underline{0.2560} & 0.2346 & \textbf{0.2568} \\
McFaline & \underline{0.0094} & \textbf{0.0099} & \underline{0.0094} & \textbf{0.0099} \\
\bottomrule
\end{tabular*}
\end{cohereapptable}

\begin{cohereapptable}
\caption{\textbf{Conditional effects of shape adaptation.} Each entry is the change from source to adapted occurrence logits (Occ.) or positive quantiles (Q) with the other descriptor fixed. Effects use unrounded scores. Figure~\ref{fig:core-mechanisms} gives paired AUPRC intervals for PBMC and Nadig.}
\label{tab:component-ablation-full-six}
\footnotesize\setlength{\tabcolsep}{2pt}
\begin{tabular*}{\linewidth}{@{\extracolsep{\fill}}lcccccc@{}}
\toprule
\multicolumn{7}{c}{\textbf{(a) $\Delta$AUPRC}} \\
\midrule
Varied / fixed & PBMC & Nadig & SciPlex3 & Frangieh21 & OP3 & McFaline \\
\midrule
Occ. / learned Q & $+\text{3.460e-3}$ & $+\text{7.911e-2}$ & $+\text{7.372e-3}$ & $+\text{4.307e-3}$ & $+\text{2.224e-2}$ & $+\text{4.551e-4}$ \\
Occ. / source Q & $+\text{3.503e-3}$ & $+\text{7.727e-2}$ & $+\text{7.359e-3}$ & $+\text{4.044e-3}$ & $+\text{2.339e-2}$ & $+\text{4.538e-4}$ \\
Quant. / learned Occ. & $-\text{2.848e-4}$ & $+\text{4.086e-3}$ & $+\text{1.077e-4}$ & $+\text{3.309e-4}$ & $+\text{7.444e-4}$ & $-\text{6.463e-7}$ \\
Quant. / source Occ. & $-\text{2.423e-4}$ & $+\text{2.244e-3}$ & $+\text{9.425e-5}$ & $+\text{6.785e-5}$ & $+\text{1.899e-3}$ & $-\text{1.874e-6}$ \\
\midrule
\multicolumn{7}{c}{\textbf{(b) $\Delta$DEPrec}} \\
\midrule
Varied / fixed & PBMC & Nadig & SciPlex3 & Frangieh21 & OP3 & McFaline \\
\midrule
Occ. / learned Q & $+\text{1.134e-3}$ & $+\text{3.389e-2}$ & $+\text{3.914e-3}$ & $+\text{9.162e-4}$ & $+\text{2.898e-3}$ & $+\text{6.080e-4}$ \\
Occ. / source Q & $+\text{1.073e-3}$ & $+\text{3.311e-2}$ & $+\text{3.556e-3}$ & $+\text{9.899e-4}$ & $+\text{3.384e-3}$ & $+\text{6.019e-4}$ \\
Quant. / learned Occ. & $-\text{6.033e-5}$ & $+\text{6.498e-4}$ & $+\text{2.933e-4}$ & $-\text{1.050e-4}$ & $-\text{1.175e-5}$ & $-\text{9.507e-7}$ \\
Quant. / source Occ. & $-\text{1.213e-4}$ & $-\text{1.282e-4}$ & $-\text{6.428e-5}$ & $-\text{3.132e-5}$ & $+\text{4.741e-4}$ & $-\text{7.092e-6}$ \\
\bottomrule
\end{tabular*}
\end{cohereapptable}

Tables~\ref{tab:reproduction-inputs} and~\ref{tab:component-ablation-full-six} show that on Nadig, adapting quantiles in addition to occurrence raises AUPRC from $0.3278$ to $0.3319$ and improves DE precision. DE-list overlap falls from $0.2544$ to $0.2485$. On PBMC, adapting occurrence alone yields slightly higher AUPRC than adapting both descriptors.

\subsection{Shape Adaptation at Observed Target Means}
\label{app:observedmeans}
To separate shape adaptation from mean-estimation error, we repeat the four interventions of Appendix~\ref{app:factorial} with the seed-42 model at the observed target means. All these means are feasible. Table~\ref{tab:observedmeans} reports AUPRC for each intervention.
\begin{cohereapptable}
\caption{\textbf{AUPRC at observed target means.} The indices follow Table~\ref{tab:reproduction-inputs}. The last column gives the joint effect before rounding.}
\label{tab:observedmeans}
\small\setlength{\tabcolsep}{2pt}
\begin{tabular*}{\linewidth}{@{\extracolsep{\fill}}lccccc@{}}
\toprule
Dataset & $A_{00}$ & $A_{10}$ & $A_{01}$ & $A_{11}$ & $A_{11}-A_{00}$ \\
\midrule
PBMC & 0.7573 & 0.7655 & 0.7570 & 0.7652 & $+0.0079$ \\
Nadig & 0.3200 & 0.4806 & 0.3229 & 0.4888 & $+0.1688$ \\
\bottomrule
\end{tabular*}
\end{cohereapptable}

At the observed means, occurrence adaptation explains most of the AUPRC gain on both datasets. Further adapting quantiles raises AUPRC on Nadig and slightly lowers it on PBMC.

\subsection{Marginal Errors on the Primary Benchmarks}
\label{app:marginal-baselines}
We compare predicted and observed distributions over 2,000 genes in log1p units for each of the 4,452 PBMC and 380 Nadig test groups.
For each gene and group, $W_1$ integrates the absolute difference between the two empirical cumulative distribution functions, including the mass at zero.
Occurrence MAE is the absolute difference in fractions with expression strictly above zero.
We average over genes, then over groups within each perturbation identity, and finally weight the 62 PBMC or 380 Nadig identities equally.
Thus $W_1$ retains processed log1p units and occurrence error is dimensionless.
Table~\ref{tab:marginal-baselines-main} reports absolute errors. Table~\ref{tab:marginal-baseline-intervals} reports paired differences across 2,000 identity-bootstrap draws with seed 42.

COHERE has lower $W_1$ than STATE and both PerturbDiff variants on PBMC. On Nadig, COHERE has lower $W_1$ than both PerturbDiff variants and higher $W_1$ than STATE.
Occurrence MAE favors PerturbDiff scratch on PBMC and the fine-tuned model on Nadig.
Subspace-only reconstruction increases both errors on both datasets, complementing the DE comparisons in Appendix~\ref{app:source-preservation}.

\begin{cohereapptable}
\caption{\textbf{Marginal errors relative to each comparator.} Differences are COHERE minus comparator, with paired 95\% intervals. Negative values favor COHERE. $W_1$ uses log1p units and occurrence MAE is a fraction.}
\label{tab:marginal-baseline-intervals}
\footnotesize
\setlength{\tabcolsep}{4pt}

\renewcommand{\arraystretch}{1.0}
\setlength{\aboverulesep}{1.4pt}\setlength{\belowrulesep}{1.4pt}
\begin{tabular*}{\linewidth}{@{\extracolsep{\fill}}lcc@{}}
\toprule
Comparator & $W_1$ difference & Occ. MAE difference \\
\midrule
\multicolumn{3}{c}{\textbf{PBMC}} \\
\midrule
STATE & $-0.0015$ $[-0.0017,\,-0.0014]$ & $-0.0075$ $[-0.0086,\,-0.0064]$ \\
PerturbDiff scratch & $-0.0037$ $[-0.0041,\,-0.0034]$ & $+0.0073$ $[+0.0064,\,+0.0082]$ \\
PerturbDiff fine-tuned & $-0.0057$ $[-0.0059,\,-0.0055]$ & $-0.0056$ $[-0.0068,\,-0.0044]$ \\
Subspace-only (retrained) & $-0.0294$ $[-0.0296,\,-0.0292]$ & $-0.2166$ $[-0.2183,\,-0.2148]$ \\
\midrule
\multicolumn{3}{c}{\textbf{Nadig}} \\
\midrule
STATE & $+0.0315$ $[+0.0306,\,+0.0325]$ & $-0.0044$ $[-0.0064,\,-0.0024]$ \\
PerturbDiff scratch & $-0.0233$ $[-0.0248,\,-0.0219]$ & $-0.0036$ $[-0.0046,\,-0.0025]$ \\
PerturbDiff fine-tuned & $-0.0081$ $[-0.0099,\,-0.0064]$ & $+0.0038$ $[+0.0022,\,+0.0054]$ \\
Subspace-only (retrained) & $-0.0232$ $[-0.0245,\,-0.0220]$ & $-0.0473$ $[-0.0483,\,-0.0464]$ \\
\bottomrule
\end{tabular*}

\end{cohereapptable}

\subsection{Equal-Positive Realization}
\label{app:equal-positive}
Under the fixed-mean protocol of Appendix~\ref{app:factorial}, we preserve COHERE's nonzero support $k_g$ and assign the uniform value $N\mu_g/k_g$ to all expressing cells whenever $k_g>0$, leaving $\mu_g=0$ genes at zero.
Table~\ref{tab:equal-positive} compares this equal-positive realization with COHERE and unadapted source shape. 

\begin{cohereapptable}
\centering\small
\setlength{\tabcolsep}{4pt}
\caption{\textbf{Equal positive values at fixed means.} All rows use COHERE's means. Equal positive also preserves its nonzero support. Benchmark caps scores at 10. Raw-$q$ ranks genes by the original BH-adjusted $p$-values (Appendix~\ref{app:score-basis-diagnostics}). Bold and underlining mark the best and second-best scores.}
\label{tab:equal-positive}
\renewcommand{\arraystretch}{1.0}
\setlength{\aboverulesep}{1.4pt}\setlength{\belowrulesep}{1.4pt}
\begin{tabular}{@{}lcccc@{}}
\toprule
& \multicolumn{2}{c}{Benchmark} & \multicolumn{2}{c}{Raw-$q$} \\
\cmidrule(lr){2-3}\cmidrule(l){4-5}
Configuration & AUPRC$\uparrow$ & AUROC$\uparrow$ & AUPRC$\uparrow$ & AUROC$\uparrow$ \\
\midrule
\multicolumn{5}{c}{\textbf{PBMC}} \\
\midrule
Source shape & \underline{0.6402} & \underline{0.6416} & \textbf{0.6947} & \underline{0.6607} \\
COHERE & \textbf{0.6434} & \textbf{0.6456} & \underline{0.6941} & \textbf{0.6642} \\
Equal positive & 0.6388 & 0.6401 & 0.6865 & 0.6573 \\
\midrule
\multicolumn{5}{c}{\textbf{Nadig}} \\
\midrule
Source shape & 0.2506 & 0.7384 & 0.2587 & 0.7387 \\
COHERE & \underline{0.3319} & \underline{0.7681} & \underline{0.3480} & \underline{0.7683} \\
Equal positive & \textbf{0.3373} & \textbf{0.7764} & \textbf{0.3605} & \textbf{0.7768} \\
\bottomrule
\end{tabular}
\end{cohereapptable}

Equalizing positive values increases $W_1$ from $0.02945$ to $0.04108$ on PBMC and from $0.10538$ to $0.15576$ on Nadig (Table~\ref{tab:marginal-full}). The paired increases are $0.01164$ $[0.01146,0.01182]$ and $0.05039$ $[0.04988,0.05090]$, respectively.
Despite the increase in marginal error, benchmark AUPRC on Nadig rises from $0.3319$ to $0.3373$.

\subsection{Marginal-Fidelity Diagnostics}
\label{app:shape-figure}
We compute $W_1$ and occurrence MAE over all genes as in Appendix~\ref{app:marginal-baselines}.
Positive-quantile MAE uses 32 midpoint probabilities $(j+1/2)/32$, $j=0,\ldots,31$, on genes with positive support in the real population and all five predictions.
For normalized error, each quantile vector is divided by the larger of its own mean and $10^{-8}$.
With the same weighting as $W_1$, common support covers 91.88\% of genes with observed positive expression on PBMC and 99.44\% on Nadig.

Joint adaptation reduces occurrence and normalized quantile errors on both datasets (Figure~\ref{fig:shape}). All four intervals lie below zero. The interval for unnormalized quantile MAE on PBMC includes zero.
Fixing the feasible means preserves the set of expressed genes.

$W_1$ falls by 3.8\% on PBMC and 34.3\% on Nadig (Table~\ref{tab:marginal-full}). At fixed learned occurrence, adapting quantiles reduces $W_1$ by $0.00019$ and $0.00245$, respectively. Both paired intervals lie below zero, although PBMC AUPRC falls slightly.

\begin{cohereapptable}
\caption{\textbf{Realized marginal fidelity at fixed means.} Bold and underlining mark the lowest and second-lowest distinct errors. $W_1$ and unnormalized quantile MAE use log1p units.}
\label{tab:marginal-full}
\footnotesize
\renewcommand{\arraystretch}{1.0}
\setlength{\aboverulesep}{1.4pt}\setlength{\belowrulesep}{1.4pt}
\begin{tabular}{lcccc}
\toprule
Occurrence / quantiles & $W_1\downarrow$ & Occ. MAE$\downarrow$ & Quantile MAE$\downarrow$ & Norm. quantile MAE$\downarrow$ \\
\midrule
\multicolumn{5}{c}{\textbf{PBMC}} \\
\midrule
Source / source & 0.03062 & \underline{0.04027} & 0.50321 & 0.10339 \\
Learned / source & \underline{0.02964} & \textbf{0.03921} & \underline{0.50257} & 0.10335 \\
Source / learned & 0.03054 & \underline{0.04027} & 0.50291 & \textbf{0.10185} \\
Learned / learned & \textbf{0.02945} & \textbf{0.03921} & \textbf{0.50215} & \underline{0.10186} \\
Equal positive & 0.04108 & \textbf{0.03921} & 0.55790 & 0.21290 \\
\midrule
\multicolumn{5}{c}{\textbf{Nadig}} \\
\midrule
Source / source & 0.16039 & \underline{0.15071} & 0.33893 & 0.11367 \\
Learned / source & \underline{0.10782} & \textbf{0.10053} & \underline{0.20913} & 0.11346 \\
Source / learned & 0.15787 & \underline{0.15071} & 0.33701 & \underline{0.10688} \\
Learned / learned & \textbf{0.10538} & \textbf{0.10053} & \textbf{0.20549} & \textbf{0.10614} \\
Equal positive & 0.15576 & \textbf{0.10053} & 0.28405 & 0.28232 \\
\bottomrule
\end{tabular}
\end{cohereapptable}

\begin{cohereappfigure}
\centering
  \includegraphics[width=\linewidth]{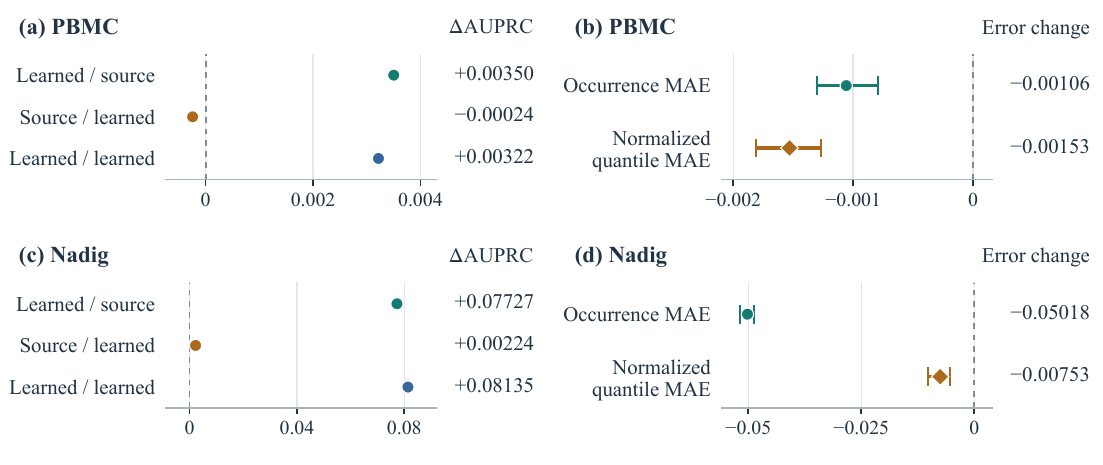}
\caption{\textbf{DE recovery and marginal fidelity at fixed means.} (a,c) AUPRC changes relative to source shape. Labels list occurrence then quantiles. (b,d) Marginal errors for joint adaptation minus source shape with paired 95\% bootstrap intervals. We use 62 PBMC cytokines and 320 Nadig identities for AUPRC. Error estimates use all 62 and 380 identities, respectively.}
\label{fig:shape}
\end{cohereappfigure}

\subsection{Control-Fitted Occurrence, DE Recovery, and Marginal Fidelity}
\label{app:control-curve}
In each target context, we fit an unweighted isotonic curve across genes on training-split controls, mapping $\log(1+m_g)$ (with control mean $m_g$ in model coordinates) to the expressing fraction and clamping out-of-range inputs to the nearest endpoint.
Evaluating this curve at COHERE's feasible means replaces the learned occurrence channel while retaining COHERE's adapted positive quantiles under the fixed-mean realization protocol of Appendix~\ref{app:factorial}.

We aggregate as in Appendix~\ref{app:protocol}. Stable log-$p$ scoring ranks genes by unadjusted $p$-values computed in log space (Appendix~\ref{app:score-basis-diagnostics}).

\begin{cohereapptable}
\caption{\textbf{Occurrence at fixed COHERE means and quantiles.} We compare learned occurrence (Model) with a curve fitted to target controls (Curve). The two AUPRC columns use benchmark and stable log-$p$ scores, respectively. Bold marks the better value in each pair.}
\label{tab:control-curve}
\footnotesize\setlength{\tabcolsep}{2pt}
\begin{tabular*}{\linewidth}{@{\extracolsep{\fill}}lcccccccccc@{}}
\toprule
& \multicolumn{2}{c}{DEOver$\uparrow$} & \multicolumn{2}{c}{AUPRC$\uparrow$} & \multicolumn{2}{c}{Stable log-$p$ AUPRC$\uparrow$} & \multicolumn{2}{c}{$W_1\downarrow$} & \multicolumn{2}{c}{Occ. MAE$\downarrow$} \\
\cmidrule(lr){2-3}\cmidrule(lr){4-5}\cmidrule(lr){6-7}\cmidrule(lr){8-9}\cmidrule(lr){10-11}
Dataset & Model & Curve & Model & Curve & Model & Curve & Model & Curve & Model & Curve \\
\midrule
PBMC & \textbf{0.5973} & 0.5556 & \textbf{0.6434} & 0.5937 & \textbf{0.6941} & 0.6442 & 0.0294 & \textbf{0.0256} & 0.0392 & \textbf{0.0364} \\
Nadig & 0.2485 & \textbf{0.2675} & 0.3319 & \textbf{0.4254} & 0.3489 & \textbf{0.4469} & 0.1054 & \textbf{0.0804} & 0.1005 & \textbf{0.0652} \\
SciPlex3 & \textbf{0.0645} & 0.0580 & 0.1198 & \textbf{0.1545} & 0.1312 & \textbf{0.1789} & 0.0274 & \textbf{0.0142} & 0.0312 & \textbf{0.0147} \\
Frangieh21 & \textbf{0.0335} & 0.0302 & 0.0368 & \textbf{0.0471} & 0.0454 & \textbf{0.0530} & 0.0445 & \textbf{0.0342} & 0.0359 & \textbf{0.0256} \\
OP3 & \textbf{0.0871} & 0.0575 & \textbf{0.2568} & 0.2190 & \textbf{0.2961} & 0.2742 & 0.1311 & \textbf{0.0573} & 0.0689 & \textbf{0.0335} \\
McFaline & 0.0090 & \textbf{0.0097} & 0.0099 & \textbf{0.0100} & 0.0102 & \textbf{0.0104} & 0.0284 & \textbf{0.0150} & 0.0294 & \textbf{0.0164} \\
\bottomrule
\end{tabular*}
\end{cohereapptable}

The control curve lowers both $W_1$ and occurrence MAE on all six datasets, while learned occurrence yields higher DE-list overlap on four (Table~\ref{tab:control-curve}).
Under both scoring rules, learned occurrence yields higher AUPRC on PBMC and OP3 and the control curve leads on the other four datasets. The curve raises benchmark AUPRC from $0.3319$ to $0.4254$ on Nadig. On OP3, it reduces occurrence MAE from $0.0689$ to $0.0335$ but lowers AUPRC from $0.2568$ to $0.2190$.

\section{DE Scoring and Context-Specific Responses}

\subsection{Sensitivity to Significance Scores}
\label{app:score-basis-diagnostics}
Benchmark scores cap $-\log_{10}q$ at 10, where $q$ is the BH-adjusted $p$-value. We isolate the effect of this ceiling on PBMC and compare alternative rankings on both primary benchmarks.

\paragraph{Stable scores from expression values.}
For the four shape interventions, Direct, STATE, and both PerturbDiff variants, we compute two-sided Wilcoxon $p$-values in log space using the normal approximation with tie and continuity corrections. We also apply BH correction in log space to avoid underflow. We compare stable log-$p$ scores ($-\log_{10}p$), stable log-$q$ scores ($-\log_{10}q$), and capped scores ($\min(10,-\log_{10}q)$).

The two rankings based on adjusted $p$-values differ only in whether we cap the score at 10. BH adjustment preserves the order of unadjusted $p$-values but can introduce ties. For all 62 cytokines, each predictor uses the same cells, controls, and observed DE labels across rankings (Table~\ref{tab:stable-pbmc-ap}). The cell populations used to rescore baselines may differ from those in Table~\ref{tab:primary}.

\begin{cohereapptable}
\caption{\textbf{Paired PBMC AUPRC differences and 95\% intervals.} The descriptor after the slash is fixed. Joint shape compares both adapted descriptors with both source descriptors. Scratch and Fine-tuned denote PerturbDiff variants. Benchmark caps the stable log-$q$ score at 10.}
\label{tab:stable-pbmc-ap}
\footnotesize
\setlength{\tabcolsep}{3pt}
\resizebox{\linewidth}{!}{%
\begin{tabular}{@{}lccc@{}}
\toprule
Contrast & Benchmark & Stable log-$q$ & Stable log-$p$ \\
\midrule
Occ. / source Q & $+\text{0.00350}$ $[\text{0.00046},\,\text{0.00636}]$ & $+\text{0.00022}$ $[-\text{0.00386},\,\text{0.00418}]$ & $+\text{0.00022}$ $[-\text{0.00385},\,\text{0.00418}]$ \\
Occ. / learned Q & $+\text{0.00346}$ $[\text{0.00041},\,\text{0.00634}]$ & $-\text{0.00012}$ $[-\text{0.00420},\,\text{0.00386}]$ & $-\text{0.00011}$ $[-\text{0.00420},\,\text{0.00386}]$ \\
Q / source Occ. & $-\text{0.00024}$ $[-\text{0.00038},\,-\text{0.00011}]$ & $-\text{0.00053}$ $[-\text{0.00064},\,-\text{0.00042}]$ & $-\text{0.00053}$ $[-\text{0.00064},\,-\text{0.00042}]$ \\
Q / learned Occ. & $-\text{0.00028}$ $[-\text{0.00044},\,-\text{0.00012}]$ & $-\text{0.00086}$ $[-\text{0.00105},\,-\text{0.00068}]$ & $-\text{0.00086}$ $[-\text{0.00105},\,-\text{0.00068}]$ \\
Joint shape & $+\text{0.00322}$ $[\text{0.00019},\,\text{0.00605}]$ & $-\text{0.00065}$ $[-\text{0.00470},\,\text{0.00330}]$ & $-\text{0.00065}$ $[-\text{0.00469},\,\text{0.00330}]$ \\
Interaction & $-\text{0.00004}$ $[-\text{0.00021},\,\text{0.00014}]$ & $-\text{0.00033}$ $[-\text{0.00043},\,-\text{0.00023}]$ & $-\text{0.00033}$ $[-\text{0.00044},\,-\text{0.00023}]$ \\
\midrule
COHERE $-$ Direct & $-\text{0.08008}$ $[-\text{0.08422},\,-\text{0.07593}]$ & $-\text{0.06502}$ $[-\text{0.07138},\,-\text{0.05850}]$ & $-\text{0.06502}$ $[-\text{0.07138},\,-\text{0.05850}]$ \\
COHERE $-$ STATE & $+\text{0.04939}$ $[\text{0.04218},\,\text{0.05689}]$ & $+\text{0.05987}$ $[\text{0.04605},\,\text{0.07401}]$ & $+\text{0.05987}$ $[\text{0.04606},\,\text{0.07401}]$ \\
COHERE $-$ Scratch & $+\text{0.03257}$ $[\text{0.02386},\,\text{0.04124}]$ & $+\text{0.04679}$ $[\text{0.03382},\,\text{0.06029}]$ & $+\text{0.04679}$ $[\text{0.03383},\,\text{0.06029}]$ \\
COHERE $-$ Fine-tuned & $-\text{0.00088}$ $[-\text{0.00866},\,\text{0.00738}]$ & $+\text{0.00981}$ $[-\text{0.00375},\,\text{0.02340}]$ & $+\text{0.00981}$ $[-\text{0.00374},\,\text{0.02340}]$ \\
\bottomrule
\end{tabular}
}
\end{cohereapptable}

Removing the ceiling changes the joint AUPRC effect from $+0.00322$ to $-0.00065$. The paired change in this effect is $-0.003866$ $[-0.005908,-0.001927]$.
Direct has higher AUPRC than \mbox{COHERE} under all three rankings. COHERE exceeds STATE and PerturbDiff trained from scratch, while the AUPRC intervals against fine-tuned PerturbDiff include zero.

\paragraph{Rankings based on benchmark DE statistics.}
For the original benchmark predictions across both PBMC and Nadig, we compare the capped score with rankings by BH-adjusted values (Raw-$q$) and unadjusted values ($p$-rank), keeping the observed DE labels fixed. Raw-$q$ retains ties from BH adjustment and numerical underflow. On PBMC, underflow prevents reliable ranking by the original $p$-values. Table~\ref{tab:factorial-score-sensitivity} reports shape effects, and Table~\ref{tab:baseline-score-sensitivity} compares predictors.

\begin{cohereapptable}
\caption{\textbf{AUPRC changes at fixed means under alternative rankings.} Paired 95\% intervals use identities with defined scores. Figure~\ref{fig:core-mechanisms} resamples all 380 Nadig identities and averages defined scores. Dashes indicate numerical underflow.}
\label{tab:factorial-score-sensitivity}
\fontsize{7.8}{9.4}\selectfont
\setlength{\tabcolsep}{3pt}
\renewcommand{\arraystretch}{1.04}
\resizebox{\linewidth}{!}{%
\begin{tabular}{@{}lccc@{}}
\toprule
Contrast & Benchmark & Raw-$q$ & $p$-rank \\
\midrule
\multicolumn{4}{c}{\textbf{PBMC}} \\
\midrule
Occ. / source Q & $+0.00350$ $[0.00052,\,0.00643]$ & $+0.00018$ $[-0.00398,\,0.00416]$ & -- \\
Q / learned Occ. & $-0.00028$ $[-0.00045,\,-0.00010]$ & $-0.00084$ $[-0.00102,\,-0.00066]$ & -- \\
Joint & $+0.00322$ $[0.00035,\,0.00612]$ & $-0.00067$ $[-0.00478,\,0.00323]$ & -- \\
Interaction & $-0.00004$ $[-0.00022,\,0.00014]$ & $-0.00034$ $[-0.00045,\,-0.00022]$ & -- \\
\midrule
\multicolumn{4}{c}{\textbf{Nadig}} \\
\midrule
Occ. / source Q & $+0.07727$ $[0.06965,\,0.08551]$ & $+0.08264$ $[0.07401,\,0.09208]$ & $+0.08325$ $[0.07475,\,0.09266]$ \\
Q / learned Occ. & $+0.00409$ $[0.00220,\,0.00632]$ & $+0.00659$ $[0.00387,\,0.01002]$ & $+0.00677$ $[0.00399,\,0.01023]$ \\
Joint & $+0.08135$ $[0.07316,\,0.09001]$ & $+0.08924$ $[0.08008,\,0.09965]$ & $+0.09002$ $[0.08077,\,0.10043]$ \\
Interaction & $+0.00184$ $[0.00036,\,0.00366]$ & $+0.00386$ $[0.00169,\,0.00672]$ & $+0.00407$ $[0.00183,\,0.00698]$ \\
\bottomrule
\end{tabular}}
\end{cohereapptable}

\begin{cohereapptable}
\caption{\textbf{AUPRC differences under alternative rankings.} Entries show COHERE minus each baseline with paired 95\% intervals. Dashes indicate numerical underflow.}
\label{tab:baseline-score-sensitivity}
\fontsize{7.8}{9.4}\selectfont
\setlength{\tabcolsep}{3pt}
\renewcommand{\arraystretch}{1.04}
\resizebox{\linewidth}{!}{%
\begin{tabular}{@{}lccc@{}}
\toprule
Baseline & Benchmark & Raw-$q$ & $p$-rank \\
\midrule
\multicolumn{4}{c}{\textbf{PBMC}} \\
\midrule
STATE & $+0.04939$ $[0.04184,\,0.05663]$ & $+0.06876$ $[0.05524,\,0.08289]$ & -- \\
PerturbDiff scratch & $+0.03166$ $[0.02289,\,0.04024]$ & $+0.04792$ $[0.03512,\,0.06181]$ & -- \\
Direct transfer & $-0.08008$ $[-0.08404,\,-0.07602]$ & $-0.06509$ $[-0.07144,\,-0.05850]$ & -- \\
\midrule
\multicolumn{4}{c}{\textbf{Nadig}} \\
\midrule
STATE & $+0.01087$ $[-0.00172,\,0.02431]$ & $+0.02375$ $[0.00866,\,0.04030]$ & $+0.02070$ $[0.00555,\,0.03707]$ \\
PerturbDiff scratch & $+0.08470$ $[0.07206,\,0.09792]$ & $+0.09914$ $[0.08420,\,0.11602]$ & $+0.09973$ $[0.08481,\,0.11652]$ \\
Direct transfer & $+0.12176$ $[0.10960,\,0.13448]$ & $+0.13062$ $[0.11734,\,0.14509]$ & $+0.13138$ $[0.11818,\,0.14576]$ \\
\bottomrule
\end{tabular}}
\end{cohereapptable}

Across the available rankings, Direct has higher AUPRC than COHERE on PBMC, while COHERE leads the three baselines in Table~\ref{tab:baseline-score-sensitivity} on Nadig. For COHERE versus STATE on Nadig, the interval includes zero under benchmark scoring and lies above zero under both alternative rankings.

\paragraph{PBMC score saturation.}
\label{app:baseline-score-audit}
For the four grouped means, CPA, CellFlow, scGen, and scPILOT, the mean share of genes at the score ceiling across 62 cytokines ranges from 99.42\% to 99.98\%. AUPRC thus approaches the mean fraction of observed DE genes ($0.53935$).

\subsection{Mean and Occurrence Effects on DE Ranking}
\label{app:negative-transfer-detail}

\paragraph{Validation-set pathway interventions.}
We combine source or adapted mean shifts with source or adapted occurrence logits in the empirical backbone. We keep source quantiles, the allocator, and the realization procedure fixed and omit identity correction. Replacing the mean can change the number of expressing cells even at a fixed occurrence logit (Equation~\ref{eq:support}).

On PBMC, adapting the mean reduces validation AUPRC under either occurrence setting (Figure~\ref{fig:validation-pathways}). With the source occurrence logits fixed, the difference from Direct is $-0.0904$ $[-0.0987,-0.0803]$.
We compute the effect of adapting the mean at each occurrence setting and subtract the effect under source occurrence from that under adapted occurrence. Its interval includes zero on PBMC. On Nadig, both adaptations improve AUPRC and their interaction is $+0.0301$ $[0.0192,0.0410]$.

\begin{cohereappfigure}
\centering
\includegraphics[width=\linewidth]{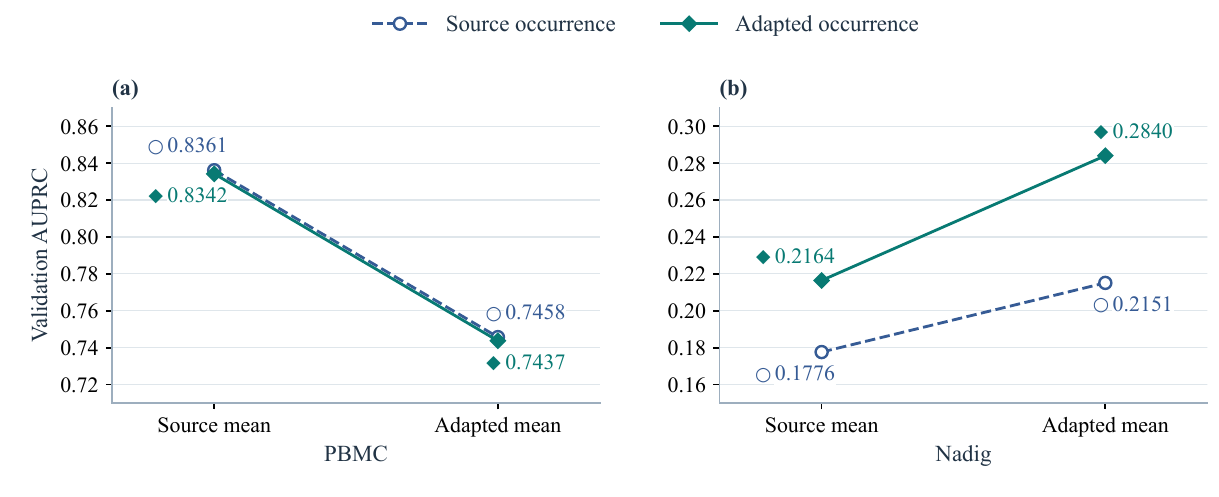}
\caption{\textbf{Mean and occurrence interventions on validation data.} Lines distinguish source and adapted occurrence logits. Both panels span 0.16 AUPRC units. AUPRC covers four PBMC cytokines and 53 of 60 Nadig validation identities with defined scores in all four settings.}
\label{fig:validation-pathways}
\end{cohereappfigure}

\paragraph{Local mean errors and pooled DE on the PBMC test set.}
We compute mean-response MSE across genes in each of 4,452 donor--cell-type--cytokine groups, then average within each cytokine and across the 62 cytokines. Local MSE falls from $0.003864$ for Direct to $0.003563$ for COHERE, a 7.78\% reduction.
In the pooled DE tests, mean benchmark significance scores increase by $1.26$ for observed non-DE genes and by $0.23$ for observed DE genes.
Among observed non-DE genes, an average of 15.15\% per cytokine become false positives when switching from Direct to COHERE, while 6.05\% cease to be false positives. For non-DE genes with finite observed and predicted LFCs under both models, LFC MAE rises from $0.294$ to $0.456$.

\paragraph{DE recovery within donor--cell-type contexts.}
\label{app:local-de}
We compare each PBMC response with PBS controls from the same donor and cell type, recomputing observed BH labels within each group. Of 4,452 groups, 3,583 have at least 20 response cells and 20 controls. Of these, 220 have single-class labels, leaving 3,363 with defined AUPRC.
We rank genes by unadjusted $p$-values computed in log space, then average AUPRC within each cytokine and across cytokines.
COHERE achieves $0.26676$ versus $0.23599$ for Direct, a paired difference of $0.03077$ $[0.01756,0.04369]$. The pooled benchmark uses a shared control population, pooled labels, and capped BH-adjusted scores.

\section{Model Simplification and Training Variability}

\subsection{A Compact Mean--Occurrence Predictor}
\label{app:retrained-minimal}
The compact predictor jointly adapts mean shifts and occurrence, retains source quantiles, and omits identity correction. It uses the same mean-derived basis, normalizers, allocator, and realization procedure as COHERE.
We train the compact model with the mean and occurrence terms of Equation~\ref{eq:empirical-loss}, using the same training budget and validation rule as the full adapter.

\begin{figure}[!htbp]
\centering
\includegraphics[width=\linewidth]{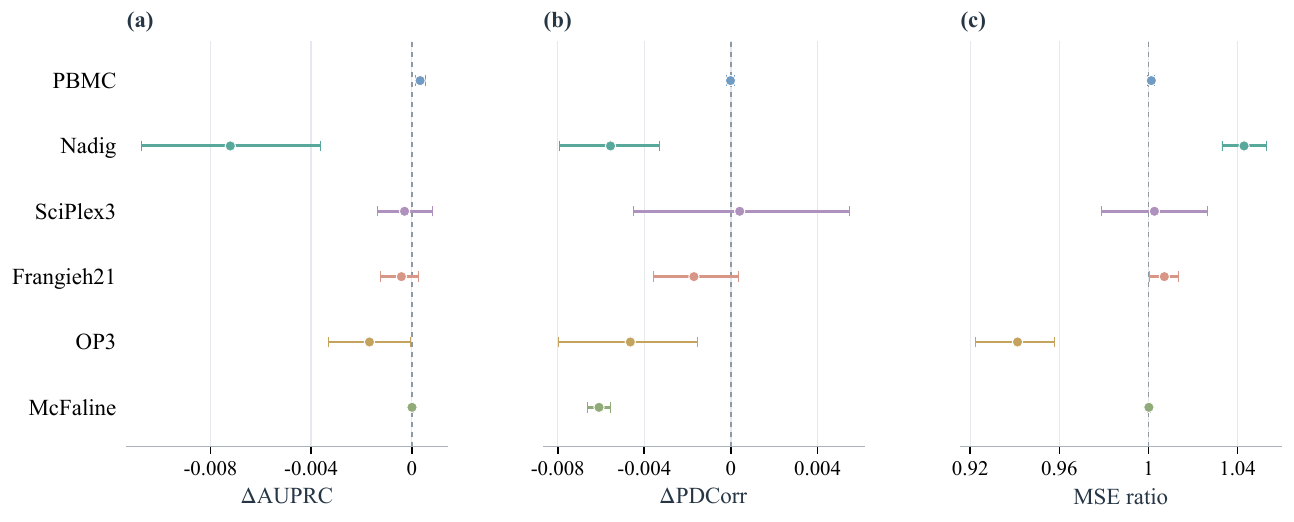}
\caption{\textbf{Compact and full predictors at seed 42.} Panels (a) and (b) show compact minus COHERE for AUPRC and PDCorr. Panel (c) shows aggregate MSE for the compact model divided by that of COHERE. Bars show paired 95\% identity-bootstrap intervals.}
\label{fig:simplification}
\end{figure}

The compact predictor changes PBMC PDCorr by less than $3\times10^{-5}$ and increases AUPRC by $0.00033$ (Figure~\ref{fig:simplification}). On Nadig it lowers AUPRC by $0.00721$ and PDCorr by $0.00556$.
On SciPlex3, Frangieh21, and McFaline, the paired AUPRC intervals include zero. On OP3, Compact lowers MSE by 5.9\% at the cost of $0.00168$ in AUPRC and $0.00465$ in PDCorr.

\subsection{Independent Training Seeds}
\label{app:training-seeds}
We evaluate COHERE, its compact variant, and STATE on PBMC and Nadig at seeds 17, 42, and 103. Initialization and training samples vary across seeds. Splits and evaluation anchors remain fixed.
Within each seed, COHERE and Compact share the response basis and allocator. We select checkpoints independently for each predictor on validation data.

\begin{cohereapptable}
\caption{\textbf{Results across seeds 17, 42, and 103.} Mean $\pm$ sample SD. Compact retains source quantiles and omits identity correction. Bold marks the best mean and underlining the second best.}
\label{tab:seed-summary}
\setlength{\tabcolsep}{5pt}
\begin{tabular*}{\linewidth}{@{\extracolsep{\fill}}lccc@{}}
\toprule
Method & PDCorr$\uparrow$ & MSE$\downarrow$ & AUPRC$\uparrow$ \\
\midrule
\multicolumn{4}{c}{\textbf{PBMC}} \\
\midrule
STATE & $\text{0.82816}\pm\text{0.00908}$ & $(\text{1.5100}\pm\text{0.1419})\times10^{-4}$ & $\text{0.59811}\pm\text{0.00467}$ \\
Compact & $\underline{\text{0.89547}}\pm\text{0.00025}$ & $(\underline{\text{9.2546}}\pm\text{0.0195})\times10^{-5}$ & $\textbf{0.64439}\pm\text{0.00075}$ \\
\textbf{COHERE} & $\textbf{0.89549}\pm\text{0.00025}$ & $(\textbf{9.2464}\pm\text{0.0243})\times10^{-5}$ & $\underline{\text{0.64390}}\pm\text{0.00068}$ \\
\midrule
\multicolumn{4}{c}{\textbf{Nadig}} \\
\midrule
STATE & $\text{0.45973}\pm\text{0.00844}$ & $(\textbf{5.3023}\pm\text{0.0524})\times10^{-3}$ & $\text{0.32206}\pm\text{0.00163}$ \\
Compact & $\underline{\text{0.47331}}\pm\text{0.00130}$ & $(\text{6.8900}\pm\text{0.0154})\times10^{-3}$ & $\underline{\text{0.32831}}\pm\text{0.00311}$ \\
\textbf{COHERE} & $\textbf{0.47856}\pm\text{0.00091}$ & $(\underline{\text{6.5942}}\pm\text{0.0248})\times10^{-3}$ & $\textbf{0.33589}\pm\text{0.00357}$ \\
\bottomrule
\end{tabular*}
\end{cohereapptable}

\begin{cohereapptable}
\caption{\textbf{Performance by training seed.} Bold and underlining indicate the best and second-best scores within each seed and metric. Table~\ref{tab:seed-summary} gives the three-seed summaries.}
\label{tab:training-seeds}
\small\setlength{\tabcolsep}{2pt}
\begin{tabular*}{\linewidth}{@{\extracolsep{\fill}}lcccccc@{}}
\toprule
& \multicolumn{3}{c}{PDCorr$\uparrow$} & \multicolumn{3}{c}{AUPRC$\uparrow$} \\
\cmidrule(lr){2-4}\cmidrule(l){5-7}
Seed & STATE & Compact & COHERE & STATE & Compact & COHERE \\
\midrule
\multicolumn{7}{c}{\textbf{PBMC}} \\
\midrule
17 & 0.82039 & \underline{0.89521} & \textbf{0.89522} & 0.60322 & \textbf{0.64523} & \underline{0.64468} \\
42 & 0.82595 & \underline{0.89570} & \textbf{0.89572} & 0.59405 & \textbf{0.64378} & \underline{0.64345} \\
103 & 0.83814 & \underline{0.89550} & \textbf{0.89552} & 0.59705 & \textbf{0.64417} & \underline{0.64356} \\
\midrule
\multicolumn{7}{c}{\textbf{Nadig}} \\
\midrule
17 & 0.46823 & \underline{0.47279} & \textbf{0.47816} & 0.32394 & \underline{0.33034} & \textbf{0.33884} \\
42 & 0.45961 & \underline{0.47236} & \textbf{0.47792} & 0.32105 & \underline{0.32472} & \textbf{0.33193} \\
103 & 0.45136 & \underline{0.47479} & \textbf{0.47961} & 0.32119 & \underline{0.32985} & \textbf{0.33691} \\
\bottomrule
\end{tabular*}
\end{cohereapptable}

\paragraph{Comparison with STATE.}
COHERE achieves higher PDCorr and benchmark AUPRC than STATE at each seed on both datasets (Table~\ref{tab:training-seeds}). The paired AUPRC gains (mean $\pm$ sample SD) are $0.04579\pm0.00402$ on PBMC and $0.01383\pm0.00259$ on Nadig. COHERE has lower MSE on PBMC and STATE has lower MSE on Nadig.
On PBMC, the paired AUPRC gain under stable log-$p$ scoring is $0.05291\pm0.00465$ across seeds 17 and 103, the two seeds with available stable scores. Table~\ref{tab:stable-pbmc-ap} uses a separate set of STATE predictions.

\paragraph{Compact and full predictors.}
\label{app:compact-seeds}
Compact has slightly higher PBMC AUPRC at all three seeds. On Nadig, full COHERE improves AUPRC at every seed and reduces mean MSE by 4.3\%. This comparison measures the joint contribution of quantile adaptation and identity correction.

\paragraph{Shape adaptation within COHERE.}
For each fitted COHERE model, we hold predicted means fixed and vary occurrence and quantiles as in Appendix~\ref{app:factorial}. The mean joint AUPRC gain is close to zero on PBMC under stable log-$p$ scoring and positive on Nadig under both rankings (Table~\ref{tab:shape-across-seeds}).
\begin{cohereapptable}
\caption{\textbf{AUPRC changes at fixed means.} Values are means $\pm$ sample SD across seeds 17, 42, and 103. Joint adapts both descriptors. The other rows adapt occurrence at fixed quantiles (Q).}
\label{tab:shape-across-seeds}
\renewcommand{\arraystretch}{1.0}
\setlength{\aboverulesep}{1.4pt}\setlength{\belowrulesep}{1.4pt}
\begin{tabular}{lcc}
\toprule
Contrast & Benchmark & Stable log-$p$ \\
\midrule
\multicolumn{3}{c}{\textbf{PBMC}} \\
\midrule
Joint & $0.00367\pm0.00040$ & $-0.00008\pm0.00049$ \\
Occ. / source Q & $0.00406\pm0.00049$ & $0.00076\pm0.00047$ \\
Occ. / learned Q & $0.00394\pm0.00042$ & $0.00046\pm0.00049$ \\
\midrule
\multicolumn{3}{c}{\textbf{Nadig}} \\
\midrule
Joint & $0.08499\pm0.00327$ & $0.09830\pm0.00722$ \\
Occ. / source Q & $0.08129\pm0.00363$ & $0.09201\pm0.00778$ \\
Occ. / learned Q & $0.08281\pm0.00340$ & $0.09580\pm0.00742$ \\
\bottomrule
\end{tabular}
\end{cohereapptable}

\section{Cell Reconstruction and Joint Structure}
\label{app:cell-reconstruction}
\subsection{Reconstruction at Baseline Means}
\label{app:baseline-reconstruction}
We reconstruct cells at the gene-wise means of STATE and PerturbDiff trained from scratch. All predicted means lie within the realization bounds.
We preserve these means, control populations, and cell counts while combining source occurrence logits and positive quantiles with COHERE's ordering and capacity constraints. The contrast captures both source shape and cell construction.

\begin{cohereapptable}
\caption{\textbf{AUPRC before and after reconstruction at fixed baseline means.} On PBMC and Nadig, we rescore each newly generated PerturbDiff population before and after reconstruction, so original scores may differ from Table~\ref{tab:primary}. Differences are reconstructed minus original before rounding. Bold marks the higher score in each pair.}
\label{tab:baseline-reconstruction}
\fontsize{8}{9}\selectfont
\renewcommand{\arraystretch}{1.0}
\setlength{\aboverulesep}{1pt}
\setlength{\belowrulesep}{1pt}
\setlength{\tabcolsep}{2pt}
\begin{tabular*}{\linewidth}{@{\extracolsep{\fill}}lcccccc@{}}
\toprule
& \multicolumn{3}{c}{Benchmark AUPRC} & \multicolumn{3}{c}{Stable log-$p$ AUPRC}\\
\cmidrule(lr){2-4}\cmidrule(lr){5-7}
Predictor & Original & Reconstructed & $\Delta$ & Original & Reconstructed & $\Delta$\\
\midrule
\multicolumn{7}{c}{\textbf{PBMC}} \\
\midrule
STATE & 0.59405 & \textbf{0.72288} & $+0.12882$ & 0.63422 & \textbf{0.75994} & $+0.12572$ \\
PerturbDiff & 0.61106 & \textbf{0.74142} & $+0.13036$ & 0.64705 & \textbf{0.77375} & $+0.12670$ \\
\midrule
\multicolumn{7}{c}{\textbf{Nadig}} \\
\midrule
STATE & \textbf{0.32105} & 0.23267 & $-0.08838$ & \textbf{0.32823} & 0.23530 & $-0.09293$ \\
PerturbDiff & \textbf{0.24761} & 0.23241 & $-0.01520$ & \textbf{0.24987} & 0.23705 & $-0.01282$ \\
\midrule
\multicolumn{7}{c}{\textbf{SciPlex3}} \\
\midrule
STATE & \textbf{0.12230} & 0.10591 & $-0.01639$ & \textbf{0.13874} & 0.11732 & $-0.02143$ \\
PerturbDiff & \textbf{0.11007} & 0.10734 & $-0.00273$ & \textbf{0.11862} & 0.11858 & $-0.00004$ \\
\midrule
\multicolumn{7}{c}{\textbf{Frangieh21}} \\
\midrule
STATE & 0.01882 & \textbf{0.02397} & $+0.00515$ & 0.02124 & \textbf{0.02622} & $+0.00499$ \\
PerturbDiff & \textbf{0.02918} & 0.02599 & $-0.00319$ & \textbf{0.03923} & 0.03117 & $-0.00806$ \\
\midrule
\multicolumn{7}{c}{\textbf{OP3}} \\
\midrule
STATE & 0.14948 & \textbf{0.20456} & $+0.05507$ & 0.15677 & \textbf{0.20391} & $+0.04714$ \\
PerturbDiff & 0.17741 & \textbf{0.20944} & $+0.03203$ & 0.20552 & \textbf{0.21343} & $+0.00791$ \\
\midrule
\multicolumn{7}{c}{\textbf{McFaline}} \\
\midrule
STATE & \textbf{0.00703} & 0.00702 & $-0.00001$ & \textbf{0.00850} & 0.00731 & $-0.00119$ \\
PerturbDiff & 0.00703 & \textbf{0.00722} & $+0.00019$ & \textbf{0.00860} & 0.00760 & $-0.00100$ \\
\bottomrule
\end{tabular*}
\end{cohereapptable}

Under both rankings, reconstruction improves AUPRC for both predictors on PBMC and OP3 and lowers it on Nadig and SciPlex3 (Table~\ref{tab:baseline-reconstruction}). On McFaline, reconstructing PerturbDiff predictions changes benchmark AUPRC by $+0.00019$ and stable log-$p$ AUPRC by $-0.00100$.

\paragraph{DE recovery on external benchmarks.}
\label{app:external-de-recovery}
Table~\ref{tab:external-reconstruction} compares each baseline with its reconstruction and full COHERE. On SciPlex3, reconstructing STATE predictions increases DEOver from $0.0641$ to $0.0758$ while reducing AUPRC from $0.1223$ to $0.1059$.

\begin{cohereapptable}
\caption{\textbf{External DE recovery at fixed baseline means.} Reconstructed cells retain the preceding model's means. PerturbDiff is trained from scratch. Bold and underlining mark the two best distinct scores per dataset and metric.}
\label{tab:external-reconstruction}
\fontsize{8}{9}\selectfont
\renewcommand{\arraystretch}{1.0}
\setlength{\aboverulesep}{1pt}
\setlength{\belowrulesep}{1pt}
\setlength{\tabcolsep}{2pt}
\begin{tabular*}{\linewidth}{@{\extracolsep{\fill}}lccccc@{}}
\toprule
Predictor & DEOver$\uparrow$ & DEPrec$\uparrow$ & ES$\uparrow$ & AUPRC$\uparrow$ & AUROC$\uparrow$ \\
\midrule
\multicolumn{6}{c}{\textbf{SciPlex3}} \\
\midrule
STATE & 0.0641 & 0.0771 & 0.1718 & \textbf{0.1223} & 0.7080 \\
STATE reconstructed & \textbf{0.0758} & 0.0893 & \underline{0.1993} & 0.1059 & \underline{0.7256} \\
PerturbDiff & 0.0660 & \underline{0.0894} & 0.1531 & 0.1101 & 0.7074 \\
PerturbDiff reconstructed & \underline{0.0736} & \textbf{0.0950} & -0.2116 & 0.1073 & \textbf{0.7300} \\
COHERE & 0.0645 & 0.0893 & \textbf{0.4626} & \underline{0.1198} & 0.7215 \\
\midrule
\multicolumn{6}{c}{\textbf{Frangieh21}} \\
\midrule
STATE & \underline{0.0345} & 0.0166 & -0.0704 & 0.0188 & 0.4143 \\
STATE reconstructed & \textbf{0.0365} & \underline{0.0237} & -0.1077 & 0.0240 & \underline{0.4476} \\
PerturbDiff & 0.0265 & 0.0198 & \underline{0.0359} & \underline{0.0292} & 0.3782 \\
PerturbDiff reconstructed & 0.0341 & 0.0225 & -0.0639 & 0.0260 & 0.3867 \\
COHERE & 0.0335 & \textbf{0.0247} & \textbf{0.2901} & \textbf{0.0368} & \textbf{0.5452} \\
\midrule
\multicolumn{6}{c}{\textbf{OP3}} \\
\midrule
STATE & \underline{0.0938} & 0.1308 & \underline{0.1494} & 0.1495 & 0.6556 \\
STATE reconstructed & \textbf{0.1203} & \textbf{0.1662} & 0.0377 & 0.2046 & 0.7911 \\
PerturbDiff & 0.0611 & 0.1419 & 0.0042 & 0.1774 & 0.7230 \\
PerturbDiff reconstructed & 0.0858 & \underline{0.1639} & -0.0495 & \underline{0.2094} & \underline{0.7976} \\
COHERE & 0.0871 & 0.1620 & \textbf{0.2592} & \textbf{0.2568} & \textbf{0.8288} \\
\midrule
\multicolumn{6}{c}{\textbf{McFaline}} \\
\midrule
STATE & 0.0074 & 0.0055 & -0.0328 & 0.0070 & 0.4427 \\
STATE reconstructed & 0.0073 & \underline{0.0075} & \textbf{-0.0034} & 0.0070 & \underline{0.4815} \\
PerturbDiff & \underline{0.0202} & 0.0055 & \underline{-0.0242} & 0.0070 & 0.4405 \\
PerturbDiff reconstructed & \textbf{0.0215} & 0.0067 & -0.0390 & \underline{0.0072} & 0.4595 \\
COHERE & 0.0090 & \textbf{0.0104} & -0.0688 & \textbf{0.0099} & \textbf{0.5929} \\
\bottomrule
\end{tabular*}
\end{cohereapptable}

\subsection{Joint Organization and Gene-Wise Permutation}
\label{app:gene-correlations}
We select 512 genes by variance across training controls. The 20-cell minimum retains 3,592 of 4,452 PBMC groups across all 62 cytokines and all 380 Nadig groups. We match observed and predicted sample sizes within each group, using up to 128 cells. We compute the mean squared difference between observed and predicted Pearson correlations over all distinct gene pairs, counting each pair once and setting correlations involving a constant gene to zero.
We independently permute each gene's predicted values across cells, preserving its marginal distribution while disrupting cross-gene associations. We average errors over three permutations, then over groups within each perturbation identity and finally over identities with equal weights.
\begin{cohereapptable}
\caption{\textbf{Gene--gene correlation MSE.} Differences are COHERE minus each comparator. We shuffle each gene across COHERE cells independently. PerturbDiff is trained from scratch.}
\label{tab:gene-correlations}
\smallskip
\begin{tabular}{lcccc}
\toprule
Dataset & COHERE MSE & $\Delta$ vs.\ permutation & $\Delta$ vs.\ STATE & $\Delta$ vs.\ PerturbDiff \\
\midrule
PBMC & 0.02239 & $+0.00049$ & $-0.00767$ & $-0.00404$ \\
Nadig & 0.04436 & $-0.00582$ & $+0.00405$ & $-0.05507$ \\
\bottomrule
\end{tabular}
\end{cohereapptable}

In Table~\ref{tab:gene-correlations}, COHERE's ordering yields lower gene--gene correlation error than gene-wise permutation on Nadig ($-0.00582$) and slightly higher error on PBMC ($+0.00049$). COHERE outperforms PerturbDiff on both datasets and STATE on PBMC, while STATE leads on Nadig.

\section{Target-Panel Coverage}

\subsection{Panel Size and Source--Target Distance}
\label{app:panel-size}
We retrain the empirical backbone and its representation on nested panels drawn from one fixed ordering of training identities, without identity correction. Direct shares the cell construction used at each panel size. On PBMC, panels of 6, 12, and 24 identities provide 5--6, 11--12, and 21--24 usable responses per context, respectively.

\begin{cohereapptable}
\caption{\textbf{Effect of target-panel size.} Numbered rows show the empirical backbone trained on the indicated number of identities. Differences and relative MSE changes use Direct as the reference before rounding. Bold and underlining mark the best and second-best scores per dataset.}
\label{tab:panel-size}
\footnotesize\setlength{\tabcolsep}{2pt}
\begin{tabular*}{\linewidth}{@{\extracolsep{\fill}}lcccccc@{}}
\toprule
Panel size & PDCorr$\uparrow$ & $\Delta$PDCorr & MSE $(10^{-3})\downarrow$ & Change & AUPRC$\uparrow$ & $\Delta$AUPRC \\
\midrule
\multicolumn{7}{c}{\textbf{PBMC}} \\
\midrule
Direct & 0.8522 & -- & 0.1221 & -- & \textbf{0.7235} & -- \\
6 & \underline{0.8852} & $+0.0331$ & \underline{0.1020} & $-16.5\%$ & 0.6396 & $-0.0840$ \\
12 & 0.8820 & $+0.0298$ & 0.1026 & $-16.0\%$ & \underline{0.6444} & $-0.0791$ \\
24 & \textbf{0.8957} & $+0.0435$ & \textbf{0.0923} & $-24.4\%$ & 0.6434 & $-0.0801$ \\
\midrule
\multicolumn{7}{c}{\textbf{Nadig}} \\
\midrule
Direct & 0.3372 & -- & 9.3880 & -- & 0.2102 & -- \\
100 & 0.4164 & $+0.0791$ & 9.6429 & $+2.7\%$ & 0.2928 & $+0.0827$ \\
300 & \underline{0.4564} & $+0.1191$ & \underline{7.1420} & $-23.9\%$ & \underline{0.3044} & $+0.0942$ \\
900 & \textbf{0.4747} & $+0.1374$ & \textbf{6.6138} & $-29.6\%$ & \textbf{0.3293} & $+0.1191$ \\
\bottomrule
\end{tabular*}
\end{cohereapptable}

The AUPRC gain on Nadig grows with coverage, although the smallest panel raises MSE by 2.7\%. All three PBMC panels improve mean prediction but lower pooled AUPRC relative to Direct.

\paragraph{Source--target distance.}
For each PBMC target, we compute the root-mean-square distance across genes between the target and source control means in model units ($z=L/10$), then average across eligible donors of the same cell type.
Training-response distance is the root-mean-square difference across genes between target and source-aggregated mean changes, averaged within perturbation identity and then equally over source-supported training identities.

For each target context, we average the difference in log1p MSE (Direct minus empirical backbone) over test perturbations.
Across 72 donor--cell-type contexts, this reduction correlates with control distance (Pearson $r=0.511$) and training-response distance ($r=0.713$).
\subsection{COHERE Without a Target Perturbation Panel}
\label{app:no-target-panel}
We fit on source contexts, select checkpoints on held-out source identities, and use responses to query perturbations only at inference. Target controls remain available. COHERE bypasses the context map and adds identity correction to Direct.
\begin{cohereapptable}
\caption{\textbf{Prediction without a target perturbation panel.} Both datasets use their full test populations. Nadig AUPRC is defined for 320 of 380 identities.}
\label{tab:no-target-panel}
\renewcommand{\arraystretch}{1.0}
\setlength{\aboverulesep}{1.4pt}\setlength{\belowrulesep}{1.4pt}
\begin{tabular}{lccc}
\toprule
Method & PDCorr$\uparrow$ & MSE$\downarrow$ & AUPRC$\uparrow$ \\
\midrule
\multicolumn{4}{c}{\textbf{PBMC}} \\
\midrule
Direct & 0.85218 & \textbf{1.221\,\texttimes\,10\textsuperscript{\textminus 4}} & \textbf{0.72353} \\
COHERE & \textbf{0.85219} & 1.222\,\texttimes\,10\textsuperscript{\textminus 4} & 0.66827 \\
\midrule
\multicolumn{4}{c}{\textbf{Nadig}} \\
\midrule
Direct & 0.33724 & \textbf{9.388\,\texttimes\,10\textsuperscript{\textminus 3}} & 0.21017 \\
COHERE & \textbf{0.34725} & 9.396\,\texttimes\,10\textsuperscript{\textminus 3} & \textbf{0.21315} \\
\bottomrule
\end{tabular}
\end{cohereapptable}

Relative to Direct, identity correction raises AUPRC by $0.00298$ on Nadig and lowers it by $0.05526$ on PBMC when no target perturbation panel is available (Table~\ref{tab:no-target-panel}).

\subsection{STATE Reconstruction Without a Target Perturbation Panel}
\label{app:stateplugin}
We fit STATE on source contexts (seed 42) and select checkpoints on held-out source groups, using STATE's default batch encoding for PBMC donors absent from training. Because STATE trains jointly across source populations, source responses to test perturbations can appear during training and validation in non-target contexts, whereas the panel-free COHERE variant in Appendix~\ref{app:no-target-panel} accesses them only at inference.
\begin{cohereapptable}
\caption{\textbf{Reconstruction at fixed STATE means.} We evaluate 4,452 PBMC queries and 372 source-supported Nadig queries, with defined AUPRC for 62 and 314 identities, respectively. Both reconstructions use source quantiles and a source-trained allocator. Occurrence comes from the fitted control curve or the source logit. Bold and underlining mark the best and second-best AUPRC.}
\label{tab:stateplugin}
\renewcommand{\arraystretch}{1.0}
\setlength{\aboverulesep}{1.5pt}\setlength{\belowrulesep}{1.5pt}
\begin{tabular}{lccccc}\toprule
& \multicolumn{2}{c}{STATE means} & \multicolumn{3}{c}{Benchmark AUPRC$\uparrow$} \\
\cmidrule(lr){2-3}\cmidrule(lr){4-6}
Dataset & PDCorr$\uparrow$ & MSE$\downarrow$ & STATE cells & Control curve & Source logit \\ \midrule
PBMC & 0.4450 & 1.321\,\texttimes\,10\textsuperscript{\textminus 3} & 0.6069 & \underline{0.6506} & \textbf{0.7029} \\
Nadig & 0.0801 & 7.873\,\texttimes\,10\textsuperscript{\textminus 2} & 0.1581 & \underline{0.1654} & \textbf{0.1812} \\
\bottomrule\end{tabular}
\end{cohereapptable}
At fixed STATE means, both reconstructions improve AUPRC. Source occurrence gives the higher score on both datasets (Table~\ref{tab:stateplugin}).

\end{document}